\documentclass[aps,pre,onecolumn,nofootinbib,notitlepage,amsmath,amssymb,superscriptaddress]{revtex4-2}

\usepackage{amsthm}
\usepackage{bm}
\usepackage{tikz}
\usetikzlibrary{arrows.meta}
\usepackage{hyperref}

\newtheorem{definition}{Definition}
\newtheorem{proposition}{Proposition}
\newtheorem{theorem}{Theorem}

\newcommand{\W}{\mathbb{W}}
\newcommand{\WR}{\mathbb{W}_{\mathbb{R}}}
\newcommand{\R}{\mathbb{R}}
\newcommand{\N}{\mathbb{N}}
\newcommand{\C}{\mathbb{C}}
\newcommand{\Tr}{\operatorname{Tr}}
\newcommand{\Var}{\operatorname{Var}}
\newcommand{\sech}{\operatorname{sech}}
\newcommand{\Id}{\mathbb{I}}
\newcommand{\GC}{\mathrm{GC}}
\newcommand{\Can}{\mathrm{C}}
\newcommand{\proj}{\mathrm{proj}}
\newcommand{\rev}{\mathrm{rev}}
\newcommand{\tot}{\mathrm{tot}}

\begin{document}

\title{The Thermodynamic Wheel}

\author{Andrei Galiautdinov}
\affiliation{
Department of Physics and Astronomy, 
University of Georgia, Athens, Georgia 30602, USA
}
\email{ag1@uga.edu}

\date{\today}

\begin{abstract}
We present a projective unification of equilibrium 
statistical thermodynamics based on Carlstr\"{o}m's wheel 
algebra. For quantum systems with a finite, discrete energy 
spectrum, the physical manifold of canonical Gibbs states 
passes smoothly from positive to negative absolute 
temperatures across the infinite-temperature limit, where 
the real-valued temperature $T \in \mathbb{R}$ jumps discontinuously 
from $+\infty$ to $-\infty$. While switching to inverse 
temperature $\beta = 1/T$ removes this discontinuity, 
standard real arithmetic still leaves division by zero and 
indeterminate ratios such as $0/0$ and $\infty/\infty$ 
outside the algebraic formalism. Here we reformulate 
statistical thermodynamics on the real wheel 
$\mathbb{W}_{\mathbb{R}} = \mathbb{R} \cup \{\infty, \bot\}$, 
formed by taking the one-point (projective) compactification 
$S^{1} = \mathbb{R} \cup \{\infty\}$ of the real number line 
(``Bazarov's temperature circle,'' in the thermodynamical 
context) and adjoining an absorbing nullity element 
$\bot = 0/0$. In this structure, temperature and inverse 
temperature are involutive duals $\beta = /T$ and $T = /\beta$ 
(not to be confused with the usual multiplicative inverses 
$T^{-1}$ and $\beta^{-1}$) on a total algebra in which 
division is everywhere defined. We show that: (i) several 
physical quantities that are undefined in standard 
thermodynamics---including level-pair effective 
temperatures at saturation or zero occupancy, 
paramagnetic response at the singular point $(B,T)=(0,0)$, 
and the temperature of a completely degenerate 
Hamiltonian---become well-defined wheel-valued 
functions, with $\bot$ encoding genuine thermodynamic 
indeterminacy; (ii) the energy-representation potentials 
(Helmholtz and Gibbs free energies) and entropic 
Massieu--Planck potentials are unified as two affine 
coordinate slices of a single degree-one homogeneous 
projective master potential on the fraction cone underlying 
$\WR$, connected by wheel bridge identities whose 
non-cancellation defect terms, $0T$ and $0(/T)$, track 
chart boundaries; (iii) four projective Maxwell relations 
follow from the mixed partials of this single potential and 
remain nonsingular on the $T = \infty$ bridge; and 
(iv) the Second Law, a unified Carnot theorem spanning 
all signs of temperature, and the Third Law (together with 
a mirror Third Law at $T \to 0^{-}$) acquire a direct 
geometric interpretation in terms of the symmetry 
breaking between the smooth pole $T = \infty$ and 
the essential-singularity seam at $T = 0$. The proposed 
formalism is illustrated on an interacting two-spin Ising 
dimer, and its algebraic limitations and extensions to 
complex temperatures are also discussed.
\end{abstract}

\maketitle

\section{Introduction}
\label{sec:intro}

In standard equilibrium statistical mechanics, absolute 
temperature $T$ is treated as a real variable taking values 
in $(0, +\infty)$. For systems with kinetic energy, whose 
energy spectrum is unbounded from above, this open 
half-line is sufficient because the canonical partition function, 
$Z = \Tr(e^{-H/k_{\mathrm{B}} T})$, diverges whenever 
$T \le 0$. However, for systems with a bounded 
spectrum, such as nuclear spin ensembles in 
strong magnetic fields \cite{Purcell1951,Ramsey1956} 
and ultracold atoms in optical lattices with bounded 
kinetic and potential bands \cite{Braun2013}, the canonical 
Gibbs state $\rho \propto e^{-H/k_{\mathrm{B}} T}$ is 
normalizable for all real inverse temperatures 
$\beta \equiv 1/(k_{\mathrm{B}} T) \in (-\infty, +\infty)$. 
Such systems exhibit population inversion and well-defined 
negative absolute temperatures 
\cite{Ramsey1956,Frenkel2015,Swendsen2015,Baldovin2021}, 
despite ongoing foundational debate regarding 
microcanonical entropy definitions \cite{Dunkel2014}.

When $T$ is kept as the primary thermodynamic coordinate 
across both positive and negative temperatures, a well-known 
coordinate pathology appears: as the system's internal energy 
$U$ increases smoothly past the arithmetic mean of its 
energy eigenvalues, $T$ diverges to $+\infty$ and 
instantaneously reappears from $-\infty$, even though 
the density matrix $\rho$, the entropy $S$, and all physical 
observables are infinitely differentiable across this point. 
The standard remedy in statistical physics is rather pragmatic: 
one abandons $T$ in favor of $\beta = 1/T$ (setting 
$k_{\mathrm{B}} = 1$ throughout). In $\beta$-space, 
the transition occurs smoothly through $\beta = 0$, and 
the entropic Massieu--Planck potentials 
\cite{Massieu1869,Callen1985,Balian1991} replace the 
Helmholtz and Gibbs free energies, which diverge 
at $T = \infty$.

Yet switching informally to $\beta$ leaves two structural 
awkwardnesses unresolved. First, the two canonical 
representations of thermodynamics---the
\emph{energy representation} parameterized by 
$T$ (with potentials  $U$ (internal energy), $F$ (Helmholtz free energy), 
$H_{\mathrm{en}}$ (enthalpy), and $G$ (Gibbs free energy, 
or grand potential))
and the \emph{entropy representation} parameterized by $\beta$
(with potentials $S$ (entropy), $\Psi_{\Can}$ (canonical Massieu 
potential), and $\Psi_{\GC}$ (grand-canonical Massieu--Planck 
potential))\footnote{The Massieu potential (or Massieu
free entropy, often called the Massieu function) is a
thermodynamic state function defined as the negative Helmholtz free
energy divided by temperature, $\Psi_{\Can} = -F/T$; its
grand-canonical or constant-field counterpart, $\Psi_{\GC} = -G/T$,
is historically known as the Planck function (or grand
Massieu--Planck potential). Introduced by French physicist
Fran\c{c}ois Massieu in 1869, $\Psi_{\Can}$ was the very first
thermodynamic potential ever formulated, preceding both the
Helmholtz ($F$) and Gibbs ($G$) free energies. While most
introductory courses emphasize energy-based potentials like $F$
and $G$, Massieu's potentials approach thermodynamics from the
entropy representation. In statistical mechanics, $\Psi$ connects
directly to the partition function $Z$ via
$\Psi = k_{\mathrm{B}}\ln Z$, without an extra 
factor of $T$.}---behave as separate coordinate patches 
whose conversion formulas, such as $F = -T \Psi$,
break down at $T = \infty$ or $T = 0$ and must be patched with
case-by-case limits.
Second, standard real arithmetic 
provides no natural algebraic status for genuinely 
indeterminate thermodynamic expressions such as 
$0/0$ or $0 \cdot \infty$. Whenever an expression such 
as (a) $T = dU/dS$ for a completely degenerate Hamiltonian, 
(b) a two-level effective temperature for unpopulated states, 
(c) a Carnot efficiency between two infinite-temperature baths, 
or (d) the magnetization of a paramagnet at $(B, T) = (0, 0)$ 
is encountered, the calculation simply exits the algebra 
of $\R$.\footnote{For example, between two infinite-temperature baths,
the Carnot efficiency is undefined as it can take any value
depending on how the limit is taken. Plugging $T_{c} \to \infty$
and $T_{h} \to \infty$ into the standard formula
$\eta = 1 - T_{c}/T_{h}$ results in the indeterminate form
$1 - \infty/\infty$.}

In this paper, we develop a reformulation of discrete-spectrum 
statistical thermodynamics, which we call 
the \emph{thermodynamic wheel}, by replacing the real 
number field $\R$ with the real wheel 
$\WR = \R \cup \{\infty, \bot\}$, an algebraic structure 
introduced by Setzer \cite{Setzer1997} and axiomatized 
by Carlstr\"{o}m \cite{Carlstrom2004} (see also 
Refs.~\cite{Bergstra2021,wiki_wheel}).\footnote{Setzer \cite{Setzer1997} 
attributes the idea of extending the quotient field to allow fractions 
with denominator 0 to P. Martin-L\"{o}f.} 
A wheel is a commutative algebra in which division 
(a \emph{binary} operation) is replaced by a \emph{total 
unary} inversion operation\footnote{Which is similar, 
but not identical, 
to the usual multiplicative inverse $x^{-1}$; the reason being 
that $x/x=1$ is not in general true.} $x \mapsto /x$ defined 
for every element, including $0$ and $\infty$. Geometrically, 
$\WR$ consists of a circular 
\emph{rim} $S^{1} = \R \cup \{\infty\}$---the one-point 
(projective) compactification of the real number line $\R$
(see \cite{mathworld_projective}; also, \cite{Alexandroff1924} 
and, e.g., \cite{Binmore1981}, Ch.\ 24)---together with 
a single absorbing \emph{hub} $\bot \equiv 0/0$, 
called \emph{nullity}. In our theory formulated on $\WR$, 
temperature and inverse temperature 
are regarded as involutive duals, $\beta = /T$ and $T = /\beta$, 
related by a reflection of the circle $S^{1}$ that exchanges $0$ 
and $\infty$ while fixing $\bot$ (see Fig.\ \ref{fig:stereographic} 
in Sec.\ \ref{subsec:topology} for visualization).

We intentionally adopt the \emph{projective} 
(one-point) compactification $S^{1} = \R \cup \{\infty\}$ 
augmented by $\bot = 0/0$, rather than an \emph{affine} 
(two-point) totalized arithmetic with distinct signed infinities 
$\pm\infty$ \cite{mathworld_affine}. As we discuss 
in Sec.~\ref{sec:discussion}, the projective wheel $\WR$ is 
uniquely matched to the physical smoothness of equilibrium 
states across $T = \infty$ and is the minimal algebraic 
structure that preserves an involutive $T \leftrightarrow \beta$ 
duality while uniting the energy and Massieu potentials on 
a single homogeneous cone.

Our goal is neither to introduce unnecessary mathematical 
abstraction nor to claim that wheel algebra alters any 
experimental prediction of statistical mechanics. Rather, we 
aim to show that Carlstr\"{o}m's wheel construction provides 
a clean, self-contained mathematical unification of certain 
aspects of thermodynamics that are usually treated separately.
Namely,
\begin{enumerate}
\item \emph{Totalization of thermodynamic observables:} 
Expressions involving division by zero or indeterminate forms 
become total wheel-valued maps, where $\infty$ denotes 
the smooth maximally mixed bridge ($\beta = 0$) and $\bot$ 
serves as an algebraic diagnostic of physical indeterminacy 
(degenerate spectra, unpopulated levels, path-dependent 
limits, or colliding $T = 0^{\pm}$ boundaries).

\item \emph{Projective unification of potentials and Maxwell 
relations:} Lifting $\WR$ to its underlying two-dimensional 
space of homogeneous coordinates (the fraction cone of 
Carlstr\"{o}m's construction) unites all energy potentials 
and Massieu potentials as affine slices of a single 
degree-one homogeneous master potential $\Phi_{\GC}$. 
The resulting projective Maxwell relations remain nonsingular 
across $T = \infty$, while Carlstr\"{o}m's non-cancellation 
defect terms ($0T$ and $0(/T)$) automatically guard against 
illegal division across chart boundaries.
\item \emph{Geometric clarity for the laws of thermodynamics:} 
On the thermodynamic wheel, the Second Law is a directed 
flow along the punctured rim $S^{1} \setminus \{0\}$; 
Carnot's theorem unifies positive, infinite, and negative 
reservoir temperatures in one algebraic expression; and 
the Third Law---along with a mirror Third Law at 
$T \to 0^{-}$---emerges naturally from the contrast between 
the algebraic symmetry of $0 \leftrightarrow \infty$ on $\WR$ 
and the analytic asymmetry of the Boltzmann factor 
$e^{-(/T)H}$ at its two poles.
\end{enumerate}

The paper is written for physicists with a graduate background 
in statistical mechanics; no prior familiarity with wheel theory 
or projective geometry is assumed. All algebraic definitions, 
geometric terms (such as homogeneous coordinates, projective 
cones, and affine slices), and derivations are explained from 
first principles.

The remainder of the paper is organized as follows. 
Section~\ref{sec:algebra} introduces Carlstr\"{o}m's wheel 
axioms, constructs the real wheel of fractions $\WR$, derives 
the defect calculus governing weakened cancellation, and 
identifies the four algebraic loci of the thermodynamic wheel. 
Section~\ref{sec:statmech} formulates canonical statistical 
mechanics for finite discrete spectra on $\WR$ and applies 
it to several physical quantities that are undefined in 
$\R$ yet well-defined on $\WR$. Section~\ref{sec:potentials} 
proves the wheel bridge theorems linking Helmholtz and 
Massieu potentials, introduces the projective cone and 
homogeneous master potentials, and explains how the energy 
and Massieu representations emerge as affine 
slices. Section~\ref{sec:maxwell} derives the four projective 
Maxwell relations and demonstrates how they reduce 
to standard caloric equations of state and nonsingular 
$T = \infty$ identities. Section~\ref{sec:laws} presents 
entropy, the Second Law, the unified Carnot theorem 
(paying careful attention to the sign-induced reversal 
of inequalities in the purely negative-temperature regime), 
and the Third Law on the wheel. Section~\ref{sec:dimer} 
illustrates the proposed approach on an exactly solvable 
interacting two-spin Ising dimer, including a non-zero 
Maxwell relation evaluated directly on the $T = \infty$ 
bridge. Section~\ref{sec:discussion} discusses 
the limitations and potential extensions 
of the formalism, and three appendices provide explicit derivations:
Appendix~\ref{app:proofs} proves the wheel defect and bridge
theorems directly from Carlstr\"{o}m's axioms,
Appendix~\ref{app:concavity} proves the maximum-entropy and
strict-concavity identities for $S(U)$, and
Appendix~\ref{app:dimer} derives the closed-form projective
potentials and observables for the Ising dimer.

\section{Algebraic Foundations: Carlstr\"{o}m's Wheel $\WR$}
\label{sec:algebra}

In a field \cite{wiki_field_math} such as $\R$, every non-zero 
element has a multiplicative inverse, while $0$ cannot have 
one without collapsing the entire ring: if $0 \cdot 0^{-1} = 1$, 
then for any $x \in \R$ one obtains 
$x = x \cdot 1 = x \cdot 0 \cdot 0^{-1} = 0 \cdot 0^{-1} = 1$. 
The culprit in that collapse is the unconditional identity 
$0 \cdot x = 0$. Wheel theory \cite{Setzer1997,Carlstrom2004} 
avoids this collapse by replacing binary division with a unary 
inversion operation, denoted by $/$, and weakening the familiar 
field identities $0 \cdot x = 0$, $x - x = 0$, and $x / x = 1$ in 
a precisely controlled way.\footnote{For instance, 
the unconditional identity $0 \cdot x = 0$ is replaced with
\[
0 \cdot x = 
\begin{cases} 
      0, & \text{if and only if \;} x \in \R, \\
      \bot, & \text{if and only if \;} x \in \{\infty, \bot\},
   \end{cases}
\]
etc.; see below.
}

\subsection{Axioms of a wheel}
\label{subsec:axioms}

Recall that a \emph{commutative monoid} $(M, \star, e)$ is 
simply a set $M$ equipped with an associative, commutative 
binary operation $\star$ and an identity element $e$ satisfying 
$e \star x = x$, without requiring inverses.\footnote{For example, 
the set of natural numbers $\N = \{0, 1, 2, \dots\}$ is 
a commutative monoid under addition ( with identity element 0) 
or multiplication (with identity element 1). Also, the set of positive 
integers $\N \setminus \{0\}$ is a commutative monoid 
under multiplication (with identity element 1).}

\begin{definition}[Carlstr\"{o}m \cite{Carlstrom2004}]
A \emph{wheel} is an algebraic structure $(\W, 0, 1, +, \cdot, /)$ 
in which $(\W, +, 0)$ and $(\W, \cdot, 1)$ are commutative 
monoids, and the unary operation $x \mapsto /x$ satisfies 
the following eight axioms for all $x, y, z \in \W$:
\begin{align}
//x &= x, \label{eq:W1} \\
/(xy) &= (/x)(/y), \label{eq:W2} \\
(x + y)z + 0z &= xz + yz, \label{eq:W3} \\
(x + yz)/y &= x/y + z + 0y, \label{eq:W4} \\
0 \cdot 0 &= 0, \label{eq:W5} \\
(x + 0y)z &= xz + 0y, \label{eq:W6} \\
/(x + 0y) &= /x + 0y, \label{eq:W7} \\
0/0 + x &= 0/0. \label{eq:W8}
\end{align}
Here $x/y$ is shorthand for product $x \cdot (/y)$. 
We define the distinguished elements
\begin{equation}
\infty \equiv /0, \qquad \bot \equiv 0/0 = 0 \cdot \infty,
\end{equation}
where $\bot$ is called \emph{nullity}.
\end{definition}

For a physicist encountering Eqs.~\eqref{eq:W1}--\eqref{eq:W8} 
for the first time, the easiest way to read them is to note that 
terms of the form $0y$ act as \emph{singularity trackers} 
(or \emph{defect terms}). Whenever $y$ is an ordinary finite 
real number, $0y = 0$, and every axiom reduces to ordinary 
arithmetic: Eq.~\eqref{eq:W3} becomes ordinary distributivity 
$(x+y)z = xz + yz$, Eq.~\eqref{eq:W4} becomes 
$(x+yz)/y = x/y + z$, and Eqs.~\eqref{eq:W6}--\eqref{eq:W7} 
become trivial identities. 
When $y$ is $\infty$ or $\bot$, however, $0y = \bot$, and 
the defect term automatically propagates nullity through 
the equation rather than allowing a silent contradiction.

\subsection{The real wheel of fractions $\WR$}
\label{subsec:fractions}

To work with real-valued physical variables, we construct 
the \emph{real wheel of fractions}, $\WR$ 
(denoted $\odot_{\R^{\times}} \R$ in Carlstr\"{o}m's 
general wheel-of-fractions notation \cite{Carlstrom2004}). 
Note that we are \emph{not} abandoning the real number 
field $\R$ or reconstructing it from scratch; rather, we take 
$\R$---together with its ordinary arithmetic, order, and 
Cauchy/Dedekind completeness---as already given. If one 
forms formal fractions $(a, b) \in \R^{2}$ while forbidding 
zero denominators ($b \ne 0$), one simply recovers $\R$. 
Carlstr\"{o}m's construction applies the same fraction-pair 
recipe to \emph{all} of $\R^{2}$ without excluding $b = 0$. 
This accomplishes two things at once: it embeds the complete 
field $\R$ faithfully inside a concrete model of 
Axioms~\eqref{eq:W1}--\eqref{eq:W8} (compactifying $\R$ 
into a circle $S^{1}$ while adjoining $\bot$), and it exposes 
the un-quotiented coordinate plane $\R^{2}$ that will later 
unify thermodynamic potentials in Sec.~\ref{sec:potentials}.

Explicitly, consider the Euclidean plane $\R^{2}$ of ordered 
pairs $(a, b)$ of real numbers, where $a$ plays the role of 
a numerator and $b$ plays the role of a denominator, and 
let $\R^{\times} \equiv \R \setminus \{0\}$ denote 
the multiplicative group of non-zero real numbers. We 
define an equivalence relation $\sim$ on all of $\R^{2}$ 
(including the origin $(0,0)$) by declaring two pairs equivalent 
if they differ by a common \emph{non-zero} real scale factor,
\begin{equation}
(a, b) \sim (s a, s b) \qquad \text{for some } s \in \R^{\times}.
\label{eq:equiv}
\end{equation}
For example, $(1, 2) \sim (3 \cdot 1, 3 \cdot 2) = (3, 6)$ via 
$s = 3 \in \R^{\times}$. Denote the equivalence class (bundle 
of mutually equivalent pairs) containing $(a, b)$ by $[a, b]$. 
In standard mathematical notation, \emph{factoring} 
(or \emph{quotienting}) a set $X$ by an equivalence relation 
$\sim$ produces the \emph{quotient set} $X/\!\sim$ whose 
elements are the equivalence classes; when the relation comes 
from the scaling action of a group such as $\R^{\times}$, one 
writes $\R^{2}/\R^{\times}$ interchangeably with $\R^{2}/\!\sim$. 
The real wheel is therefore the quotient set 
$\WR \equiv \R^{2}/\!\sim \,=\, \R^{2}/\R^{\times}$. Notice 
that this set naturally decomposes into three pieces:
\begin{enumerate}
\item \emph{Finite real numbers ($b \ne 0$):} Setting 
$s = b^{-1} \in \R^{\times}$ in Eq.~\eqref{eq:equiv} 
normalizes $[a, b] = [a/b, 1]$, which we identify with 
the ordinary real number $x = a/b \in \R$. In particular, 
$0 = [0, 1]$ and $1 = [1, 1]$. Under this identification, 
$\R$ sits inside $\WR$ with all of its usual algebraic and 
completeness properties intact.

\item \emph{The single unsigned infinity ($b = 0, a \ne 0$):} 
Setting $s = a^{-1} \in \R^{\times}$ collapses \emph{every} 
pair $(a, 0)$ with $a \ne 0$ to the single equivalence class 
$\infty \equiv [1, 0]$. Because $s = -1 \in \R^{\times}$ is 
allowed, $[-1, 0] = [1, 0]$, so $-\infty$ and $+\infty$ are 
identical; adjoining this single point turns the complete line 
$\R$ into a compact circle $S^{1}$ (Sec.~\ref{subsec:topology}).

\item \emph{Nullity ($a = 0, b = 0$):} The origin $(0,0)$ is 
invariant under all rescalings and forms a singleton equivalence 
class $\bot \equiv [0, 0]$. (As we show in 
Sec.~\ref{rem:topology_calculus}, $\WR$ is non-Hausdorff 
at $\bot$, so metric notions such as Cauchy completeness 
do not extend to the hub.)
\end{enumerate}

The wheel operations on $\WR$ are \emph{defined} directly on 
representatives of the equivalence classes by ordinary fraction 
rules, without ever forbidding zero denominators,
\begin{align}
[a, b] + [c, d] &= [ad + bc,\; bd]  
\qquad \text{(common denominator rule)}, 
\label{eq:frac_add} \\
[a, b] \cdot [c, d] &= [ac,\; bd] 
\qquad \text{(fraction multiplication rule)}, 
\label{eq:frac_mul} \\
/[a, b] &= [b, a] \qquad \text{(inverse of fraction rule)}. 
\label{eq:frac_inv}
\end{align}
One verifies immediately that 
Eqs.~\eqref{eq:frac_add}--\eqref{eq:frac_inv} are independent 
of the choice of representatives under Eq.~\eqref{eq:equiv} 
and satisfy all eight axioms 
\eqref{eq:W1}--\eqref{eq:W8} 
\cite{Carlstrom2004}.\footnote{For instance, Axiom~\eqref{eq:W7} 
can be checked directly on pairs $x = [a, b]$ and $y = [c, d]$, with 
$a, b, c, d \in \R$, as follows: since $0y = [0,1] \cdot [c, d] = [0, d]$, 
we have $x + 0y = [ad, bd]$, whose wheel inverse is 
$[bd, ad] = [b, a] + [0, d] = /x + 0y$.}  
Negation is defined via the element $-1 \equiv [-1, 1]$ 
as $-x \equiv (-1)x$, and subtraction as $x - y \equiv x + (-1)y$. 
In terms of pairs, $-[a, b] = [-a, b]$.

Let us check how the boundary elements behave under 
Eqs.~\eqref{eq:frac_add}--\eqref{eq:frac_inv}:
\begin{itemize}
\item $/0 = /[0, 1] = [1, 0] = \infty$, and 
$/\infty = /[1, 0] = [0, 1] = 0$.
\item $-\infty = [-1, 0] = [1, 0] = \infty$.

\item For any finite $a \in \R^{\times}$: 
$a \cdot \infty = [a, 1][1, 0] = [a, 0] = [1, 0] = \infty$; 
and for any finite $a \in \R$ (including $a = 0$): 
$a + \infty = [a, 1] + [1, 0] = [1, 0] = \infty$.

\item $\infty + \infty = [1, 0] + [1, 0] 
= [1\cdot 0 + 0 \cdot 1, 0 \cdot 0] = [0, 0] = \bot$. 
Physically, because $+\infty$ and $-\infty$ are glued 
together, $\infty + \infty$ is indistinguishable from 
$\infty - \infty$ and must yield nullity.

\item $0 \cdot \infty = [0, 1][1, 0] = [0, 0] = \bot$, 
and $\infty/\infty = [1, 0][0, 1] = [0, 0] = \bot$.

\item For any $x = [a, b] \in \WR$: 
$x + \bot = [0, 0] = \bot$, 
$x \cdot \bot = [0, 0] = \bot$, and $/\bot = [0, 0] = \bot$.
\end{itemize}

\subsection{Projective rim versus affine endpoints}
\label{subsec:topology}

Before proceeding, let us contrast two classic ways of 
compactifying the real line $\R$ 
\cite{mathworld_affine, Binmore1981, mathworld_projective}:
\begin{itemize}
\item The \emph{affinely extended real line}, 
$\overline{\R} = \R \cup \{-\infty, +\infty\} \cong [-1, 1]$ 
(denoted by $[-\infty,+\infty]$ in \cite{Binmore1981}), appends 
two distinct endpoints to form a closed line segment (the 
\emph{two-point compactification}). This preserves the global 
order relation $-\infty \leq x \leq +\infty$, but forces $T$ to 
jump across the entire interval when passing from positive to 
negative temperatures.

\item The \emph{projectively extended real line}, 
$\R P^{1} = \R \cup \{\infty\} \cong S^{1}$ (denoted by 
$\R^{\sharp}$ in \cite{Binmore1981}),  glues $-\infty$ and 
$+\infty$ into a single point $\infty$ to form a circle 
(the \emph{one-point compactification} \cite{mathworld_projective}). 
In projective geometry, $\R P^{1}$ is precisely the set of all lines 
through the origin in $\R^{2}$, i.e., $(\R^{2} \setminus \{(0,0)\})/\R^{\times}$.
\end{itemize}
The real wheel $\WR = \R^{2}/\R^{\times}$ is simply the 
projective circle $S^{1} = \R P^{1}$ (the \emph{rim}) augmented 
by the equivalence class of the origin $(0,0) \mapsto \bot$ 
(the \emph{hub}). Notice that the unary inversion $x \mapsto /x$ 
acts on $\R^{2}$ by swapping the two coordinates 
$(a, b) \mapsto (b, a)$. Geometrically, this is a reflection of 
the circular rim $S^{1}$ that fixes the two points $\pm 1$, 
exchanges the antipodal poles $0 \leftrightarrow \infty$, and 
leaves the hub $\bot$ fixed.

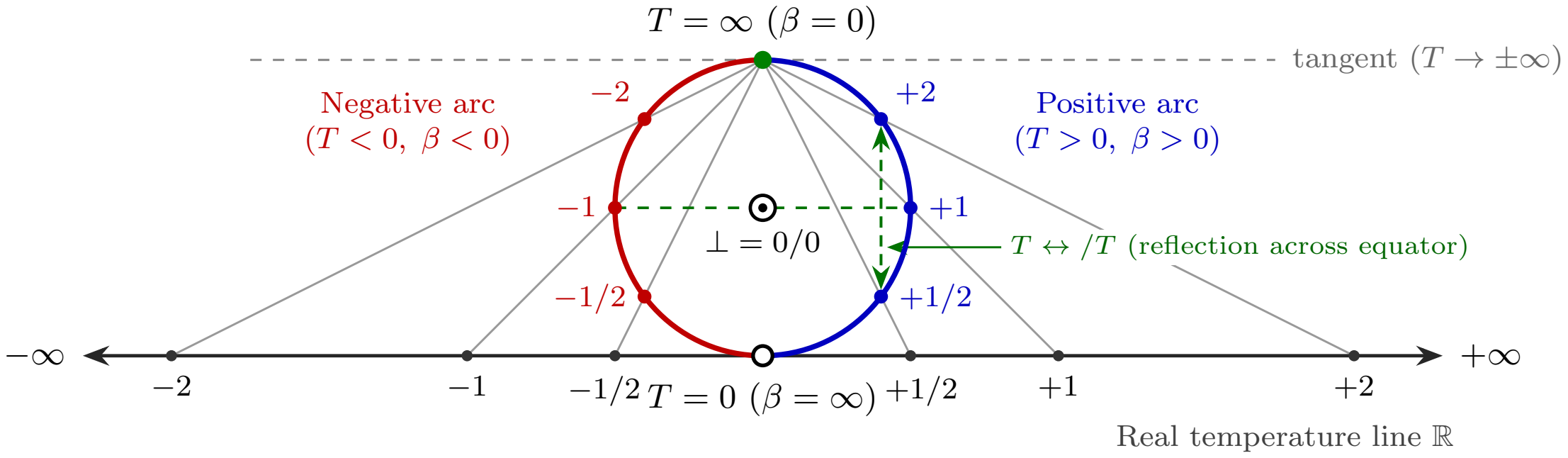
\begin{figure*}[t]
\centering
\begin{tikzpicture}[scale=0.92, >=Stealth, font=\small]
  \draw[dashed, black!45, line width=0.6pt] (-5.2, 3.0) -- (5.2, 3.0);
  \node[anchor=west, black!60, font=\footnotesize] at (5.25, 3.0) {tangent ($T \to \pm\infty$)};

  \draw[black!40, line width=0.55pt] (0, 3.0) -- (-6.0, 0);
  \draw[black!40, line width=0.55pt] (0, 3.0) -- (-3.0, 0);
  \draw[black!40, line width=0.55pt] (0, 3.0) -- (-1.5, 0);
  \draw[black!40, line width=0.55pt] (0, 3.0) -- (1.5, 0);
  \draw[black!40, line width=0.55pt] (0, 3.0) -- (3.0, 0);
  \draw[black!40, line width=0.55pt] (0, 3.0) -- (6.0, 0);

  \draw[<->, black!85, line width=0.9pt] (-6.9, 0) -- (6.9, 0);
  \node[anchor=east, font=\small] at (-6.95, 0) {$-\infty$};
  \node[anchor=west, font=\small] at (6.95, 0) {$+\infty$};
  \node[anchor=north, font=\footnotesize, black!75] at (5.3, -0.58) {Real temperature line $\R$};

  \foreach \x/\lab in {-6.0/{$-2$}, -3.0/{$-1$}, -1.5/{$-1/2$\,\,\,\,}, 1.5/{\,\,\,\,$+1/2$}, 3.0/{$+1$}, 6.0/{$+2$}} {
    \fill[black!80] (\x, 0) circle (1.6pt);
    \node[anchor=north, font=\footnotesize] at (\x, -0.08) {\lab};
  }

  \draw[dashed, green!45!black, line width=0.7pt] (-1.5, 1.5) -- (1.5, 1.5);

  \draw[<->, densely dashed, green!45!black, line width=0.75pt] (1.2, 2.33) -- (1.2, 0.67);
  \draw[->, green!45!black, line width=0.55pt] (2.42, 1.10) -- (1.26, 1.10);
  \node[fill=white, inner sep=1.2pt, anchor=west, text=green!40!black, font=\scriptsize] at (2.46, 1.10) {$T \leftrightarrow /T$ (reflection across equator)};
  
  \draw[blue!75!black, line width=1.4pt] (0, 0) arc (-90:90:1.5);
  \draw[red!75!black, line width=1.4pt] (0, 3.0) arc (90:270:1.5);

  \fill[red!75!black] (-1.2, 2.4) circle (2.0pt);
  \fill[red!75!black] (-1.5, 1.5) circle (2.0pt);
  \fill[red!75!black] (-1.2, 0.6) circle (2.0pt);
  \fill[blue!75!black] (1.2, 2.4) circle (2.0pt);
  \fill[blue!75!black] (1.5, 1.5) circle (2.0pt);
  \fill[blue!75!black] (1.2, 0.6) circle (2.0pt);

  \node[anchor=south east, red!75!black, font=\footnotesize] at (-1.22, 2.42) {$-2$};
  \node[anchor=east, red!75!black, font=\footnotesize] at (-1.56, 1.5) {$-1$};
  \node[anchor=east, red!75!black, font=\footnotesize] at (-1.26, 0.58) {$-1/2$};
  \node[anchor=south west, blue!75!black, font=\footnotesize] at (1.22, 2.42) {$+2$};
  \node[anchor=west, blue!75!black, font=\footnotesize] at (1.56, 1.5) {$+1$};
  \node[anchor=west, blue!75!black, font=\footnotesize] at (1.26, 0.58) {$+1/2$};

  \fill[green!50!black] (0, 3.0) circle (2.6pt);
  \node[anchor=south, font=\small] at (0, 3.08) {$T = \infty$ ($\beta = 0$)};

  \fill[white] (0, 0) circle (2.8pt);
  \draw[black, line width=1.0pt] (0, 0) circle (2.8pt);
  \node[anchor=north, font=\small] at (0, -0.14) {$T = 0$ ($\beta = \infty$)};

  \fill[white] (0, 1.5) circle (3.6pt);
  \draw[black, line width=0.9pt] (0, 1.5) circle (3.6pt);
  \fill[black] (0, 1.5) circle (1.3pt);
  \node[fill=white, inner sep=1pt, anchor=north, font=\footnotesize] at (0, 1.33) {$\bot = 0/0$};

  \node[red!75!black, font=\footnotesize, align=center] at (-3.6, 2.35) {Negative arc\\($T < 0,\; \beta < 0$)};
  \node[blue!75!black, font=\footnotesize, align=center] at (3.6, 2.35) {Positive arc\\($T > 0,\; \beta > 0$)};
\end{tikzpicture}
\caption{\label{fig:stereographic} Stereographic projection of 
the real temperature line $\R$ onto the circular rim 
$S^{1} = \R P^{1} = \R \cup \{\infty\}$ of the real thermodynamic 
wheel $\WR = S^{1} \cup \{\bot\}$. The circle of diameter $2R$ 
sits tangent to the real $T$-line at the South pole $T = 0$ 
($\beta = \infty$). Straight rays emanating from the North pole 
$T = \infty$ ($\beta = 0$) map each finite point $T \in \R$ bijectively 
onto the circle; as $T \to +\infty$ or $T \to -\infty$, the rays approach 
the horizontal tangent at the North pole, gluing $+\infty$ and 
$-\infty$ into the single unsigned wheel point $\infty$. Under 
this stereographic geometry, the wheel inversion 
$T \leftrightarrow \beta = /T$ acts as a vertical reflection across 
the dashed horizontal equator passing through the fixed points 
$T = \pm 1$ (illustrated by the vertical arrow pairing $T = +2$ 
with $/T = +1/2$, and exchanging the poles 
$0 \leftrightarrow \infty$). The absorbing nullity hub 
$\bot = 0/0$ is drawn schematically off the rim at the center 
of the circle (its non-Hausdorff quotient topology is analyzed 
in Sec.~\ref{rem:topology_calculus}).}
\end{figure*}

Figure~\ref{fig:stereographic} illustrates this one-point 
compactification via stereographic projection from the 
infinite-temperature North pole onto the real $T$-line. 
Note that this stereographic circle is closely related in spirit 
to the circular temperature diagrams found in classic texts 
on negative temperatures, such as Fig.~38 in Bazarov's 
\emph{Thermodynamics} \cite{Bazarov1964} (which served 
as our original motivation), extended here to display both 
the equatorial reflection $T \leftrightarrow /T$ and the nullity 
hub $\bot = 0/0$.

\subsection{The defect calculus and algebraic partition of $\WR$}
\label{subsec:defects}

Every departure from field arithmetic on a wheel is quantified 
by four identities, whose proofs from Axioms 
\eqref{eq:W1}--\eqref{eq:W8} are given in Appendix~\ref{app:proofs}.

\begin{proposition}[Wheel defect identities]
\label{prop:defects}
In any wheel $\W$ with an element $-1$ satisfying $1 + (-1) = 0$ 
(with negation $-x \equiv (-1)x$ and subtraction 
$x - y \equiv x + (-y)$), the following hold for all $x, y \in \W$:
\begin{align}
0(xy) &= 0x + 0y, \label{eq:defect_prod} \\
\bot \cdot x &= \bot, \qquad /\bot = \bot, 
\qquad \bot + x = \bot, \label{eq:nullity_abs} \\
x - x &= 0x + 0x = 0x^{2}, \label{eq:add_cancel} \\
x \cdot (/x) &= 1 + 0x + 0(/x) = 1 + 0(x/x). 
\label{eq:mul_cancel}
\end{align}
Moreover, on the real wheel of fractions $\WR$, we have 
$0x^{2} = 0x$ for all $x \in \WR$, so Eq.~\eqref{eq:add_cancel} 
simplifies to $x - x = 0x$.
\end{proposition}

Evaluating the two defect indicators $0T$ and $0(/T)$ on 
$\WR$ shows that $0T = 0$ if and only if $T \in \R$, and 
$0T = \bot$ if and only if $T \in \{\infty, \bot\}$. Dually, $0(/T) = 0$ 
if and only if $T \in (\R \setminus \{0\}) \cup \{\infty\} 
= S^{1} \setminus \{0\}$, and $0(/T) = \bot$ if and only if 
$T \in \{0, \bot\}$. These two algebraic conditions partition 
$\WR$ into the four domains summarized in Table~\ref{tab:loci}.

\begin{table*}[t]
\caption{\label{tab:loci} Algebraic structure of the thermodynamic
wheel $\WR = \R \cup \{\infty, \bot\}$ governed by the
Carlstr\"{o}m defect indicators $0T$ and $0(/T)$. Top block: the
two overlapping affine coordinate charts covering the rim $S^{1}$.
Bottom block: the four mutually disjoint atomic loci partitioning
all of $\WR$.}
\begin{ruledtabular}
\begin{tabular}{llll}
Algebraic locus & Wheel condition & Subset of $\WR$
& Thermodynamic role \\
\hline
Energy chart ${\cal U}_{0}$ & $0T = 0$ & $\R$
& Finite temperatures; domain of energy potentials $F, G$ \\
Massieu chart ${\cal U}_{\infty}$ & $0(/T) = 0$
& $S^{1} \setminus \{0\}$
& Punctured rim; analytic domain of Gibbs states and $\Psi$ \\
\hline
Regular overlap $\W^{\times}$ & $0T = 0,\; 0(/T) = 0$
& $\R \setminus \{0\}$
& Invertible region where $F = -T\Psi$ holds without defect \\
Infinite-$T$ bridge $\{\infty\}$ & $0T = \bot,\; 0(/T) = 0$
& $\{\infty\}$
& Smooth maximally mixed state ($\beta = 0$, $\rho = \Id/N$) \\
Zero-$T$ seam $\{0\}$ & $0T = 0,\; 0(/T) = \bot$ & $\{0\}$
& Physical tear separating $T \to 0^{+}$ and $T \to 0^{-}$ \\
Nullity hub $\{\bot\}$ & $0T = \bot,\; 0(/T) = \bot$ & $\{\bot\}$
& Indeterminate temperature (degenerate $H$, colliding limits)
\end{tabular}
\end{ruledtabular}
\end{table*}

This decomposition is the algebraic backbone of the entire paper:
the four disjoint atomic loci $\W^{\times}$, $\{\infty\}$, $\{0\}$,
and $\{\bot\}$ partition $\WR$ completely, while
${\cal U}_{0} = \W^{\times} \cup \{0\}$ and
${\cal U}_{\infty} = \W^{\times} \cup \{\infty\}$ are the two
standard affine coordinate charts\footnote{In the sense of
differential geometry, which should not be confused with capital
$U$ used to denote the internal energy of the system.} covering
the projective circle $S^{1} = {\cal U}_{0} \cup {\cal U}_{\infty}$,
overlapping on ${\cal U}_{0} \cap {\cal U}_{\infty} = \W^{\times}$
with the hub $\{\bot\}$ lying outside both charts.

\section{Discrete-Spectrum Statistical Mechanics on the Wheel}
\label{sec:statmech}

\subsection{Gibbs states on the punctured rim $S^{1} \setminus \{0\}$}
\label{subsec:gibbs}

Throughout this paper, we consider a quantum system with a
finite-dimensional Hilbert space $\mathcal{H}$ of dimension
$N \ge 2$ and a Hermitian Hamiltonian $H$ possessing $K \ge 2$
distinct, strictly ordered discrete energy eigenvalues,
\begin{equation}
E_{1} < E_{2} < \dots < E_{K},
\qquad
H = \sum_{k=1}^{K} E_{k} \Pi_{k},
\label{eq:spectrum}
\end{equation}
where $\Pi_{k}$ is the orthogonal projector onto the eigenspace of
energy $E_{k}$ and $g_{k} \equiv \Tr(\Pi_{k}) \in \N \setminus \{0\}$
is its degeneracy, satisfying $\sum_{k=1}^{K} g_{k} = N$. In
particular, $E_{1}$ ($g_{1}, \Pi_{1}$) is the ground level and
$E_{K}$ ($g_{K}, \Pi_{K}$) is the ceiling level. We exclude the
completely degenerate case $K = 1$ ($H = E_{0}\Id$) from the
regular rim; as shown in Sec.~\ref{subsec:examples}, completely
degenerate Hamiltonians live naturally at the hub $\bot$. (The
extension to the thermodynamic limit $N \to \infty$ is discussed
in Sec.~\ref{sec:discussion}.)

Setting Boltzmann's constant $k_{\mathrm{B}} = 1$, we
\emph{postulate} that temperature $T \in \WR$ and inverse
temperature (``coldness'') $\beta \in \WR$ are related by the
wheel involution,
\begin{equation}
\beta = /T, \qquad T = /\beta.
\label{eq:T_beta_duality}
\end{equation}
For any $T$ in the Massieu chart
${\cal U}_{\infty} = S^{1} \setminus \{0\}$, the inverse
temperature $\beta = /T$ is a finite real number ($\beta \in \R$).
Because the spectrum of $H$ is finite and bounded both below and
above, the canonical partition function and canonical Gibbs
density operator,
\begin{equation}
Z(T) = \Tr\!\left(e^{-(/T)H}\right)
= \sum_{k=1}^{K} g_{k} e^{-(/T)E_{k}},
\qquad
\rho(T) = \frac{e^{-(/T)H}}{Z(T)}
= \sum_{k=1}^{K} \frac{e^{-(/T)E_{k}}}{Z(T)} \Pi_{k},
\label{eq:gibbs}
\end{equation}
are well-defined, strictly positive, and real-analytic on the
entire punctured rim $S^{1} \setminus \{0\}$. Letting
$P_{k}(T) \equiv \Tr[\rho(T)\Pi_{k}] = g_{k} e^{-(/T)E_{k}}/Z(T)$
denote the total occupation probability of level $k$ (so each
individual eigenstate within level $k$ carries probability
$p_{k}(T) = P_{k}(T)/g_{k}$), the internal energy and von Neumann
entropy read
\begin{align}
U(T) &= \Tr[\rho(T) H] = \sum_{k=1}^{K} P_{k}(T) E_{k},
\label{eq:U_deg} \\
S(T) &= -\Tr[\rho(T) \ln \rho(T)]
= -\sum_{k=1}^{K} P_{k}(T) \ln\!\left(\frac{P_{k}(T)}{g_{k}}\right).
\label{eq:S_deg}
\end{align}

Let us trace $\rho(T)$, $U(T)$, and $S(T)$ continuously around
the rim $S^{1}$:
\begin{itemize}
\item \emph{Positive arc ($T \in (0, +\infty)$,
$\beta \in (0, +\infty)$):} Standard thermal equilibrium with
$E_{1} < U < \bar{E}$ and $\ln g_{1} < S < \ln N$, where
$\bar{E} \equiv N^{-1}\Tr(H) = N^{-1}\sum_{k=1}^{K} g_{k} E_{k}$
is the degeneracy-weighted arithmetic mean of the spectrum.

\item \emph{Smooth infinite-temperature bridge ($T = \infty$,
$\beta = /\infty = 0$):} Using $/\infty = 0$ in 
Eq.~\eqref{eq:gibbs} gives $e^{-0 \cdot H} = \Id$ and
$Z(\infty) = \sum_{k=1}^{K} g_{k} = N$, corresponding to 
the maximally mixed state ($P_{k} = g_{k}/N$, $p_{k} = 1/N$),
\begin{equation}
\rho(\infty) = \frac{\Id}{N}, \qquad
U(\infty) = \bar{E}, \qquad
S(\infty) = \ln N.
\end{equation}
Because $Z(\beta)$ is an entire function of $\beta \in \C$ with
$Z(0) = N > 0$ (and $\rho(\beta) = e^{-\beta H}/Z(\beta)$ is
therefore holomorphic in a complex neighborhood of $\beta = 0$,
away from complex Fisher zeros), every thermodynamic expectation
value is real-analytic ($C^{\omega}$) right across the pole
$T = \infty$. Identifying $+\infty$ and $-\infty$ into one point
on the rim therefore mirrors the topology of equilibrium state
space.

\item \emph{Negative arc ($T \in (-\infty, 0)$,
$\beta \in (-\infty, 0)$):} Population-inverted Gibbs states with
$\bar{E} < U < E_{K}$ and $\ln g_{K} < S < \ln N$, where
higher-energy eigenstates have larger per-state occupation
probabilities $p_{k}$ than lower-energy eigenstates.

\item \emph{Zero-temperature seam ($T = 0$, $\beta = /0 = \infty$):}
Approaching $T = 0$ from the two sides of the rim produces two
distinct limiting density matrices:
\begin{equation}
\lim_{T \to 0^{+}} \rho(T) = \frac{\Pi_{1}}{g_{1}}, \qquad
\lim_{T \to 0^{-}} \rho(T) = \frac{\Pi_{K}}{g_{K}}.
\label{eq:T0_limits}
\end{equation}
Since $E_{1} < E_{K}$, the projectors $\Pi_{1}$ and $\Pi_{K}$ are
mutually orthogonal ($\Pi_{1}\Pi_{K} = 0$), so the two limits
never agree. Because $\beta = /0 = \infty$ on $\WR$ is unsigned,
the Gibbs map $\rho(T)$ cannot be continuously assigned a single
value at $T = 0$; its wheel extension maps the unsigned limit at
$T = 0$ to $\bot$.
\end{itemize}

This reveals the central geometric fact of the thermodynamic 
wheel: although the algebraic involution $T \leftrightarrow /T$ 
treats the two poles $T = \infty$ and $T = 0$ symmetrically, 
the physics of the Boltzmann factor completely breaks that 
symmetry. The pole $T = \infty$ is a smooth, traversable bridge, 
whereas the pole $T = 0$ is a topological puncture where 
the ground subspace and ceiling subspace fail to meet.

\subsection{Physical quantities undefined in $\R$, well-defined 
on $\WR$}
\label{subsec:examples}

A reformulation of statistical mechanics is most compelling 
when expressions that break down or require ad-hoc piecewise 
prescriptions in $\R$ are given meaningfully on 
$\WR$. Here we provide four prominent examples.

\subsubsection{Effective level-pair temperature $T_{ij}$}

For any state diagonal in the energy eigenbasis, 
$\rho = \sum_{n=1}^{N} p_{n} |E_{n}\rangle\langle E_{n}|$ 
with $p_{n} \ge 0$ and $\sum_{n} p_{n} = 1$, quantum 
thermodynamics and laser physics assign an effective 
temperature \cite{Purcell1956,Field1958,Scovil1959,Brunner2012} 
to each pair of levels $(i, j)$ via the Boltzmann ratio,
\begin{equation}
T_{ij} \equiv (E_{j} - E_{i}) \cdot \big/\ln\!\left(p_{i} \cdot /p_{j}\right),
\label{eq:Tij}
\end{equation}
where we extend the natural logarithm to the non-negative 
wheel elements $\R_{\ge 0} \cup \{\infty, \bot\}$ by 
$\ln(0) = \infty$ (unsigned pole), $\ln(\infty) = \infty$, and 
$\ln(\bot) = \bot$. 
Here $p_{i}$ and $p_{j}$ denote the occupation probabilities of
individual energy eigenstates $|n\rangle$ ($n = 1, \dots, N$,
counted with multiplicity). When a state populates each degenerate
eigenspace uniformly, $p_{k,r} = P_{k}/g_{k}$ for all
$r = 1, \dots, g_{k}$, the effective temperature between distinct
levels $E_{k}$ and $E_{l}$ explicitly carries the degeneracy ratio:
$T_{kl} = (E_{l} - E_{k}) \cdot
/\ln[(P_{k}/g_{k}) \cdot /(P_{l}/g_{l})]$, so saturation
($T_{kl} = \infty$) occurs at $P_{k}/P_{l} = g_{k}/g_{l}$.

In ordinary real arithmetic, Eq.~\eqref{eq:Tij} 
fails in several physically 
acceptable situations. On $\WR$, however, every case returns 
a physical diagnostic:
\begin{enumerate}
\item \emph{Saturated transition or laser threshold 
($E_{j} > E_{i}$, $p_{i} = p_{j} > 0$):} Here $p_{i} \cdot (/p_{j}) = 1$ 
and $\ln(1) = 0$, so $T_{ij} = (E_{j} - E_{i}) \cdot (/0) 
= (E_{j} - E_{i}) \cdot \infty = \infty$. The algebra directly 
assigns the infinite-temperature bridge without taking a limit.

\item \emph{Unpopulated excited pair ($p_{i} = p_{j} = 0$):} 
Common in any multi-level system near its ground state. 
Here $p_{i} \cdot (/p_{j}) = 0 \cdot \infty = \bot$, hence 
$T_{ij} = \bot$. Two empty levels carry zero statistical 
information about their relative thermal weight, and the wheel 
automatically encodes that indeterminacy.
\item \emph{One empty and one populated level 
($E_{j} > E_{i}$, $p_{i} > 0, p_{j} = 0$):} Here 
$p_{i} \cdot (/0) = \infty$, $\ln(\infty) = \infty$, and 
$T_{ij} = (E_{j} - E_{i}) \cdot (/\infty) = (E_{j} - E_{i}) \cdot 0 = 0$, 
diagnosing a zero-temperature (purely ground-weighted) pair. 
(Similarly, $p_{i} = 0, p_{j} > 0$ gives $p_{i}/p_{j} = 0$, 
$\ln(0) = \infty$, and $T_{ij} = 0$, diagnosing the unsigned 
zero-temperature boundary.)

\item \emph{Degenerate pair with equal populations 
($E_{j} = E_{i}$, $p_{i} = p_{j} > 0$):} Here $T_{ij} = 0 \cdot (/\ln 1) 
= 0 \cdot \infty = \bot$. Equal occupation of degenerate levels 
is consistent with \emph{every} temperature on the rim, so 
their pair temperature is  indeterminate.
\end{enumerate}
This gives a compact algebraic criterion for canonical 
equilibrium: a full-rank diagonal state ($p_{n} > 0$ for all $n$) 
is a Gibbs state at temperature $T \in S^{1} \setminus \{0\}$ if 
and only if $T_{ij} = T$ for every non-degenerate pair 
($E_{i} \ne E_{j}$) and $T_{ij} = \bot$ for every degenerate pair 
($E_{i} = E_{j}$).

\subsubsection{Paramagnetic response and the $(B, T) = (0, 0)$ singularity}

Consider $M$ non-interacting spin-$1/2$ particles in 
a uniform magnetic field $B \in \R$, with Hamiltonian 
\begin{equation}
H(B) = -\mu B \sum_{k=1}^{M} \sigma_{k}^{z}.
\end{equation}
On $\WR$, the magnetization per spin $m(B, T)$ and 
the zero-field isothermal susceptibility $\chi(T)$ are 
\begin{equation}
m(B, T) = \mu \tanh\!\big(\mu B \cdot (/T)\big), 
\qquad \chi(T) \equiv \left.\frac{\partial m}{\partial B}\right|_{B=0} 
= \mu^{2}(/T),
\label{eq:paramagnet}
\end{equation}
where $\tanh$ is extended to $\WR$ by setting 
$\tanh(\bot) = \bot$ and $\tanh(\infty) = \bot$ 
(since $\lim_{x \to +\infty}\tanh x = +1 \ne -1 
= \lim_{x \to -\infty}\tanh x$). Notice that no wheel 
differential calculus is required to obtain $\chi(T)$ in 
Eq.~\eqref{eq:paramagnet}. For any temperature on 
the punctured rim $T \in S^{1} \setminus \{0\}$ (including 
$T = \infty$), the inverse temperature $\beta = /T$ is an 
ordinary finite real number, so differentiating 
$m(B, T) = \mu\tanh(\mu \beta B)$ with respect to 
the ordinary real field $B \in \R$ is performed according to
standard rules of elementary calculus. The resulting 
closed-form Curie law $\chi(T) = \mu^{2}(/T)$ then 
algebraically extends to all 
of $\WR$ (including $T = 0$, where $m(B, 0) = \bot$ for 
all $B$ cannot itself be differentiated with respect to $B$).
Correspondingly,
\begin{itemize}
\item At $T = \infty$, Curie's law applies directly without 
the use of limits to give $\chi(\infty) = \mu^{2} \cdot 0 = 0$ 
and $m(B, \infty) = 0$. Passing continuously across $T = \infty$ 
into negative temperatures flips $\chi(T)$ smoothly from 
positive to negative, incorporating anti-alignment of 
population-inverted spins with the applied field.

\item At $(B, T) = (0, 0)$, the two-variable limit 
$\lim_{(B,T)\to(0,0)} \tanh(\mu B / T)$ does not exist in 
standard calculus: approaching along $B = 0$ first gives $0$, 
approaching along $T \to 0^{+}$ with $B > 0$ gives $+\mu$, 
approaching along $T \to 0^{-}$ with $B > 0$ gives $-\mu$, 
and approaching along the ray $B = c T$ yields any value 
$\mu \tanh(\mu c) \in (-\mu, \mu)$. On the wheel, direct 
calculation produces
\begin{equation}
m(0, 0) = \mu \tanh(0 \cdot \infty) = \mu \tanh(\bot) = \bot,
\end{equation}
while the Curie formula gives directly 
\begin{equation}
\chi(0) = \mu^{2} \cdot \infty = \infty,
\end{equation}
so the wheel algebra automatically separates the divergent 
sensitivity ($\infty$) from the path-dependent order 
parameter ($\bot$).
\end{itemize}

\subsubsection{Temperature of a completely degenerate Hamiltonian}

Consider a trivial or completely degenerate Hamiltonian 
$H = E_{0}\Id$ (for example, $M$ non-interacting spins at 
$B = 0$). Every normalized state has the same energy 
$U = E_{0}$, and the maximum-entropy equilibrium state is 
$\rho = \Id/N$ with fixed entropy $S = \ln N$, so any 
equilibrium variation corresponds to $\Delta U = 0$ and 
$\Delta S = 0$. In standard thermodynamics, the Clausius ratio 
$\Delta U / \Delta S$ (and its differential limit $T = dU/dS$) is 
undefined. On the wheel, both this ratio and every level-pair 
temperature in Eq.~\eqref{eq:Tij} give $T=0/0 = \bot$ (and 
$\beta = 0/0 = \bot$). Physically, a system with no energy 
splittings cannot exchange energy with any heat bath; placing 
it at the absorbing hub $\bot$ reflects the fact that it is 
simultaneously compatible with every temperature on the rim 
and thermally decoupled from all of them.\footnote{
Note the relation to the microcanonical ensemble: because a
completely degenerate Hamiltonian consists of a single energy
shell of multiplicity $N$, its uniform equilibrium state
$\rho = \Id/N$ is identical to a single-shell microcanonical state.
Unlike a general microcanonical system with multiple distinct
energy shells, where temperature is defined by comparing
adjacent shells via $\beta_{\mathrm{mc}} = \partial\ln\Omega/\partial E$
(Sec.~\ref{subsec:second_law}), a single-shell system has no
neighboring energies to compare, leaving both its canonical and
microcanonical temperatures at $\bot$.}

\subsubsection{Helmholtz energy versus Massieu potential at $T = \infty$}

For a general discrete system, the Helmholtz free energy 
$F(T) = U(T) - T S(T)$ at $T = \infty$ is 
$F(\infty) = \bar{E} - \infty \cdot \ln N = \infty$ whenever 
$N \ge 2$, and $F(\infty) = E_{1} - \infty \cdot 0 = \bot$ for 
a single-state system ($N = 1$, $S = 0$). By contrast, the Massieu 
free entropy $\Psi(T) \equiv S(T) - (/T)U(T) = \ln Z(T)$ at $T = \infty$ is 
\begin{equation}
\Psi(\infty) = \ln N - 0 \cdot \bar{E} = \ln N.
\end{equation}
This discrepancy between $F$ and $\Psi$ at the poles 
$T = \infty$ and $T = 0$ is not accidental; in the next 
section we show how wheel algebra and projective geometry 
unify both potentials into a single object.

\subsection{What stays in $\R$ and what requires $\WR$}
\label{subsec:scope}

Before moving to thermodynamic potentials and calculus, it is 
helpful to separate the quantities that reside permanently in 
ordinary real (or complex Hilbert-space) algebra from those 
that genuinely require the wheel extension:
\begin{enumerate}
\item \emph{Safe base layer (always in $\R$ or $\C^{N}$):} 
All microscopic inputs---the finite Hilbert space 
$\mathcal{H} \cong \C^{N}$, Hermitian operators $H_{0}$ 
and $\hat{X}_{a}$ (Sec.\ \ref{subsec:master_potential}), 
distinct energy eigenvalues $E_{1} < \dots < E_{K}$ with
degeneracies $g_{1}, \dots, g_{K}$ ($\sum_{k=1}^{K} g_{k} = N$),
spectral gaps, and external fields 
$\lambda_{a} \in \R$---remain ordinary real or complex objects 
throughout. Likewise, on the punctured rim 
$S^{1} \setminus \{0\}$, the density matrix $\rho$, partition 
function $Z > 0$, internal energy $U$, entropy $S$, energy 
variance $\Var_{T}(H)$, and Massieu potentials $\Psi$ all take 
finite real values, as do the homogeneous cone coordinates 
$(T_{1}, T_{0}, \Lambda)$ and master potentials 
$\Phi_{\GC}, \Phi_{\Can}$ introduced in Sec.~\ref{sec:potentials}.

\item \emph{Projective rim layer ($S^{1} = \R \cup \{\infty\}$):} 
The one-point compactification is needed to make absolute 
temperature $T$ continuous across population inversion (gluing 
$+\infty$ and $-\infty$ into $\infty = /0$), to turn 
$T \leftrightarrow \beta = /T$ into an involution, and to 
assign well-defined unsigned infinite values to $F(\infty)$ 
(for $N \ge 2$), $\chi(0)$, saturated pair temperatures $T_{ij}$, 
and boundary Carnot efficiencies.

\item \emph{Full wheel layer ($\WR = S^{1} \cup \{\bot\}$):} 
Nullity $\bot = 0/0$ and Carlstr\"{o}m's defect terms $0T$ and 
$0(/T)$ are specifically required whenever thermodynamic 
formulas encounter indeterminate $0/0$ or $0 \cdot \infty$ 
forms---degenerate Hamiltonians, empty or degenerate level 
pairs, path-dependent $(B, T) = (0, 0)$ limits, the unsigned $T = 0$ 
seam of $\rho(T)$, and coupled $T = \infty$ Carnot reservoirs---as 
well as to maintain algebraically sound chart-transition identities 
across all of $\WR$ (Theorem~\ref{thm:bridge} and 
Sec.~\ref{subsec:guarded}).
\end{enumerate}

\section{Wheel Potentials and Projective Unification}
\label{sec:potentials}

\subsection{Wheel bridge theorems between $F$ and $\Psi$}
\label{subsec:bridge}

Consider a finite-dimensional quantum system whose Hamiltonian 
$H(\lambda)$ depends smoothly on external mechanical or 
electromagnetic control parameters 
$\lambda = (\lambda_{1}, \dots, \lambda_{m}) \in \R^{m}$. 
In standard statistical mechanics, one freely converts between 
the Helmholtz free energy $F = U - TS$ and the Massieu free 
entropy $\Psi = S - (/T)U$ via $F = -T\Psi$ and $\Psi = -(/T)F$. 
However, when $T$ ranges over the entire wheel $\WR$, 
multiplying by $-T$ or $-(/T)$ is no longer unconditionally 
invertible because of Eq.~\eqref{eq:mul_cancel}. Applying 
Carlstr\"{o}m's axioms we get bridge identities that automatically 
record where the conversion fails.

\begin{theorem}[Wheel Helmholtz--Massieu bridge]
\label{thm:bridge}
Let $U, S \in \R$ and $T \in \WR$, and define $F \equiv U - TS$ 
and $\Psi \equiv S - (/T)U$ in $\WR$. Then the following identities 
hold for all $T \in \WR$:
\begin{align}
(-T)\Psi + 0T &= F + 0T + 0(/T), \label{eq:bridge_F} \\
-(/T)F + 0(/T) &= \Psi + 0T + 0(/T). \label{eq:bridge_Psi}
\end{align}
Equivalently, using Eq.~\eqref{eq:defect_prod}, the common defect 
on the right-hand sides may be written $0T + 0(/T) = 0(T/T)$.
\end{theorem}

The complete proof directly from Axioms 
\eqref{eq:W1}--\eqref{eq:W8} is given in 
Appendix~\ref{app:proofs}. Its physical content becomes 
transparent when examined across the loci of Table~\ref{tab:loci}:
\begin{itemize}
\item On the \emph{regular overlap} 
$\W^{\times} = \R \setminus \{0\}$, we have $0T = 0$ 
and $0(/T) = 0$, so 
Eqs.~\eqref{eq:bridge_F}--\eqref{eq:bridge_Psi} 
reduce verbatim to $F = -T\Psi$ and $\Psi = -(/T)F$.

\item At the \emph{infinite-temperature bridge} $T = \infty$, 
we have $0T = \bot$ and $0(/T) = 0$, so both sides of 
Eqs.~\eqref{eq:bridge_F}--\eqref{eq:bridge_Psi} are equal to 
$\bot$. Rather than yielding a spurious equality between 
a diverging free energy $F$ and a finite free entropy 
$\Psi = \ln N$, the defect term flags that the chart transition 
$\Psi \mapsto -T\Psi$ is singular at $T = \infty$.

\item At the \emph{zero-temperature seam} $T = 0$, we have 
$0T = 0$ and $0(/T) = \bot$, so both sides again give $\bot$, 
flagging the divergence of $\Psi$ as $T \to 0^{\pm}$.
\end{itemize}

\subsection{Calculus lifted to the homogeneous cone}
\label{subsec:cone}

To formulate differential thermodynamics---with its 
thermodynamic potentials, Maxwell relations, etc.---globally 
across $T = \infty$, we face a basic analytical obstacle: ordinary 
single-variable calculus cannot be performed directly on 
the wheel $\WR$ at $\infty$ or $\bot$. The standard difference 
quotient $[f(x+h) - f(x)]/h$ breaks down wherever addition 
or subtraction fails to cancel cleanly, since $\infty + h = \infty$ 
and $x - x = 0x = \bot$ at $x \in \{\infty, \bot\}$.

The fraction construction $\WR = \R^{2}/\R^{\times}$ 
of Sec.~\ref{subsec:fractions} provides the canonical way 
around this obstacle. Before identifying collinear pairs by 
the scaling equivalence $(a, b) \sim (s a, s b)$ via $s \in \R^{\times}$, 
every element $T = [T_{1}, T_{0}] \in \WR$ is represented by 
an ordinary pair of real numbers $(T_{1}, T_{0}) \in \R^{2}$, 
called \emph{homogeneous coordinates} for temperature,
\begin{equation}
T = [T_{1}, T_{0}], \qquad \beta = /T = [T_{0}, T_{1}].
\label{eq:homog_T}
\end{equation}
In this language, the Euclidean plane $\R^{2}$ is called 
the \emph{homogeneous cone} (or \emph{fraction cone}) 
\emph{lying above} the wheel $\WR$, and the map
\begin{equation}
\pi : \R^{2} \to \WR, \qquad \pi(T_{1}, T_{0}) = [T_{1}, T_{0}],
\label{eq:projection_map}
\end{equation}
is the \emph{projection} from the plane onto the wheel. 
Two pieces of standard geometric terminology here merit 
a brief clarification for physicists. First, ``lying above'' does 
not mean a copy of $\R^{2}$ placed physically above a circle 
in three-dimensional space; it simply follows the standard 
convention of drawing a many-to-one projection $\pi$ 
vertically, with the un-quotiented space of representatives 
$\R^{2}$ ``upstairs'' and the quotient wheel $\WR$ 
``downstairs.'' Second, ``cone'' is used in the projective-geometry 
sense of a space formed by straight lines radiating from 
a single apex $(0,0)$ and closed under uniform rescaling 
$(T_{1}, T_{0}) \mapsto (s T_{1}, s T_{0})$. Because the rim 
$S^{1} = \R P^{1}$ is one-dimensional, its cone has dimension 
$1 + 1 = 2$ and is therefore just the flat plane $\R^{2}$ 
(once $m$ external fields are included in 
Sec.~\ref{subsec:master_potential}, the cone becomes 
$\R^{2+m}$, e.g., three-dimensional $\R^{3}$ for 
a single-component magnetic field, $\bm{B}=(0,0,B)$). 
Under $\pi$, every straight line through 
the origin (minus the origin itself) collapses to a single 
temperature on $S^{1}$, while the apex $(0,0)$ maps by 
itself to the nullity hub $\bot$.

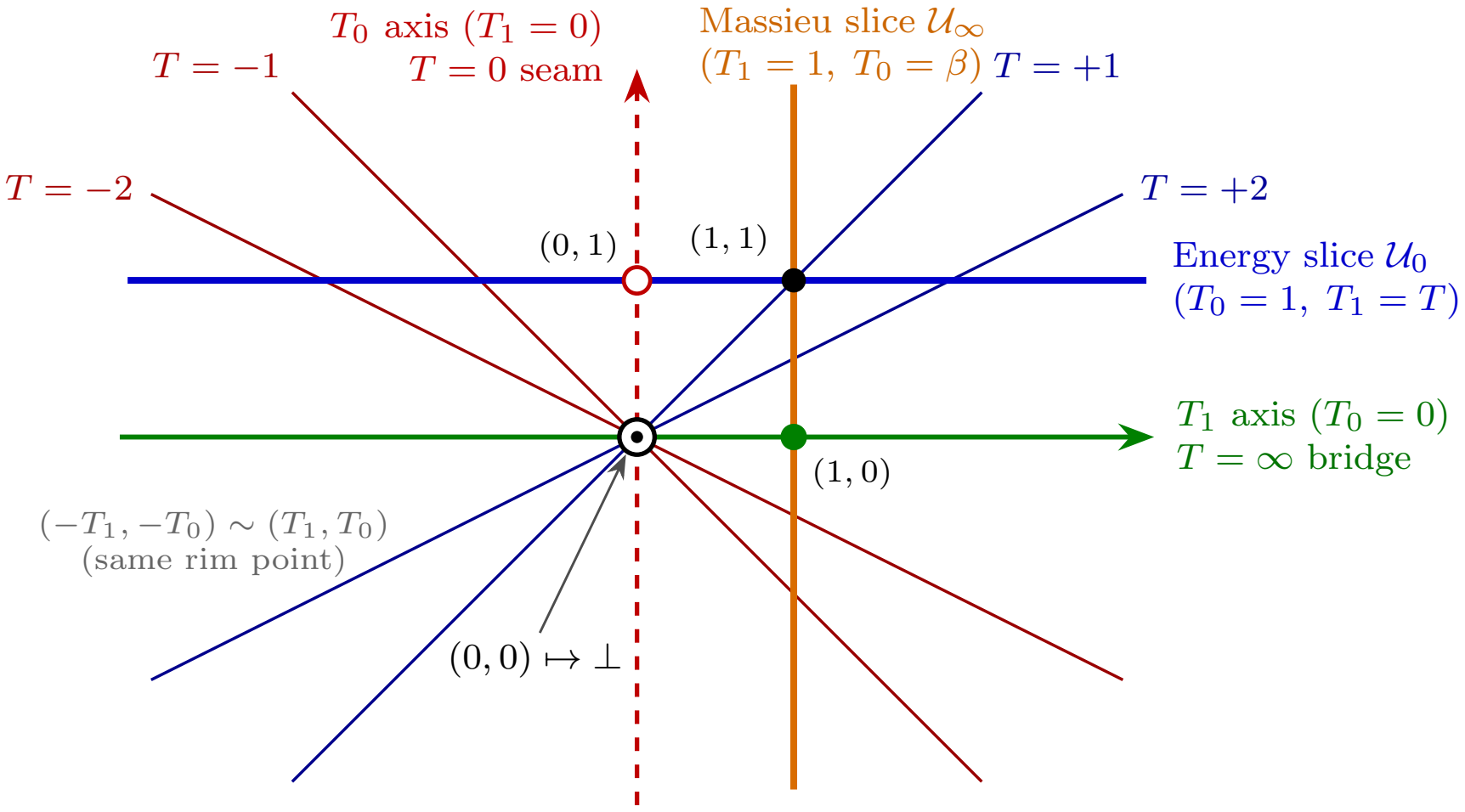
\begin{figure*}[t]
\centering
\begin{tikzpicture}[scale=1.22, >=Stealth, font=\small]
  \draw[->, green!50!black, line width=1.1pt] (-3.3, 0) -- (3.3, 0);
  \draw[->, red!75!black, dashed, line width=1.0pt] (0, -2.35) -- (0, 2.35);

  \node[anchor=west, green!45!black, font=\footnotesize, align=left] at (3.35, 0) {$T_{1}$ axis ($T_{0}=0$)\\$T = \infty$ bridge};
  \node[anchor=east, red!75!black, font=\footnotesize, align=right] at (-0.12, 2.5) {$T_{0}$ axis ($T_{1}=0$)\\$T = 0$ seam};

  \draw[blue!55!black, line width=0.65pt] (-2.2, -2.2) -- (2.2, 2.2);
  \draw[blue!55!black, line width=0.65pt] (-3.1, -1.55) -- (3.1, 1.55);
  \draw[red!60!black, line width=0.65pt] (-2.2, 2.2) -- (2.2, -2.2);
  \draw[red!60!black, line width=0.65pt] (-3.1, 1.55) -- (3.1, -1.55);

  \node[anchor=south west, blue!60!black, font=\footnotesize] at (2.18, 2.18) {$T = +1$};
  \node[anchor=west, blue!60!black, font=\footnotesize] at (3.12, 1.58) {$T = +2$};
  \node[anchor=south east, red!65!black, font=\footnotesize] at (-2.18, 2.18) {$T = -1$};
  \node[anchor=east, red!65!black, font=\footnotesize] at (-3.12, 1.58) {$T = -2$};

  \draw[blue!80!black, line width=1.5pt] (-3.25, 1.0) -- (3.25, 1.0);
  \draw[orange!85!black, line width=1.5pt] (1.0, -2.25) -- (1.0, 2.25);

  \node[anchor=west, blue!80!black, font=\footnotesize, align=left] at (3.32, 1.0) {Energy slice ${\cal U}_{0}$\\($T_{0}=1,\; T_{1}=T$)};
  \node[anchor=west, orange!80!black, font=\footnotesize, align=left] at (0.3, 2.5) {Massieu slice ${\cal U}_{\infty}$\\($T_{1}=1,\; T_{0}=\beta$)};

  \fill[black] (1.0, 1.0) circle (2.2pt);
  \node[fill=white, inner sep=1pt, anchor=south east, font=\scriptsize] at (0.88, 1.12) {$(1,1)$};

  \fill[green!50!black] (1.0, 0) circle (2.4pt);
  \node[fill=white, inner sep=1pt, anchor=north west, font=\scriptsize] at (1.08, -0.10) {$(1,0)$};

  \fill[white] (0, 1.0) circle (2.4pt);
  \draw[red!75!black, line width=0.9pt] (0, 1.0) circle (2.4pt);
  \node[fill=white, inner sep=1pt, anchor=south east, font=\scriptsize] at (-0.08, 1.08) {$(0,1)$};

  \fill[white] (0, 0) circle (3.2pt);
  \draw[black, line width=1.0pt] (0, 0) circle (3.2pt);
  \fill[black] (0, 0) circle (1.1pt);
  \draw[->, black!70, line width=0.55pt] (-0.62, -1.25) -- (-0.07, -0.11);
  \node[fill=white, inner sep=1pt, anchor=north, font=\footnotesize] at (-0.65, -1.27) {$(0,0) \mapsto \bot$};

  \node[black!60, font=\scriptsize, align=center] at (-2.7, -0.68) {$(-T_{1}, -T_{0}) \sim (T_{1}, T_{0})$\\(same rim point)};
\end{tikzpicture}
\caption{\label{fig:cone} The two-dimensional homogeneous 
fraction cone $\R^{2}_{(T_{1}, T_{0})}$ underlying Carlstr\"{o}m's 
real wheel $\WR = \R^{2}/\R^{\times}$. Each straight line 
through the origin represents a single temperature 
$T = [T_{1}, T_{0}] = T_{1}/T_{0}$ on the rim $S^{1}$ 
(opposite rays are identified by rescaling 
$(T_{1}, T_{0}) \mapsto (c T_{1}, c T_{0})$ 
with $c = -1 \in \R^{\times}$), 
while the origin $(0,0)$ projects to the nullity hub $\bot = [0,0]$. 
The Energy slice ${\cal U}_{0}$ (horizontal line $T_{0} = 1$, parameterized 
by $T_{1} = T \in \R$) intersects every finite-temperature ray, 
including the $T = 0$ seam at $(0,1)$, but runs parallel to the 
horizontal ray $T_{0} = 0$, showing geometrically why energy 
potentials $F$ and $G$ miss $T = \infty$. Conversely, the Massieu 
slice ${\cal U}_{\infty}$ (vertical line $T_{1} = 1$, parameterized by 
$T_{0} = \beta \in \R$) crosses the infinite-temperature bridge 
smoothly at $(1,0)$ while running parallel to the vertical $T = 0$ 
seam $T_{1} = 0$. Both slices overlap on 
$\W^{\times}= \R \setminus \{0\}$ and 
meet at $(1,1)$ ($T = \beta = +1$).}
\end{figure*}


Two straight cross-sections of this plane recover the two 
familiar parameterizations of thermodynamics:
\begin{itemize}
\item The \emph{Energy slice} (or \emph{Energy chart} ${\cal U}_{0}$) 
is obtained by fixing the denominator $T_{0} = 1$ and letting 
$T_{1} = T \in \R$ vary. Geometrically, this is the horizontal line 
$T_{0} = 1$ in the $(T_{1}, T_{0})$ plane, which intersects every 
line through the origin \emph{except} the horizontal axis 
$T_{0} = 0$ (which projects to $T = \infty$).

\item The \emph{Massieu slice} (or \emph{Massieu chart} 
${\cal U}_{\infty}$) is obtained by fixing the numerator $T_{1} = 1$ 
and letting $T_{0} = \beta \in \R$ vary. Geometrically, this 
is the vertical line $T_{1} = 1$ in the $(T_{1}, T_{0})$ plane, 
which intersects every line through the origin \emph{except} 
the vertical axis $T_{1} = 0$ (which projects to $T = 0$).
\end{itemize}

The geometric relationship between homogeneous rays, 
the Energy slice ${\cal U}_{0}$, and the Massieu slice ${\cal U}_{\infty}$ 
is shown in Fig.~\ref{fig:cone}. Notice how Fig.~\ref{fig:cone} 
relates directly to the stereographic circle of 
Fig.~\ref{fig:stereographic}: whereas Fig.~\ref{fig:stereographic} 
depicts the quotient rim $S^{1}$ \emph{after} identifying 
collinear pairs (with each temperature appearing once around 
a full $2\pi$ circle), Fig.~\ref{fig:cone} unfolds that quotient 
back into the flat plane $\R^{2}$ of raw pairs $(T_{1}, T_{0})$. 
Because opposite rays $(T_{1}, T_{0})$ and $(-T_{1}, -T_{0})$ 
represent the same temperature, a single traversal of all 
temperatures spans only a semicircle of polar angle 
$\theta \in (-\pi/2, \pi/2]$ measured clockwise from the 
$+T_{0}$ axis (where $T = T_{1}/T_{0} = \tan\theta$, placing 
$T = 0$ along the vertical axis $\theta = 0$ and $T = \infty$ 
along the horizontal axis $\theta = \pm\pi/2$). By contrast, 
in the stereographic projection of Fig.~\ref{fig:stereographic}, 
a point at central angle $\psi \in (-\pi, \pi]$ measured 
counterclockwise from the South pole satisfies 
$T = \tan(\psi/2)$. Comparing the two gives 
$\psi = 2\theta \pmod{2\pi}$: doubling the polar angle 
wraps the upper semicircle of Fig.~\ref{fig:cone} smoothly 
onto the full circle of Fig.~\ref{fig:stereographic}, gluing 
the two halves of the horizontal $T_{1}$-axis into the single 
North pole $T = \infty$ while sending the vertical 
$T_{0}$-axis to the South pole $T = 0$.

Because $(T_{1}, T_{0})$ are ordinary Euclidean coordinates 
on $\R^{2}$, all standard tools of multivariable 
calculus, such as partial derivatives, Schwarz's theorem, Legendre 
transforms, and differential forms, apply without restriction 
on the cone, and every coordinate-independent physical 
statement corresponds to a relation covariant under 
uniform rescaling $(T_{1}, T_{0}) \mapsto (c T_{1}, c T_{0})$,  
$c \in \R^{\times}$. Before constructing the projective 
master potential on this cone in 
Sec.~\ref{subsec:master_potential}, we pause briefly 
in Sec.~\ref{rem:topology_calculus} to clarify how topology, 
continuity, and differentiation operate on $\WR$.

\subsection{Topology of $\WR$ and continuity}
\label{rem:topology_calculus}

A natural concern for any physicist using this formalism is 
whether limits, continuity, and derivatives remain 
mathematically well-defined once $\infty$ and $\bot = 0/0$ 
are adjoined to $\R$. To see clearly how the algebraic 
structure of $\WR$ fits together with differential calculus, 
it helps to build the topology of $\WR$ in two steps: first 
on the rim $S^{1} = \R \cup \{\infty\}$, and then on the full 
wheel $\WR = S^{1} \cup \{\bot\}$.

\subsubsection{From metric distance to open sets on $S^{1}$}

In ordinary real analysis, closeness is measured by the Euclidean 
distance $|x - y|$. Once the point $\infty$ is appended to $\R$ 
to form the projectively extended real line 
$S^{1} = \R \cup \{\infty\}$, the Euclidean distance can 
no longer be used directly, because $|x - \infty|$ is infinite for 
every finite $x$. As Binmore emphasizes in his pedagogical 
introduction to extended real lines \cite{Binmore1981}, 
the resolution is to view $\R$ not as a \emph{metric} subspace 
of $S^{1}$ (with the Euclidean distance), but as 
a \emph{topological} subspace---meaning that closeness 
and convergence are defined purely through a collection 
of \emph{open sets} (specifically, Alexandroff's one-point 
compactification \cite{Alexandroff1924}). In this viewpoint, 
a basic open neighborhood (``open ball'') centered at 
a point $p \in S^{1}$ is defined by:
\begin{itemize}
\item an open interval $(x - \delta, x + \delta)$ (for some 
$\delta > 0$) when the center is a finite real number 
$p = x \in \R$; and

\item the exterior set $\{\infty\} \cup \{x \in \R : |x| > X\}$ 
(for some $X > 0$) when the center is $p = \infty$.
\end{itemize}
This definition captures our physical intuition rather well: 
a sequence of temperatures approaches $T = \infty$ if and 
only if $|T|$ eventually exceeds every threshold $X$ (whether 
from the positive side, the negative side, or alternating between 
the two). Moreover, because every open interval 
$(x - \delta, x + \delta)$ is also an open set of $S^{1}$, 
the open sets of $\R$ match those inherited from $S^{1}$. 
(While the Euclidean distance does not extend to $\infty$, 
the circle $S^{1}$ itself \emph{can} be given a finite chordal 
distance via the stereographic projection of 
Fig.~\ref{fig:stereographic} that generates the same 
open sets.)

\subsubsection{Factoring, projection, and the quotient topology 
on $\WR$}

Now we must ask what happens to open sets and continuous 
functions when the nullity element $\bot = 0/0$ is appended 
to $S^{1}$, especially for algebraic expressions such as rational 
functions that actually attain the value $\bot$. The answer 
comes directly from how $\WR$ was constructed in 
Sec.~\ref{subsec:fractions} by \emph{factoring} the plane 
$\R^{2}$ by the non-zero real numbers $\R^{\times}$.

Recall from Secs.~\ref{subsec:fractions} and \ref{subsec:cone} 
that $\WR = \R^{2}/\R^{\times}$ is the quotient set of 
$\R^{2}$ under the scaling relation 
$(T_{1}, T_{0}) \sim (s T_{1}, s T_{0})$ with $s \in \R^{\times}$, 
equipped with the projection map $\pi(T_{1}, T_{0}) = [T_{1}, T_{0}]$ 
of Eq.~\eqref{eq:projection_map}.

For any subset ${\cal V} \subseteq \WR$, its \emph{preimage} under
$\pi$ is the set of all points in the plane $\R^{2}$ that land
inside ${\cal V}$:
\begin{equation}
\pi^{-1}({\cal V}) \equiv
\{(T_{1}, T_{0}) \in \R^{2} : \pi(T_{1}, T_{0}) \in {\cal V}\}.
\end{equation}
(Note that $\pi^{-1}({\cal V})$ denotes a set of inputs in $\R^{2}$,
not an inverse function, since infinitely many points on each line
share the same image $[T_{1}, T_{0}]$.) Because $\R^{2}$ 
already has its standard Euclidean open sets (unions of open 
disks), it induces a canonical topology on $\WR$, called the \emph{quotient topology} 
\cite{Munkres2000}:\footnote{In simple terms, 
a quotient topology is the mathematical way of ``gluing'' parts 
of a space together to build a new space. Imagine we have 
a flat piece of paper, and we decide that certain points on it 
should now be treated as the exact same single point. The 
quotient topology is the set of rules that tells us which points 
are ``near'' each other in this newly glued shape, ensuring we 
didn't tear the space apart while gluing it. A region in our new, 
glued shape is considered ``open'' (a valid, smooth neighborhood) 
if and only if, when we unglue it back into the original shape, 
the pieces we get were already open there.}
\begin{quote}
A subset ${\cal V} \subseteq \WR$ is declared \emph{open} in $\WR$ 
if and only if its preimage $\pi^{-1}({\cal V})$ is an open subset of 
the plane $\R^{2}$.
\end{quote}
Physically, this is the most natural topology possible: it is 
the richest collection of open sets on $\WR$ for which 
the projection $\pi: \R^{2} \to \WR$ is continuous, and 
a function $g: \WR \to Y$ is continuous if and only if its 
lifted version $g \circ \pi: \R^{2} \to Y$ is continuous on 
the ordinary plane $\R^{2}$.

Checking what open sets look like under this single rule 
splits into two cases:
\begin{enumerate}
\item \emph{Sets on the rim ($\bot \notin {\cal V}$):} Since 
$\bot \notin {\cal V}$, the origin $(0,0)$ does not lie in $\pi^{-1}({\cal V})$. 
Take first a finite open interval 
${\cal V} = (x - \delta, x + \delta) \subset \R$. A pair $(T_{1}, T_{0})$ 
maps into ${\cal V}$ if and only if $T_{0} \ne 0$ and 
$x - \delta < T_{1}/T_{0} < x + \delta$. In $\R^{2}$, this preimage 
is the open double-wedge (``bowtie'' region) between 
the two straight lines $T_{1} = (x - \delta)T_{0}$ and 
$T_{1} = (x + \delta)T_{0}$, excluding the origin---which is 
open in $\R^{2}$. Next, take Binmore's neighborhood of 
infinity, ${\cal V} = \{\infty\} \cup \{T \in \R : |T| > X\}$, with some $X > 0$. 
A pair $(T_{1}, T_{0})$ maps into ${\cal V}$ if and only if either 
$T_{0} = 0, T_{1} \ne 0$ (mapping to $\infty$) or 
$T_{0} \ne 0, |T_{1}/T_{0}| > X$. Both conditions combine 
into the single inequality
\begin{equation}
\pi^{-1}\!\big(\{\infty\} \cup \{T \in \R : |T| > X\}\big) = \{(T_{1}, T_{0}) \in \R^{2} : |T_{1}| > X|T_{0}|\},
\end{equation}
which is an open double-wedge straddling the horizontal 
$T_{1}$-axis (again excluding the origin, where $0 > 0$ fails). 
Thus the quotient topology on $\WR$ reproduces Binmore's 
and Alexandroff's open-set topology on the rim 
$S^{1} = \WR \setminus \{\bot\}$ \emph{automatically}. 
Moreover, $S^{1}$ itself is an open subset of $\WR$, 
because its preimage $\pi^{-1}(S^{1}) = \R^{2} \setminus \{(0,0)\}$ 
is open in $\R^{2}$.

\item \emph{Sets containing nullity ($\bot \in {\cal V}$):} 
If ${\cal V} \subseteq \WR$ is open and contains $\bot = [0, 0]$, 
then the origin $(0,0)$ must lie in the open plane set 
$\pi^{-1}({\cal V})$. Therefore $\pi^{-1}({\cal V})$ contains some small 
open disk $B_{\varepsilon}(0,0) = \{(T_{1}, T_{0}) : T_{1}^{2} + T_{0}^{2} 
< \varepsilon^{2}\}$ of radius $\varepsilon > 0$. Now take 
\emph{any} non-zero point $(a, b) \in \R^{2}$ and choose 
a small positive scale factor $s = \varepsilon/(2\sqrt{a^{2} + b^{2}}) 
\in \R^{\times}$. Then $(s a, s b)$ lies inside 
$B_{\varepsilon}(0,0) \subseteq \pi^{-1}({\cal V})$, so 
$\pi(a, b) = \pi(s a, s b) \in {\cal V}$, which forces $(a, b) \in \pi^{-1}({\cal V})$. 
Hence $\pi^{-1}({\cal V}) = \R^{2}$, and therefore ${\cal V} = \WR$. 
In other words, the \emph{only} open neighborhood of $\bot$ 
in $\WR$ is the entire wheel $\WR$.
\end{enumerate}

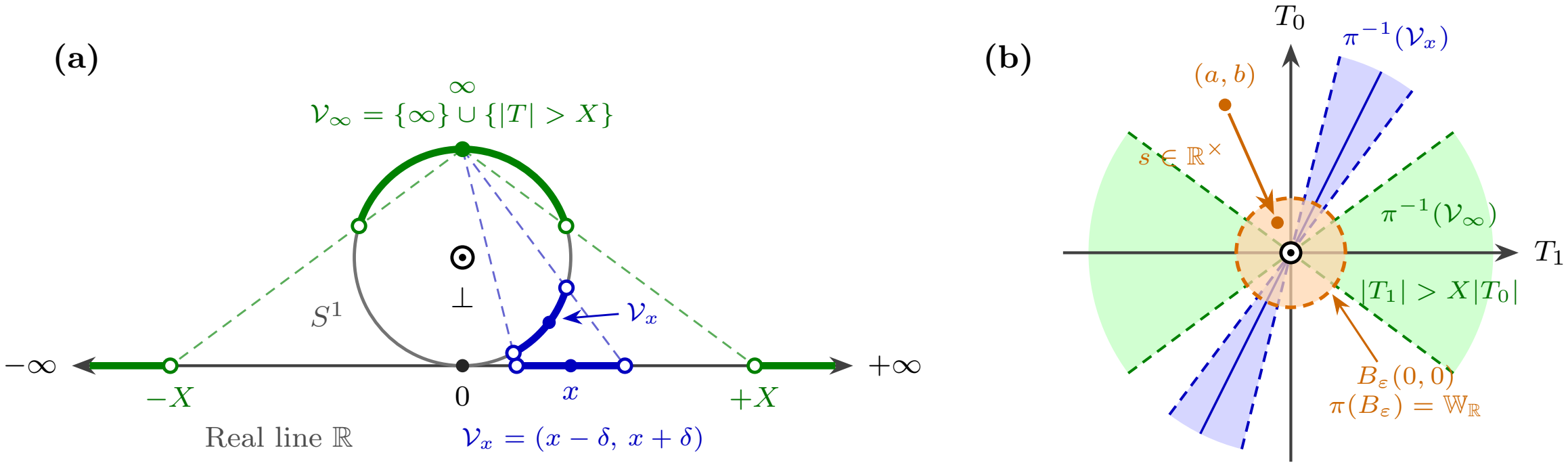
\begin{figure*}[t]
\centering
\begin{tikzpicture}[scale=0.92, >=Stealth, font=\small]
  \node[font=\bfseries] at (-4.10, 3.25) {(a)};

  \draw[green!50!black!65, densely dashed, line width=0.55pt]
    (0, 2.30) -- (-3.105, 0);
  \draw[green!50!black!65, densely dashed, line width=0.55pt]
    (0, 2.30) -- (3.105, 0);
  \draw[blue!70!black!60, densely dashed, line width=0.55pt]
    (0, 2.30) -- (0.575, 0);
  \draw[blue!70!black!60, densely dashed, line width=0.55pt]
    (0, 2.30) -- (1.725, 0);

  \draw[<->, black!75, line width=0.8pt] (-4.15, 0) -- (4.15, 0);
  \node[anchor=east, font=\footnotesize] at (-4.18, 0) {$-\infty$};
  \node[anchor=west, font=\footnotesize] at (4.18, 0) {$+\infty$};
  \node[anchor=north, black!70, font=\footnotesize] at (-1.95, -0.52)
    {Real line $\R$};

  \draw[green!50!black, line width=2.0pt] (-3.96, 0) -- (-3.105, 0);
  \draw[green!50!black, line width=2.0pt] (3.105, 0) -- (3.96, 0);
  \fill[white] (-3.105, 0) circle (2.0pt);
  \draw[green!50!black, line width=0.9pt] (-3.105, 0) circle (2.0pt);
  \fill[white] (3.105, 0) circle (2.0pt);
  \draw[green!50!black, line width=0.9pt] (3.105, 0) circle (2.0pt);
  \node[anchor=north, green!45!black, font=\footnotesize]
    at (-3.105, -0.10) {$-X$};
  \node[anchor=north, green!45!black, font=\footnotesize]
    at (3.105, -0.10) {$+X$};

  \draw[blue!75!black, line width=2.0pt] (0.575, 0) -- (1.725, 0);
  \fill[white] (0.575, 0) circle (2.0pt);
  \draw[blue!75!black, line width=0.9pt] (0.575, 0) circle (2.0pt);
  \fill[white] (1.725, 0) circle (2.0pt);
  \draw[blue!75!black, line width=0.9pt] (1.725, 0) circle (2.0pt);
  \fill[blue!75!black] (1.150, 0) circle (2.0pt);
  \node[anchor=north, blue!75!black, font=\footnotesize]
    at (1.150, -0.10) {$x$};
  \node[anchor=north, blue!75!black, font=\scriptsize]
    at (1.28, -0.52) {${\cal V}_{x} = (x-\delta,\, x+\delta)$};

  \draw[black!55, line width=0.9pt] (0, 1.15) circle (1.15);
  \node[anchor=east, black!70, font=\footnotesize] at (-1.12, 0.55)
    {$S^{1}$};

  \draw[green!50!black, line width=2.0pt]
    (0, 1.15) ++(16.94:1.15) arc (16.94:163.06:1.15);
  \fill[white] (1.100, 1.485) circle (2.0pt);
  \draw[green!50!black, line width=0.9pt] (1.100, 1.485) circle (2.0pt);
  \fill[white] (-1.100, 1.485) circle (2.0pt);
  \draw[green!50!black, line width=0.9pt] (-1.100, 1.485) circle (2.0pt);
  \fill[green!50!black] (0, 2.30) circle (2.4pt);
  \node[anchor=south, green!45!black, font=\scriptsize, align=center]
    at (0, 2.40) {$\infty$\\${\cal V}_{\infty} = \{\infty\} \cup \{|T| > X\}$};

  \draw[blue!75!black, line width=2.0pt]
    (0, 1.15) ++(-61.93:1.15) arc (-61.93:-16.26:1.15);
  \fill[white] (0.541, 0.135) circle (2.0pt);
  \draw[blue!75!black, line width=0.9pt] (0.541, 0.135) circle (2.0pt);
  \fill[white] (1.104, 0.828) circle (2.0pt);
  \draw[blue!75!black, line width=0.9pt] (1.104, 0.828) circle (2.0pt);
  \fill[blue!75!black] (0.920, 0.460) circle (2.0pt);
  \node[blue!75!black, font=\scriptsize] at (1.92, 0.56) {${\cal V}_{x}$};
  \draw[->, blue!75!black, line width=0.55pt] (1.66, 0.55) -- (1.06, 0.50);

  \fill[black!85] (0, 0) circle (2.0pt);
  \node[anchor=north, font=\footnotesize] at (0, -0.10) {$0$};

  \fill[white] (0, 1.15) circle (3.2pt);
  \draw[black, line width=0.9pt] (0, 1.15) circle (3.2pt);
  \fill[black] (0, 1.15) circle (1.1pt);
  \node[anchor=north, font=\footnotesize] at (0, 0.96) {$\bot$};

  \begin{scope}[shift={(8.80, 1.20)}]
    \node[font=\bfseries] at (-3.00, 2.05) {(b)};

    \fill[green!18] (0,0) -- (36.53:2.15) arc (36.53:-36.53:2.15) -- cycle;
    \fill[green!18] (0,0) -- (143.47:2.15) arc (143.47:216.53:2.15) -- cycle;
    \draw[green!50!black, densely dashed, line width=0.75pt]
      (216.53:2.15) -- (36.53:2.15);
    \draw[green!50!black, densely dashed, line width=0.75pt]
      (143.47:2.15) -- (-36.53:2.15);

    \fill[blue!16] (0,0) -- (53.13:2.15) arc (53.13:75.96:2.15) -- cycle;
    \fill[blue!16] (0,0) -- (233.13:2.15) arc (233.13:255.96:2.15) -- cycle;
    \draw[blue!75!black, densely dashed, line width=0.75pt]
      (233.13:2.15) -- (53.13:2.15);
    \draw[blue!75!black, densely dashed, line width=0.75pt]
      (255.96:2.15) -- (75.96:2.15);
    \draw[blue!75!black, line width=0.65pt] (243.43:2.15) -- (63.43:2.15);

    \draw[->, black!75, line width=0.8pt] (-2.42, 0) -- (2.42, 0);
    \draw[->, black!75, line width=0.8pt] (0, -2.22) -- (0, 2.22);
    \node[anchor=west, font=\footnotesize] at (2.46, 0) {$T_{1}$};
    \node[anchor=south, font=\footnotesize] at (0, 2.25) {$T_{0}$};

    \fill[orange!32, opacity=0.72] (0, 0) circle (0.58);
    \draw[orange!85!black, densely dashed, line width=1.0pt]
      (0, 0) circle (0.58);

    \draw[->, orange!80!black, line width=0.85pt]
      (114:1.62) -- (114:0.44);
    \fill[orange!80!black] (114:1.72) circle (1.9pt);
    \fill[orange!80!black] (114:0.35) circle (1.9pt);
    \node[anchor=south, orange!80!black, font=\scriptsize]
      at (-0.70, 1.62) {$(a, b)$};
    \node[anchor=east, orange!80!black, font=\scriptsize]
      at (-0.56, 1.05) {$s \in \R^{\times}$};

    \fill[white] (0, 0) circle (3.0pt);
    \draw[black, line width=0.9pt] (0, 0) circle (3.0pt);
    \fill[black] (0, 0) circle (1.1pt);

    \node[green!45!black, font=\scriptsize] at (1.58, 0.42)
      {$\pi^{-1}({\cal V}_{\infty})$};
    \node[green!45!black, font=\scriptsize] at (1.58, -0.42)
      {$|T_{1}| > X|T_{0}|$};
    \node[anchor=south, blue!75!black, font=\scriptsize]
      at (1.12, 2.02) {$\pi^{-1}({\cal V}_{x})$};

    \node[orange!80!black, font=\scriptsize, align=center]
      at (1.22, -1.48) {$B_{\varepsilon}(0,0)$\\$\pi(B_{\varepsilon}) = \WR$};
    \draw[->, orange!80!black, line width=0.6pt]
      (0.92, -1.16) -- (0.44, -0.44);
  \end{scope}
\end{tikzpicture}
\caption{\label{fig:topology} Open-set topology of the real
thermodynamic wheel $\WR = S^{1} \cup \{\bot\}$ induced by the
quotient projection $\pi: \R^{2} \to \WR$. (a) Basic Alexandroff
open neighborhoods on the rim $S^{1} = \R \cup \{\infty\}$ under
stereographic projection from the North pole $\infty$: a finite
open ball ${\cal V}_{x} = (x-\delta, x+\delta)$ (blue) maps to an
open arc around $x$ on $S^{1}$, while an exterior neighborhood
${\cal V}_{\infty} = \{\infty\} \cup \{T \in \R : |T| > X\}$
(green) maps to an open cap straddling the North pole $\infty$.
(b) Corresponding preimages in the homogeneous cone
$\R^{2}_{(T_{1}, T_{0})}$, where open sets on $\WR$ are defined
by having open preimages in $\R^{2}$. The preimages
$\pi^{-1}({\cal V}_{x})$ (blue) and $\pi^{-1}({\cal V}_{\infty})$
(green) are open double-wedges (``bowties'') bounded by dashed
lines through $(0,0)$ and excluding the origin. By contrast, any
open set ${\cal V} \subseteq \WR$ containing $\bot = [0,0]$ has
$(0,0) \in \pi^{-1}({\cal V})$ and must therefore contain an open
disk $B_{\varepsilon}(0,0)$ (orange dashed circle). Because
$B_{\varepsilon}(0,0)$ overlaps the tip of every double-wedge and
captures a rescaled copy $(sa, sb)$ (inner orange dot) of every
non-zero point $(a, b) \in \R^{2}$ via $s \in \R^{\times}$, we
have $\pi(B_{\varepsilon}) = \WR$: the only open neighborhood of
$\bot$ is all of $\WR$, demonstrating geometrically why $\WR$ is
Hausdorff on $S^{1}$ yet non-Hausdorff at $\bot$.}
\end{figure*}

Recall that a topological space is called \emph{Hausdorff} if any 
two distinct points can be placed inside disjoint open 
neighborhoods (guaranteeing that convergent sequences have 
unique limits). The rim $S^{1}$ is Hausdorff, just like $\R$. 
The full wheel $\WR$, however, is \emph{non-Hausdorff at 
$\bot$}, because any open set containing $\bot$ is all of 
$\WR$ and thus overlaps every neighborhood of every point 
on $S^{1}$.\footnote{In plain English, any open disk surrounding 
$\bot$ (the origin of $\R^2$) contains the ``butterfly tip'' of every 
open ``bowtie'' centered on the origin.} 
Figure~\ref{fig:topology} illustrates these Alexandroff open
neighborhoods on $S^{1}$ alongside their double-wedge preimages
and the origin disk $B_{\varepsilon}(0,0)$ in the homogeneous
cone $\R^{2}$.

\subsubsection{Why $\bot$ cannot be isolated: 
continuity of wheel rational functions}

At first sight, having $\WR$ as the sole open neighborhood 
of $\bot$ may feel strange; one might be tempted instead 
to place $\bot$ as an isolated point, declaring $\{\bot\}$ itself 
to be an open set disconnected from $S^{1}$. That naive 
choice, however, immediately breaks continuity of even 
the simplest wheel expressions. 
Recall that a map $f$ is \emph{continuous} if and only if the
preimage $f^{-1}({\cal O})$ of every open set ${\cal O}$ is open. 
Consider the elementary wheel rational 
function
\begin{equation}
f(x) = x/x = 1 + 0x + 0(/x),
\end{equation}
which equals $1$ for all $x \in \R \setminus \{0\}$ and equals 
$\bot$ for $x \in \{0, \infty, \bot\}$. If $\{\bot\}$ were open, 
then $f^{-1}(\{\bot\}) = \{0, \infty, \bot\}$ would have to be 
open---which is impossible, because every open neighborhood 
of $0$ on $S^{1}$ contains an entire interval $(-\delta, \delta)$ 
of non-zero real numbers. Similarly, wheel multiplication 
$(x, y) \mapsto xy$ would be discontinuous at $(0, \infty)$, 
since arbitrarily close pairs $(\delta, M)$ have finite products 
$\delta \cdot M \ne \bot$ while $0 \cdot \infty = \bot$.

In the quotient topology, by contrast, \emph{every wheel 
operation and every wheel rational function is globally continuous}. 
To verify why, note first that $\pi: \R^{2} \to \WR$ maps open sets 
of $\R^{2}$ to open sets of $\WR$ (for any open 
${\cal O} \subseteq \R^{2}$,
$\pi^{-1}(\pi({\cal O})) = \bigcup_{s \in \R^{\times}} s {\cal O}$
is a union of rescaled open sets, hence open). A standard theorem of 
topology states that when $\pi$ is an open 
quotient map, the product map 
$\pi \times \pi: \R^{2} \times \R^{2} \to \WR \times \WR$ is 
also a quotient map. Because the numerator--denominator 
formulas for addition, multiplication, and inversion in 
Eqs.~\eqref{eq:frac_add}--\eqref{eq:frac_inv} are ordinary 
polynomials on $\R^{2}$---and therefore continuous---they 
descend automatically to continuous operations on $\WR$. 
Consequently, any rational function $f(x) = P(x)/Q(x)$ built from 
$+$, $\cdot$, and $/$ is globally continuous on $\WR$. 
(For $f(x) = x/x$ above, $f^{-1}(\WR) = \WR$ is open, and for 
any open set ${\cal V} \subseteq S^{1}$, $f^{-1}({\cal V})$ is either 
$\R \setminus \{0\}$ if $1 \in {\cal V}$ or $\varnothing$ (empty set) if
$1 \notin {\cal V}$---both open in $\WR$.)

This results in an immediate payoff for physics: 
because $S^{1}$ is open in $\WR$ and $f$ is continuous, 
the \emph{regular domain},
\begin{equation}
\Omega_{f} \equiv f^{-1}(S^{1}) = \{x \in \WR : f(x) \ne \bot\},
\end{equation}
on which $f$ avoids nullity is automatically an 
\emph{open subset of the smooth Hausdorff rim $S^{1}$}.

The same topological criterion extends beyond rational 
functions. If a map $g: \WR \to \WR$ is continuous on 
an open subset ${\cal U} \subseteq S^{1}$ (taking values in $S^{1}$) 
and equals $\bot$ on $\WR \setminus {\cal U}$, then $g$ is 
globally continuous on $\WR$: the preimage of $\WR$ is 
$\WR$, and the preimage of any open ${\cal V} \subseteq S^{1}$ 
lies inside ${\cal U}$, where it is open in ${\cal U}$ and hence in $\WR$. 
In particular, the wheel-extended $\tanh$ of 
Sec.~\ref{subsec:examples} (with ${\cal U} = \R$ and 
$\tanh(\infty) = \tanh(\bot) = \bot$) is globally continuous 
on $\WR$. Likewise, on the non-negative wheel subspace 
$\R_{\ge 0} \cup \{\infty, \bot\}$ equipped with the subspace 
topology, the extended logarithm $\ln$ (with 
$\ln(0) = \ln(\infty) = \infty$ and $\ln(\bot) = \bot$) is 
globally continuous, because both $x \to 0^{+}$ and 
$x \to +\infty$ drive $|\ln x| \to \infty$, i.e., 
$\ln x \to \infty$ in $S^{1}$.

\subsubsection{How it all fits together: charts, Maxwell relations, 
and derivatives}

Let us emphasize that we are \emph{not} attempting to invent 
a non-standard differential calculus directly on the wheel $\WR$. 
Rather, all differentiation in our formulation relies exclusively on 
standard manifold charts on $S^{1}$ and ordinary multivariable 
calculus on an open subset of Euclidean space, operating according 
to the following four rules:
\begin{enumerate}
\item \emph{No derivative is ever taken at $\bot$, and no 
naive difference quotient is taken at $\infty$.} Because $\WR$ 
is non-Hausdorff at $\bot$, the hub possesses no local real 
coordinate chart, so differentiation at $\bot$ is neither defined 
nor needed. Likewise, at $T = \infty$ on the rim, the naive 
difference quotient $[f(\infty + h) - f(\infty)]/h$ is undefined.

\item \emph{Differentiation on $S^{1}$ is performed in 
overlapping local charts.} Just as in complex analysis on 
the Riemann sphere or in differential geometry \cite{Tu2011,Frankel2012}, 
the rim $S^{1}$ is a smooth 
one-dimensional manifold covered by two overlapping real 
coordinate charts: the Energy chart ${\cal U}_{0} = \R$ (with 
coordinate $T$) and the Massieu chart 
${\cal U}_{\infty} = S^{1} \setminus \{0\}$ (with coordinate 
$\beta = /T$), joined on their overlap 
${\cal U}_{0} \cap {\cal U}_{\infty} = \R \setminus \{0\}$ by the smooth 
coordinate transformation $\beta = 1/T$. Differentiability of 
a physical quantity at $T = \infty$ means ordinary differentiability 
with respect to the local chart coordinate $\beta$ at $\beta = 0$. 
Note how this resolves an apparent paradox of standard 
$T$-coordinates: by the chain rule $d/d\beta = -T^{2}\, d/dT$, 
so for a bounded discrete spectrum the heat capacity 
$C = dU/dT \approx \Var_{\infty}(H)/T^{2}$ vanishes as 
$T \to \infty$ purely due to coordinate stretching in the 
${\cal U}_{0}$ chart, whereas the proper chart derivative 
$dU/d\beta|_{\beta=0} = -\Var_{\infty}(H)$ is finite and non-zero. 
Here $\Var_{T}(H) 
\equiv \langle H^{2} \rangle_{T} - \langle H \rangle_{T}^{2}$, 
with $\langle O \rangle_{T} \equiv \Tr[\rho(T) O]$, is the 
canonical energy variance, which at $T = \infty$ is
$\Var_{\infty}(H) = N^{-1}\sum_{k=1}^{K} g_{k}(E_{k} - \bar{E})^{2} > 0$.

\item \emph{What nullity $\bot$ signals for functions on 
$\WR$.} Whenever a wheel-valued function takes the value 
$f(p) = \bot$ at a point $p \in S^{1}$, two clear possibilities 
occur: either the nullity is an 
\emph{algebraically removable defect} of an unreduced 
expression---such as $f(x) = (x^{2} - 1)/(x - 1)$ at $x = 1$, 
where the restriction $f|_{\Omega_{f}}$ extends smoothly 
across $x = 1$ inside the Hausdorff manifold $S^{1}$---or it 
marks a \emph{genuine physical singularity}, such as $\rho(T)$ 
at $T = 0$ or $m(B,T)$ at $(B,T) = (0,0)$, where no continuous 
extension into $S^{1}$ exists and the point must be excluded 
from the differentiable equilibrium manifold.

\item \emph{Why the cone $\mathcal{D}$ makes all 
thermodynamic derivatives elementary.} 
In Secs.~\ref{subsec:master_potential}--\ref{sec:maxwell}, 
all thermodynamic potentials, Legendre transforms, and 
Maxwell relations are formulated on the open Euclidean 
domain $\mathcal{D} = \{(T_{1}, T_{0}, \Lambda) \in \R^{2+m} : 
T_{1} \ne 0\}$ (defined formally in 
Sec.~\ref{subsec:master_potential}, with $m$ homogeneous 
field coordinates $\Lambda$), which projects onto the entire 
punctured rim $S^{1} \setminus \{0\}$ (including $T = \infty$) 
while strictly excluding both the essential-singularity seam 
($T_{1} = 0$) and the non-Hausdorff origin $(0,0,0) \mapsto \bot$. 
Every derivative and mixed-partial identity in the thermodynamic 
wheel therefore relies solely on standard multivariable calculus 
on an open subset of $\R^{2+m}$.
\end{enumerate}

\subsection{The projective master potential $\Phi_{\GC}$ 
and contact form $\Theta$}
\label{subsec:master_potential}

Now consider a finite-dimensional quantum system with 
a Hamiltonian linearly coupled to $m$ external fields 
$\lambda = (\lambda_{1}, \dots, \lambda_{m}) \in \R^{m}$,
\begin{equation}
H(\lambda) = H_{0} - \sum_{a=1}^{m} \lambda_{a} \hat{X}_{a},
\label{eq:linear_H}
\end{equation}
where $H_{0}$ and $\hat{X}_{1}, \dots, \hat{X}_{m}$ are 
Hermitian operators on $\mathcal{H} \cong \C^{N}$. We 
do \emph{not} assume that $H_{0}$ and $\hat{X}_{a}$ 
commute; Eq.~\eqref{eq:linear_H} covers spin models in 
longitudinal or transverse magnetic fields (where $H_{0}$ is 
the exchange Hamiltonian, $\lambda_{a}$ are magnetic 
field components, and $\hat{X}_{a}$ are magnetization operators) 
as well as finite-mode grand-canonical systems (where 
$\lambda_{1} = \mu$ is the chemical potential and 
$\hat{X}_{1} = \hat{N}$ is the particle number operator).
In the latter case, the wheel formalism naturally embraces 
variable particle numbers whenever the Fock space is finite-dimensional
(such as fermions on a finite lattice, hard-core lattice gases, or
occupancy-truncated bosonic modes), so that both $H_{0}$ and
$\hat{N}$ are bounded operators on $\mathcal{H} \cong \C^{N}$;
unbounded bosonic or continuum Fock spaces are discussed in
Sec.~\ref{sec:discussion}.

In the Boltzmann exponent 
$-(/T)H(\lambda) = -(/T)H_{0} + \sum_{a} (/T)\lambda_{a} \hat{X}_{a}$, 
the fields enter only through the dimensionless ratios 
$\alpha_{a} \equiv (/T)\lambda_{a}$. To place the fields on 
the same projective footing as temperature, we lift $\lambda_{a}$ 
to homogeneous field coordinates 
$\Lambda_{a} \equiv T_{0}\lambda_{a}$, so that the entire 
intensive state is represented by the $(2+m)$-tuple 
$(T_{1}, T_{0}, \Lambda) \in \R^{2+m}$ with\footnote{Because 
$(T_{1}, T_{0}, \Lambda) \in \R^{2+m}$ with $T_{1} \ne 0$ (forming 
the open domain $\mathcal{D}$ defined below) are ordinary 
real coordinates with a non-zero denominator, standard real 
division (written as vertical fractions or with $T_{1}^{-1}$), real 
logarithms, and the standard matrix exponential $e^{A}$ 
apply throughout the cone without wheel defect terms. 
We reserve the unary slash $/$ exclusively for wheel inversion 
on $\WR$.}
\begin{equation}
\beta = \frac{T_{0}}{T_{1}}, 
\qquad \alpha_{a} = \frac{\Lambda_{a}}{T_{1}} \qquad (T_{1} \ne 0).
\label{eq:homog_fields}
\end{equation}
Notice that under a uniform non-zero rescaling 
$(T_{1}, T_{0}, \Lambda) \mapsto (c T_{1}, c T_{0}, c \Lambda)$ 
with $c \in \R^{\times}$, both $\beta$ and $\alpha_{a}$ 
are invariant (homogeneous of degree $0$).

\begin{definition}[Projective master potential]
On the open domain 
$\mathcal{D} \equiv \{(T_{1}, T_{0}, \Lambda) \in \R^{2+m} : 
T_{1} \ne 0\}$ (whose projection to $\WR$ covers the entire 
punctured rim $S^{1} \setminus \{0\}$, including $T = \infty$), 
define the \emph{projective grand-canonical partition function} 
and \emph{projective master potential} by
\begin{align}
Z_{\proj}(T_{1}, T_{0}, \Lambda) 
&\equiv 
\Tr\!\left[\exp\!\left(-\frac{T_{0}}{T_{1}} H_{0} 
+ \sum_{a=1}^{m} \frac{\Lambda_{a}}{T_{1}} \hat{X}_{a}\right)\right], \label{eq:Zproj} \\
\Phi_{\GC}(T_{1}, T_{0}, \Lambda) 
&\equiv 
-T_{1} \ln Z_{\proj}(T_{1}, T_{0}, \Lambda). \label{eq:Phi_GC}
\end{align}
\end{definition}

Because $Z_{\proj}$ is homogeneous of degree $0$ under 
$(T_{1}, T_{0}, \Lambda) \mapsto (c T_{1}, c T_{0}, c \Lambda)$ 
for all $c \in \R^{\times}$, the master potential $\Phi_{\GC}$ 
is \emph{homogeneous of degree $1$} under the full non-zero 
real scaling group $\R^{\times}$,
\begin{equation}
\Phi_{\GC}(c T_{1}, c T_{0}, c \Lambda) 
= c\,\Phi_{\GC}(T_{1}, T_{0}, \Lambda) 
\qquad \forall c \in \R^{\times}.
\label{eq:homog_Phi}
\end{equation}
In differential-geometric terms, $\Phi_{\GC}$ is a real-analytic
section of the tautological dual line bundle over the affine
projective domain $\{T_{1} \ne 0\} \subset \R P^{1+m}$ (the
punctured rim $S^{1} \setminus \{0\}$ when $m = 0$)---meaning
that to each projective ray (each line of equivalent
coordinates through the origin with $T_{1} \ne 0$), $\Phi_{\GC}$
assigns a linear functional of the ray's representative, scaling
linearly as in Eq.~\eqref{eq:homog_Phi} whenever the common
denominator is rescaled.

Let 
\begin{equation}
A \equiv -(T_{0}/T_{1}) H_{0} 
+ \sum_{a} (\Lambda_{a}/T_{1}) \hat{X}_{a}
\end{equation}
and 
\begin{equation}
\rho \equiv e^{A}/Z_{\proj}, 
\end{equation}
with equilibrium expectation 
values 
\begin{equation}
{U}_{0} \equiv \Tr(\rho H_{0}),
\quad 
X_{a} \equiv \Tr(\rho \hat{X}_{a}), 
\end{equation}
and von Neumann entropy 
\begin{equation}
S \equiv -\Tr(\rho \ln \rho) = \ln Z_{\proj} - \Tr(\rho A).
\end{equation} 
Even when $H_{0}$ and $\hat{X}_{a}$ do not commute,
Duhamel's formula,\footnote{When an operator $A(\xi)$ does not
commute with its derivative $\partial_{\xi} A$, the naive scalar
rule $\partial_{\xi} e^{A} = e^{A}\,\partial_{\xi} A$ fails:
differentiating the power series $e^{A} = \sum_{n=0}^{\infty}
A^{n}/n!$ inserts $\partial_{\xi} A$ into every slot of the
product $A^{n}$, and Duhamel's integral averages
those non-commuting insertions over $s \in [0, 1]$. 
Formally, differentiating $\partial_{s} e^{sA} = A e^{sA}$ with
respect to $\xi$ shows that $N(s) \equiv \partial_{\xi} e^{sA}$
obeys $\partial_{s} N - A N = (\partial_{\xi} A)e^{sA}$ with
$N(0) = 0$; multiplying on the left by the integrating factor
$e^{-sA}$ gives
$\partial_{s}(e^{-sA} N) = e^{-sA}(\partial_{\xi} A)e^{sA}$, so
integrating over $u \in [0, 1]$, multiplying by $e^{A}$, and
substituting $u = 1 - s'$ yields Duhamel's formula. 
Taking the trace and using cyclicity,
$\Tr[e^{sA}(\partial_{\xi} A)e^{(1-s)A}]
= \Tr[e^{(1-s)A} e^{sA}\partial_{\xi} A]
= \Tr(e^{A}\partial_{\xi} A)$, removes the $s$-dependence so that
the integral becomes $1$.}
\begin{equation}
\partial_{\xi} e^{A(\xi)} = \int_{0}^{1} ds\, e^{s A} (\partial_{\xi} A) e^{(1-s)A},
\end{equation} 
combined with cyclicity of the trace results in the identity, 
\begin{equation}
\partial_{\xi} \Tr(e^{A}) = \Tr(e^{A} \partial_{\xi} A). 
\end{equation}
Differentiating Eq.~\eqref{eq:Phi_GC} therefore gives,
\begin{align}
\frac{\partial \Phi_{\GC}}{\partial T_{0}} 
&= 
-T_{1} \frac{\Tr[e^{A} (-T_{1}^{-1} H_{0})]}{Z_{\proj}} = {U}_{0}, \label{eq:dPhi_T0} \\
\frac{\partial \Phi_{\GC}}{\partial \Lambda_{a}} 
&= 
-T_{1} \frac{\Tr[e^{A} (T_{1}^{-1} \hat{X}_{a})]}{Z_{\proj}} 
= -X_{a}, 
\label{eq:dPhi_La} \\
\frac{\partial \Phi_{\GC}}{\partial T_{1}} 
&= 
-\ln Z_{\proj} - T_{1} \frac{\Tr[e^{A} (-T_{1}^{-1} A)]}{Z_{\proj}} 
= -\ln Z_{\proj} + \Tr(\rho A) = -S. 
\label{eq:dPhi_T1}
\end{align}
The total differential of $\Phi_{\GC}$ is thus
\begin{equation}
d\Phi_{\GC} 
= 
{U}_{0}\, dT_{0} - S\, dT_{1} - \sum_{a=1}^{m} X_{a}\, d\Lambda_{a}.
\label{eq:dPhi_GC}
\end{equation}
Additionally, applying Euler's theorem for degree-one 
homogeneous functions to Eq.~\eqref{eq:homog_Phi} immediately 
gives the projective Euler relation,
\begin{equation}
\Phi_{\GC} 
= 
T_{0}
\frac{\partial \Phi_{\GC}}{\partial T_{0}} 
+ T_{1}\frac{\partial \Phi_{\GC}}{\partial T_{1}} 
+ \sum_{a=1}^{m} \Lambda_{a}
\frac{\partial \Phi_{\GC}}{\partial \Lambda_{a}} 
= T_{0} {U}_{0} - T_{1} S - \sum_{a=1}^{m} \Lambda_{a} X_{a}.
\label{eq:Euler_Phi}
\end{equation}
Taking the total differential of Eq.~\eqref{eq:Euler_Phi} and 
subtracting Eq.~\eqref{eq:dPhi_GC} eliminates the differentials 
of $(T_{1}, T_{0}, \Lambda)$ and gives 
the \emph{projective fundamental Gibbs $1$-form},
\begin{equation}
\Theta 
\equiv 
T_{0}\, d{U}_{0} - T_{1}\, dS 
- \sum_{a=1}^{m} \Lambda_{a}\, dX_{a} = 0.
\label{eq:contact_form}
\end{equation}
Equation~\eqref{eq:contact_form} is the projective realization of
the contact-geometric formulation of equilibrium thermodynamics
\cite{Hermann1973,Mrugala1978,Tejero2026}. Explicitly, on the
even-dimensional un-quotiented space
$(U_{0}, S, X_{1}, \dots, X_{m};\, T_{0}, T_{1}, \Lambda_{1},
\dots, \Lambda_{m}) \cong T^{*}\R^{m+2}$ (dimension $2m + 4$),
$\Theta$ is the tautological $1$-form whose exterior derivative
$d\Theta$ defines the canonical symplectic structure
(the \emph{symplectization}). Quotienting the non-zero intensive
rays $(T_{0}, T_{1}, \Lambda) \sim c(T_{0}, T_{1}, \Lambda)$
($c \in \R^{\times}$) descends to the odd-dimensional
$(2m + 3)$-dimensional projectivized cotangent bundle
$\mathbb{P}(T^{*}\R^{m+2})$, where the scale-invariant kernel
$\Theta = 0$ defines the canonical \emph{contact structure} and
the equilibrium state surface generated by $\Phi_{\GC}$ on
$\mathcal{D} = \{T_{1} \ne 0\}$ is a \emph{Legendre submanifold}.

Unlike the textbook energy form
$d{U}_{0} - T\, dS - \sum_{a} \lambda_{a}\, dX_{a} = 0$
(which blows up at $T = \infty$) or the entropic form
$dS - \beta\, d{U}_{0} + \sum_{a} \alpha_{a}\, dX_{a} = 0$
(which blows up at $T = 0$), the $1$-form $\Theta$ in
Eq.~\eqref{eq:contact_form} has polynomial coefficients smooth on
all of $\R^{2+m}$ and specializes to every regime of the wheel:
\begin{itemize}
\item \emph{Energy slice} 
$(T_{1}, T_{0}, \Lambda) = (T, 1, \lambda)$: 
$d{U}_{0} = T\, dS + \sum_{a} \lambda_{a}\, dX_{a}$ 
(standard First Law for internal energy ${U}_{0}$).
\item \emph{Massieu slice} 
$(T_{1}, T_{0}, \Lambda) = (1, \beta, \alpha)$: 
$dS = \beta\, d{U}_{0} - \sum_{a} \alpha_{a}\, dX_{a}$ 
(entropic fundamental relation).

\item \emph{Zero-field infinite-temperature bridge} 
$(T_{1}, T_{0}, \Lambda) = (1, 0, 0)$: $-dS = 0$ 
(stationarity of maximum entropy $S = \ln N$).

\item \emph{Projective infinite-temperature ray} 
$(T_{1}, T_{0}, \Lambda) = (1, 0, \alpha)$: 
$dS = -\sum_{a} \alpha_{a}\, dX_{a}$ 
(pure field-entropy balance with decoupled $H_{0}$, 
corresponding to $T \to \infty$ and $\lambda_{a} \to \infty$ 
at fixed ratio $\alpha_{a} = \lambda_{a}/T$).

\item \emph{Zero-temperature pole} 
$(T_{1}, T_{0}, \Lambda) = (0, 1, \lambda)$: 
$d{U}_{0} = \sum_{a} \lambda_{a}\, dX_{a}$ 
(purely mechanical work, $\delta Q = 0$, 
matching the Hellmann--Feynman theorem).

\item \emph{Nullity hub} 
$(T_{1}, T_{0}, \Lambda) = (0, 0, 0)$: 
$\Theta \equiv 0$ (total degeneracy).
\end{itemize}

\subsection{Unification of thermodynamic potentials}
\label{subsec:unified_potentials}

Performing a partial Legendre transform of $\Phi_{\GC}$ 
with respect to the field variables 
$\Lambda_{a} \leftrightarrow X_{a}$ defines the 
conjugate \emph{canonical projective master potential},
\begin{equation}
\Phi_{\Can}(T_{1}, T_{0}, X) 
\equiv 
\Phi_{\GC} + \sum_{a=1}^{m} \Lambda_{a} X_{a} 
= T_{0} {U}_{0} - T_{1} S,
\end{equation}
with differential
\begin{equation}
d\Phi_{\Can} = {U}_{0}\, dT_{0} - S\, dT_{1} 
+ \sum_{a=1}^{m} \Lambda_{a}\, dX_{a}.
\label{eq:dPhi_C}
\end{equation}

All classical energy potentials and Massieu--Planck entropic 
potentials now emerge simply by evaluating $\Phi_{\GC}$, 
$\Phi_{\Can}$, and their $(T_{1}, T_{0})$ Legendre duals on 
either the Energy slice ($T_{0} = 1, T_{1} = T, \Lambda_{a} 
= \lambda_{a}$) or the Massieu slice ($T_{1} = 1, T_{0} 
= \beta, \Lambda_{a} = \alpha_{a}$), as shown in Table~\ref{tab:potentials}. 
Note that for magnetic systems 
$H(B) = H_{0} - B\hat{M}$, ${U}_{0} = \langle H_{0} \rangle$ 
is the zero-field internal energy and 
$G(T, B) = {U}_{0} - TS - BM = \langle H(B) \rangle - TS$ is 
the magnetic Gibbs free energy, while for grand-canonical 
systems $H(\mu) = H_{0} - \mu \hat{N}$, 
$\Phi_{\GC}(T, 1, \mu) = {U}_{0} - TS - \mu N$ is the grand 
potential.

\begin{table*}[t]
\caption{\label{tab:potentials} Unification of energy-representation 
and entropy-representation (Massieu--Planck) thermodynamic 
potentials as affine slices of the homogeneous projective 
master potentials $\Phi_{\GC}$ and $\Phi_{\Can}$. Here 
$\Lambda X \equiv \sum_{a=1}^{m} \Lambda_{a} X_{a}$, 
$\lambda X \equiv \sum_{a=1}^{m} \lambda_{a} X_{a}$, 
and $\alpha X \equiv \sum_{a=1}^{m} \alpha_{a} X_{a}$.}
\begin{ruledtabular}
\begin{tabular}{llll}
Projective potential & Homogeneous expression 
& Energy slice ($T_{0}=1, T_{1}=T, \Lambda=\lambda$) 
& Massieu slice ($T_{1}=1, T_{0}=\beta, \Lambda=\alpha$) 
\\
\hline
$\Phi_{\GC}(T_{1}, T_{0}, \Lambda)$ 
& $T_{0} {U}_{0} - T_{1} S - \Lambda X$ 
& Gibbs / grand potential $G(T, \lambda)$ 
& Negative grand Massieu $-\Psi_{\GC}(\beta, \alpha)$ 
\\
$\Phi_{\Can}(T_{1}, T_{0}, X)$ & $T_{0} {U}_{0} - T_{1} S$ 
& Helmholtz free energy $F(T, X)$ 
& Negative canonical Massieu $-\Psi_{\Can}(\beta, X)$ 
\\
$\Phi_{\GC} + T_{1} S$ & $T_{0} {U}_{0} - \Lambda X$ 
& Enthalpy $H_{\mathrm{en}}(S, \lambda) = {U}_{0} - \lambda X$ 
& Scaled enthalpy $\beta {U}_{0} - \alpha X$ 
\\
$\Phi_{\Can} + T_{1} S$ & $T_{0} {U}_{0}$ 
& Internal energy ${U}_{0}(S, X)$ 
& Dimensionless energy $\beta {U}_{0}$ 
\\
$T_{0} {U}_{0} - \Phi_{\Can}$ & $T_{1} S$
& Scaled entropy $T S$
& Equilibrium entropy $S({U}_{0}, X)$
\end{tabular}
\end{ruledtabular}
\end{table*}

Let us note two prominent features of Table~\ref{tab:potentials}. 

First, forming $\Phi_{\Can}(T_{1}, T_{0}, X)$ by Legendre
transforming $\Lambda_{a} \leftrightarrow X_{a}$ (on the open
interior of the attainable expectation-value domain of
$(\hat{X}_{1}, \dots, \hat{X}_{m})$) assumes that
$\{\Id, \hat{X}_{1}, \dots, \hat{X}_{m}\}$ are linearly
independent, so that the Kubo--Mori susceptibility matrix
$\partial X_{a}/\partial \alpha_{b}$ is positive definite and
$\partial X_{a}/\partial \Lambda_{b}
= T_{1}^{-1}(\partial X_{a}/\partial \alpha_{b})$ is invertible
everywhere on $\mathcal{D} = \{T_{1} \ne 0\}$. 

Second, in rows 
3--5 of Table~\ref{tab:potentials}, one of the temperature 
coordinates has already been Legendre-transformed away: 
$T_{1} \leftrightarrow -S$ in rows 3--4 
(so $H_{\mathrm{en}}(S, \lambda)$ and ${U}_{0}(S, X)$ on 
the Energy slice $T_{0} = 1$ are proper Legendre potentials, 
whereas setting $T_{1} = 1$ simply evaluates them along 
a constrained slice), and $T_{0} \leftrightarrow {U}_{0}$ in 
row 5 (so $S({U}_{0}, X)$ on the Massieu slice $T_{1} = 1$ is 
the proper potential). Moreover, because the equilibrium 
entropy $S({U}_{0}, X)$ forms a concave arch peaking at 
$T = \infty$ (Sec.~\ref{subsec:second_law}), $S({U}_{0}, X)$ is 
globally single-valued, whereas its duals ${U}_{0}(S, X)$ 
and $H_{\mathrm{en}}(S, \lambda)$ are double-valued 
across $T = \infty$, with positive- and negative-temperature 
branches meeting at a fold along the infinite-temperature 
locus $\beta = 0$ (at $S = \ln N$ for 
$H_{\mathrm{en}}(S, \lambda)$ at fixed $\lambda$, and 
at $S = S_{\max}(X) \le \ln N$ for ${U}_{0}(S, X)$ at fixed $X$).

The mystery of why thermodynamics possesses two parallel 
families of potentials---one smooth at $T = 0$ and singular 
at $T = \infty$, the other smooth at $T = \infty$ and singular 
at $T = 0$---thus acquires the following resolution: 
there is only one homogeneous thermodynamic potential 
on the wheel cone, viewed from two \emph{complementary} 
affine charts covering $S^{1}$.

\section{Projective Maxwell Relations on the Wheel}
\label{sec:maxwell}

Because $\Phi_{\GC}(T_{1}, T_{0}, \Lambda)$ is real-analytic
($C^{\omega}$) everywhere on the open domain
$\mathcal{D} = \{T_{1} \ne 0\}$, the equality of mixed second
partial derivatives by Schwarz's theorem produces four projective
Maxwell relations that hold globally across positive, infinite,
and negative temperatures.

\subsection{The four projective Maxwell relations}
\label{subsec:four_maxwell}

Taking all pairs of second derivatives of $\Phi_{\GC}$ 
via Eqs.~\eqref{eq:dPhi_T0}--\eqref{eq:dPhi_T1} 
we get:
\begin{enumerate}
\item \emph{Thermal--entropic curvature relation} 
($\partial_{T_{0}}\partial_{T_{1}}\Phi_{\GC} 
= \partial_{T_{1}}\partial_{T_{0}}\Phi_{\GC}$),
\begin{equation}
-\left(\frac{\partial S}{\partial T_{0}}\right)_{T_{1}, \Lambda} 
= \left(\frac{\partial {U}_{0}}{\partial T_{1}}\right)_{T_{0}, \Lambda}.
\label{eq:PM1}
\end{equation}
\item \emph{Entropy--response relation} 
($\partial_{\Lambda_{a}}\partial_{T_{1}}\Phi_{\GC} 
= \partial_{T_{1}}\partial_{\Lambda_{a}}\Phi_{\GC}$),
\begin{equation}
\left(\frac{\partial S}{\partial \Lambda_{a}}\right)_{T_{1}, T_{0}} 
= \left(\frac{\partial X_{a}}{\partial T_{1}}\right)_{T_{0}, \Lambda}.
\label{eq:PM2}
\end{equation}
\item \emph{Energy--response relation} 
($\partial_{\Lambda_{a}}\partial_{T_{0}}\Phi_{\GC} 
= \partial_{T_{0}}\partial_{\Lambda_{a}}\Phi_{\GC}$),
\begin{equation}
\left(\frac{\partial {U}_{0}}{\partial \Lambda_{a}}\right)_{T_{1}, T_{0}} 
= -\left(\frac{\partial X_{a}}{\partial T_{0}}\right)_{T_{1}, \Lambda}.
\label{eq:PM3}
\end{equation}
\item \emph{Reciprocal susceptibility relation} 
($\partial_{\Lambda_{b}}\partial_{\Lambda_{a}}\Phi_{\GC} 
= \partial_{\Lambda_{a}}\partial_{\Lambda_{b}}\Phi_{\GC}$),
\begin{equation}
\left(\frac{\partial X_{a}}{\partial \Lambda_{b}}\right)_{T_{1}, T_{0}} 
= \left(\frac{\partial X_{b}}{\partial \Lambda_{a}}\right)_{T_{1}, T_{0}}.
\label{eq:PM4}
\end{equation}
\end{enumerate}
An analogous quartet of relations follows immediately from
Eq.~\eqref{eq:dPhi_C} under the symplectic Legendre replacement
$(\Lambda_{a}, X_{a}) \mapsto (X_{a}, -\Lambda_{a})$.

\subsection{Projection onto the Energy and Massieu slices}
\label{subsec:slices}

Because the observables ${U}_{0}$, $S$, and $X_{a}$ are first 
derivatives of a degree-$1$ homogeneous function, they 
are themselves \emph{homogeneous of degree $0$} in 
$(T_{1}, T_{0}, \Lambda)$. Consequently, any observable 
$Y \in \{{U}_{0}, S, X_{1}, \dots, X_{m}\}$ obeys Euler's degree-$0$ 
identity,
\begin{equation}
T_{1}\left(\frac{\partial Y}{\partial T_{1}}\right)_{T_{0}, \Lambda} 
+ T_{0}\left(\frac{\partial Y}{\partial T_{0}}\right)_{T_{1}, \Lambda} 
+ \sum_{b=1}^{m} 
\Lambda_{b}
\left(\frac{\partial Y}{\partial \Lambda_{b}}\right)_{T_{1}, T_{0}} 
= 0.
\label{eq:Euler_deg0}
\end{equation}
Using Eq.~\eqref{eq:Euler_deg0} we 
project Eqs.~\eqref{eq:PM1}--\eqref{eq:PM4} onto either 
affine slice as follows.

\subsubsection{Projection onto the Energy slice 
($T_{0} = 1, T_{1} = T, \Lambda_{a} = \lambda_{a}$)}

Holding $T_{0} = 1$ fixed, we have   
$\partial_{T_{1}}|_{T_{0}=1} = \partial_{T}|_{\lambda}$ and 
$\partial_{\Lambda_{a}}|_{T_{0}=1} = \partial_{\lambda_{a}}|_{T}$. 
At $T_{0} = 1$, Eq.~\eqref{eq:Euler_deg0} eliminates 
the off-slice derivative $\partial_{T_{0}}$,
\begin{equation}
\left.\left(\frac{\partial Y}{\partial T_{0}}\right)_{T_{1}, \Lambda}\right|_{T_{0}=1} 
= 
-T\left(\frac{\partial Y}{\partial T}\right)_{\lambda} 
- \sum_{b=1}^{m} 
\lambda_{b}\left(\frac{\partial Y}{\partial \lambda_{b}}\right)_{T}.
\label{eq:off_slice_E}
\end{equation}
Substituting Eq.~\eqref{eq:off_slice_E} into 
Eqs.~\eqref{eq:PM1}--\eqref{eq:PM4} gives:
\begin{itemize}
\item From Eq.~\eqref{eq:PM2}, the familiar textbook Gibbs 
Maxwell relation,
\begin{equation}
\left(\frac{\partial S}{\partial \lambda_{a}}\right)_{T} 
= \left(\frac{\partial X_{a}}{\partial T}\right)_{\lambda}.
\label{eq:M2_E}
\end{equation}

\item From Eq.~\eqref{eq:PM4}, the symmetry of 
isothermal susceptibilities,
\begin{equation}
\left(\frac{\partial X_{a}}{\partial \lambda_{b}}\right)_{T} 
= \left(\frac{\partial X_{b}}{\partial \lambda_{a}}\right)_{T}.
\label{eq:M4_E}
\end{equation}

\item From Eq.~\eqref{eq:PM3}, the thermodynamic caloric 
equation of state,
\begin{equation}
\left(\frac{\partial {U}_{0}}{\partial \lambda_{a}}\right)_{T} 
= T\left(\frac{\partial X_{a}}{\partial T}\right)_{\lambda} 
+ \sum_{b=1}^{m} 
\lambda_{b}\left(\frac{\partial X_{a}}{\partial \lambda_{b}}\right)_{T}.
\label{eq:M3_E}
\end{equation}

\item From Eq.~\eqref{eq:PM1}, the zero-field energy--entropy
slope identity,
\begin{equation}
\left(\frac{\partial {U}_{0}}{\partial T}\right)_{\lambda}
= T\left(\frac{\partial S}{\partial T}\right)_{\lambda}
+ \sum_{b=1}^{m}
\lambda_{b}\left(\frac{\partial S}{\partial \lambda_{b}}\right)_{T},
\label{eq:M1_E}
\end{equation}
which reduces to the standard heat-capacity relation
$C_{\lambda=0} = (\partial {U}_{0}/\partial T)_{\lambda=0}
= T(\partial S/\partial T)_{\lambda=0}$ at $\lambda = 0$
(and, via Eq.~\eqref{eq:M2_E}, rearranges to
$C_{\lambda} = (\partial H_{\mathrm{en}}/\partial T)_{\lambda}
= T(\partial S/\partial T)_{\lambda}$ for arbitrary $\lambda$).
\end{itemize}
Notice why Eqs.~\eqref{eq:M3_E} and \eqref{eq:M1_E} 
fail at $T = \infty$: 
the products $T (\partial X_{a}/\partial T)_{\lambda}$ and 
$T (\partial S/\partial T)_{\lambda}$ take the indeterminate 
form $\infty \cdot 0 = \bot$ on the Energy slice.

\subsubsection{Projection onto the Massieu slice 
($T_{1} = 1, T_{0} = \beta, \Lambda_{a} = \alpha_{a}$)}

Holding $T_{1} = 1$ fixed gives
$\partial_{T_{0}}|_{T_{1}=1} = \partial_{\beta}|_{\alpha}$ 
and $\partial_{\Lambda_{a}}|_{T_{1}=1} 
= \partial_{\alpha_{a}}|_{\beta}$. 
Evaluating Eq.~\eqref{eq:Euler_deg0} at $T_{1} = 1$ 
eliminates $\partial_{T_{1}}$,
\begin{equation}
\left.\left(\frac{\partial Y}{\partial T_{1}}\right)_{T_{0}, \Lambda}\right|_{T_{1}=1} 
= -\beta\left(\frac{\partial Y}{\partial \beta}\right)_{\alpha} 
- \sum_{b=1}^{m} 
\alpha_{b}\left(\frac{\partial Y}{\partial \alpha_{b}}\right)_{\beta}.
\label{eq:off_slice_M}
\end{equation}
Substituting into Eqs.~\eqref{eq:PM1}--\eqref{eq:PM4} we get
four identities that are globally real-analytic ($C^{\omega}$) for
all $(\beta, \alpha) \in \R^{1+m}$, including $\beta = 0$
($T = \infty$):
\begin{align}
\left(\frac{\partial S}{\partial \beta}\right)_{\alpha} 
&= 
\beta\left(\frac{\partial {U}_{0}}{\partial \beta}\right)_{\alpha} 
+ \sum_{b=1}^{m} 
\alpha_{b}\left(\frac{\partial {U}_{0}}{\partial \alpha_{b}}\right)_{\beta}, \label{eq:M1_M} \\
\left(\frac{\partial S}{\partial \alpha_{a}}\right)_{\beta} 
&= 
-\beta\left(\frac{\partial X_{a}}{\partial \beta}\right)_{\alpha} 
- \sum_{b=1}^{m} 
\alpha_{b}\left(\frac{\partial X_{a}}{\partial \alpha_{b}}\right)_{\beta}, \label{eq:M2_M} \\
\left(\frac{\partial {U}_{0}}{\partial \alpha_{a}}\right)_{\beta} 
&= 
-\left(\frac{\partial X_{a}}{\partial \beta}\right)_{\alpha}, 
\label{eq:M3_M} \\
\left(\frac{\partial X_{a}}{\partial \alpha_{b}}\right)_{\beta} 
&= 
\left(\frac{\partial X_{b}}{\partial \alpha_{a}}\right)_{\beta}. \label{eq:M4_M}
\end{align}
In particular, evaluating Eq.~\eqref{eq:M3_M} and 
Eq.~\eqref{eq:M1_M} on the infinite-temperature 
hyperplane $\beta = 0$ we get the nonsingular 
infinite-temperature Maxwell relations,
\begin{equation}
\left.\left(\frac{\partial {U}_{0}}{\partial \alpha_{a}}\right)_{\beta}\right|_{\beta=0} 
= -\left.\left(\frac{\partial X_{a}}{\partial \beta}\right)_{\alpha}\right|_{\beta=0}, 
\qquad \left.\left(\frac{\partial S}{\partial \beta}\right)_{\alpha}\right|_{\beta=0} 
= \sum_{b=1}^{m} \alpha_{b}\left.\left(\frac{\partial {U}_{0}}{\partial \alpha_{b}}\right)_{\beta}\right|_{\beta=0}.
\label{eq:M_inf}
\end{equation}
As we will explicitly demonstrate for the interacting Ising dimer 
in Sec.~\ref{sec:dimer}, both sides of Eq.~\eqref{eq:M_inf} are 
generically \emph{non-zero} along projective rays $\alpha \ne 0$ 
right at $T = \infty$.

\subsection{Wheel-algebraic consistency and guarded 
cancellation}
\label{subsec:guarded}

Even when one works with physical fields $\lambda_{a}$ rather 
than scaled fields $\alpha_{a} = (/T)\lambda_{a}$, wheel 
algebra automatically enforces chart consistency. At fixed $T$, 
the chain rule gives 
$\partial_{\lambda_{b}} = (/T)\partial_{\alpha_{b}}$, so substituting 
$(\partial X_{a}/\partial \lambda_{b})_{T} 
= (/T)(\partial X_{a}/\partial \alpha_{b})_{\beta}$ into the 
Energy-slice susceptibility symmetry~\eqref{eq:M4_E} 
gives,
\begin{equation}
(/T)\left(\frac{\partial X_{a}}{\partial \alpha_{b}}\right)_{\beta} 
= (/T)\left(\frac{\partial X_{b}}{\partial \alpha_{a}}\right)_{\beta}.
\end{equation}
Multiplying both sides by $T$ using Eq.~\eqref{eq:mul_cancel} 
produces the wheel-guarded identity,
\begin{equation}
\big(1 + 0T + 0(/T)\big)\left(\frac{\partial X_{a}}{\partial \alpha_{b}}\right)_{\beta} 
= 
\big(1 + 0T + 0(/T)\big)\left(\frac{\partial X_{b}}{\partial \alpha_{a}}\right)_{\beta}.
\end{equation}
On the regular overlap $\W^{\times}$, where $0T + 0(/T) = 0$, 
the prefactor becomes $1$ and recovers the Massieu-slice 
symmetry~\eqref{eq:M4_M}. However, at $T = \infty$, 
where $0T = \bot$, the wheel blocks illegal division 
by $/T = 0$, signaling that the non-trivial 
$\alpha$-susceptibility symmetry on the 
$T = \infty$ bridge cannot be inferred from 
the fixed-$\lambda$ relation~\eqref{eq:M4_E} (which collapses 
to $0 = 0$ at $T = \infty$) without lifting to the Massieu chart.

\section{Laws of Thermodynamics on the Wheel}
\label{sec:laws}

\subsection{Entropy as a concave arch and the Second Law}
\label{subsec:second_law}

Let us fix external parameters $\lambda$ and consider the
maximum-entropy problem \cite{Jaynes1957}: maximize the von
Neumann entropy $S(\rho) = -\Tr(\rho \ln \rho)$ over all density
matrices $\rho$ on $\mathcal{H} \cong \C^{N}$ subject to fixed
average energy $U = \Tr(\rho H) \in (E_{1}, E_{K})$. As proved
explicitly in Appendix~\ref{app:concavity}, the unique maximizer
is the canonical Gibbs state $\rho(T)$ of Eq.~\eqref{eq:gibbs},
where the Lagrange multiplier $\beta = /T \in \R$ is fixed
implicitly by $U(T) = U$, and differentiation along the
equilibrium curve yields
\begin{equation}
\frac{dS}{dU} = /T, \qquad
\frac{dU}{d(/T)} = -\Var_{T}(H) < 0, \qquad
\frac{d^{2}S}{dU^{2}} = -\frac{1}{\Var_{T}(H)} < 0,
\label{eq:S_concavity}
\end{equation}
where
$\Var_{T}(H) = \sum_{k=1}^{K} P_{k}(T)\big(E_{k} - U(T)\big)^{2} > 0$
on $S^{1} \setminus \{0\}$ (since $E_{1} < E_{K}$ and every
$P_{k}(T) > 0$). Note the contrast with the microcanonical
ensemble: whereas the canonical ensemble fixes mean energy $U$
(or $T$) and yields a smooth curve $S(U)$ even for small finite
$N$, the microcanonical ensemble fixes exact energy $E$ on
discrete shells $E_{k}$, so its Boltzmann entropy
$S_{\mathrm{B}}(E) = \ln\Omega(E)$ requires coarse-graining and
becomes equivalent to the canonical arch $S(U)$ only in the
thermodynamic limit (Sec.~\ref{sec:discussion}).

The equilibrium entropy $S(U)$ on $[E_{1}, E_{K}]$ therefore forms
a strictly concave arch:
\begin{enumerate}
\item It rises from the ground-state floor $S(E_{1}) = \ln g_{1}$
with positive slope $/T > 0$ (the positive-$T$ arc of the wheel).

\item It achieves a smooth global maximum $S(\bar{E}) = \ln N$
with zero slope $/T = 0 \iff T = \infty$ (the infinite-temperature
bridge).

\item It descends to the ceiling-state floor
$S(E_{K}) = \ln g_{K}$ with negative slope $/T < 0$ (the
negative-$T$ arc of the wheel).
\end{enumerate}

Now bring two discrete-spectrum systems $A$ and $B$ at rim
temperatures $T_{A}, T_{B} \in S^{1} \setminus \{0\}$ into weak
thermal contact, transferring an infinitesimal amount of heat
$\delta Q$ from $A$ to $B$ ($\delta U_{A} = -\delta Q$,
$\delta U_{B} = +\delta Q$). Unlike the Kelvin--Planck
work-extraction statement---which reverses sign at $T < 0$
(Sec.~\ref{subsec:carnot})---the entropic Second Law
$\delta S_{\tot} \ge 0$ holds uniformly across the entire
punctured rim $S^{1} \setminus \{0\}$ (and follows microscopically
for arbitrary $\beta_{A}, \beta_{B} \in \R$ from energy-conserving
unitary contact between initial Gibbs states via non-negativity of
quantum mutual information and relative entropy). Evaluating the
total entropy change therefore gives
\begin{equation}
\delta S_{\tot} = \delta S_{A} + \delta S_{B}
= \big(/T_{B} - /T_{A}\big)\,\delta Q \ge 0.
\label{eq:second_law}
\end{equation}


\begin{figure*}[t]
\centering
\begin{tikzpicture}[scale=0.88, >=Stealth, font=\small]
  \node[font=\bfseries] at (-3.1, 2.75) {(a)};

  \draw[red!75!black, line width=1.6pt] (90:2.0) arc (90:262:2.0);
  \draw[blue!75!black, line width=1.6pt] (90:2.0) arc (90:-82:2.0);

  \draw[->, red!70!black, line width=0.9pt] (225:2.38) arc (225:135:2.38);
  \draw[->, green!50!black, line width=0.95pt] (114:2.38) arc (114:66:2.38);
  \draw[->, blue!70!black, line width=0.9pt] (45:2.38) arc (45:-45:2.38);

  \node[red!70!black, font=\scriptsize, align=center] at (-3.25, 0.15) {Negative $T$\\($/T < 0$)\\hotter};
  \node[blue!70!black, font=\scriptsize, align=center] at (3.22, 0.15) {Positive $T$\\($/T > 0$)\\colder};
  \node[green!45!black, font=\scriptsize] at (0, 2.68) {Heat flow across $T = \infty$};

  \fill[green!50!black] (0, 2.0) circle (2.8pt);
  \node[anchor=north, font=\scriptsize, align=center] at (0, 1.7) {$T = \infty$ ($\beta = 0$)\\$\rho = \Id/N,\; S = \ln N$};

  \fill[white] (262:2.0) circle (2.4pt);
  \draw[red!75!black, line width=1.0pt] (262:2.0) circle (2.4pt);
  \fill[white] (-82:2.0) circle (2.4pt);
  \draw[blue!75!black, line width=1.0pt] (-82:2.0) circle (2.4pt);

  \node[anchor=north east, red!75!black, font=\scriptsize, align=right] at (-0.32, -2.02) {$T \to 0^{-}$\\ceiling $\Pi_{K}/g_{K}$};
  \node[anchor=north west, blue!75!black, font=\scriptsize, align=left] at (0.32, -2.02) {$T \to 0^{+}$\\ground $\Pi_{1}/g_{1}$};
  \node[font=\scriptsize, black!80] at (0, -3.0) {$T = 0$ seam (tear)};

  \fill[white] (0, 0) circle (3.8pt);
  \draw[black, line width=0.9pt] (0, 0) circle (3.8pt);
  \fill[black] (0, 0) circle (1.3pt);
  \node[anchor=north, font=\scriptsize, align=center] at (0, -0.18) {Hub $\bot = 0/0$\\(degenerate $H$)};

  \node[font=\bfseries] at (4.3, 2.75) {(b)};

  \draw[->, black!85, line width=0.85pt] (4.9, -1.9) -- (11.9, -1.9);
  \draw[->, black!85, line width=0.85pt] (4.9, -1.9) -- (4.9, 2.35);
  \node[anchor=west, font=\small] at (11.95, -1.9) {$U$};
  \node[anchor=south, font=\small] at (5.2, 2.38) {$S(U)$};

  \draw[dashed, black!35, line width=0.6pt] (5.7, -1.9) -- (5.7, -1.15);
  \draw[dashed, black!35, line width=0.6pt] (8.3, -1.9) -- (8.3, 1.75);
  \draw[dashed, black!35, line width=0.6pt] (10.9, -1.9) -- (10.9, -0.75);

  \draw[dashed, black!35, line width=0.6pt] (4.9, -1.15) -- (5.7, -1.15);
  \draw[dashed, black!35, line width=0.6pt] (4.9, -0.75) -- (10.9, -0.75);
  \draw[dashed, black!35, line width=0.6pt] (4.9, 1.75) -- (8.3, 1.75);

  \node[anchor=north, font=\footnotesize] at (5.7, -1.96) {$E_{1}$};
  \node[anchor=north, font=\footnotesize] at (8.3, -1.96) {$\bar{E}$};
  \node[anchor=north, font=\footnotesize] at (10.9, -1.96) {$E_{K}$};
  \node[anchor=east, font=\footnotesize] at (4.84, -1.18) {$\ln g_{1}$};
  \node[anchor=east, font=\footnotesize] at (4.84, -0.72) {$\ln g_{K}$};
  \node[anchor=east, font=\footnotesize] at (4.84, 1.75) {$\ln N$};

  \draw[blue!75!black, line width=1.6pt] (5.7, -1.15) .. controls (5.7, 0.85) and (6.9, 1.75) .. (8.3, 1.75);
  \draw[red!75!black, line width=1.6pt] (8.3, 1.75) .. controls (9.7, 1.75) and (10.9, 0.95) .. (10.9, -0.75);

  \draw[green!50!black, line width=0.9pt] (7.25, 1.75) -- (9.35, 1.75);
  \fill[green!50!black] (8.3, 1.75) circle (2.6pt);
  \node[anchor=south, green!45!black, font=\scriptsize] at (8.3, 1.85) {$dS/dU = /T = 0$ ($T = \infty$)};

  \fill[white] (5.7, -1.15) circle (2.4pt);
  \draw[blue!75!black, line width=1.0pt] (5.7, -1.15) circle (2.4pt);
  \fill[white] (10.9, -0.75) circle (2.4pt);
  \draw[red!75!black, line width=1.0pt] (10.9, -0.75) circle (2.4pt);

  \node[blue!75!black, font=\scriptsize, align=left] at (7.1, 0.85) {$/T > 0$\\($T > 0$)};
  \node[red!75!black, font=\scriptsize, align=right] at (9.5, 0.85) {$/T < 0$\\($T < 0$)};
  \node[blue!75!black, font=\scriptsize, align=center] at (6.2, -1.6) {Third Law\\($T \to 0^{+}$)};
  \node[red!75!black, font=\scriptsize, align=center] at (10.38, -1.36) {Mirror Third Law\\($T \to 0^{-}$)};

  \draw[->, black!75, line width=0.9pt] (9.9, -0.15) -- (6.7, -0.15);
  \node[anchor=south, black!75, font=\scriptsize] at (8.3, -0.10) {Heat flow (hotter $\to$ colder)};
\end{tikzpicture}
\caption{\label{fig:laws} Geometric realization of the Second 
and Third Laws on the thermodynamic wheel for a finite 
discrete spectrum ($E_{1} < E_{K}$). (a) On the rim $S^{1}$, 
the pole $T = \infty$ ($\beta = 0$) is a smooth analytic bridge 
occupied by the maximally mixed state $\rho = \Id/N$, whereas 
the pole $T = 0$ ($\beta = \infty$) is a physical tear separating 
the orthogonal ceiling subspace $\Pi_{K}/g_{K}$ ($T \to 0^{-}$) 
from the ground subspace $\Pi_{1}/g_{1}$ ($T \to 0^{+}$). 
By Eq.~\eqref{eq:second_law}, spontaneous heat flows clockwise 
around the punctured rim $S^{1} \setminus \{0\}$ from 
negative temperatures, across $T = \infty$, down toward 
$T \to 0^{+}$. (b) Corresponding strictly concave equilibrium 
entropy arch $S(U)$ on $[E_{1}, E_{K}]$, with slope $dS/dU = /T$. 
The arch peaks smoothly with horizontal tangent at 
$U = \bar{E}$ ($T = \infty$, $S = \ln N$) and meets both 
energy boundaries with vertical tangents ($/T \to \pm\infty$), 
illustrating Nernst's Third Law at $E_{1}$ ($S \to \ln g_{1}$) and 
the mirror Third Law at $E_{K}$ ($S \to \ln g_{K}$).}
\end{figure*}
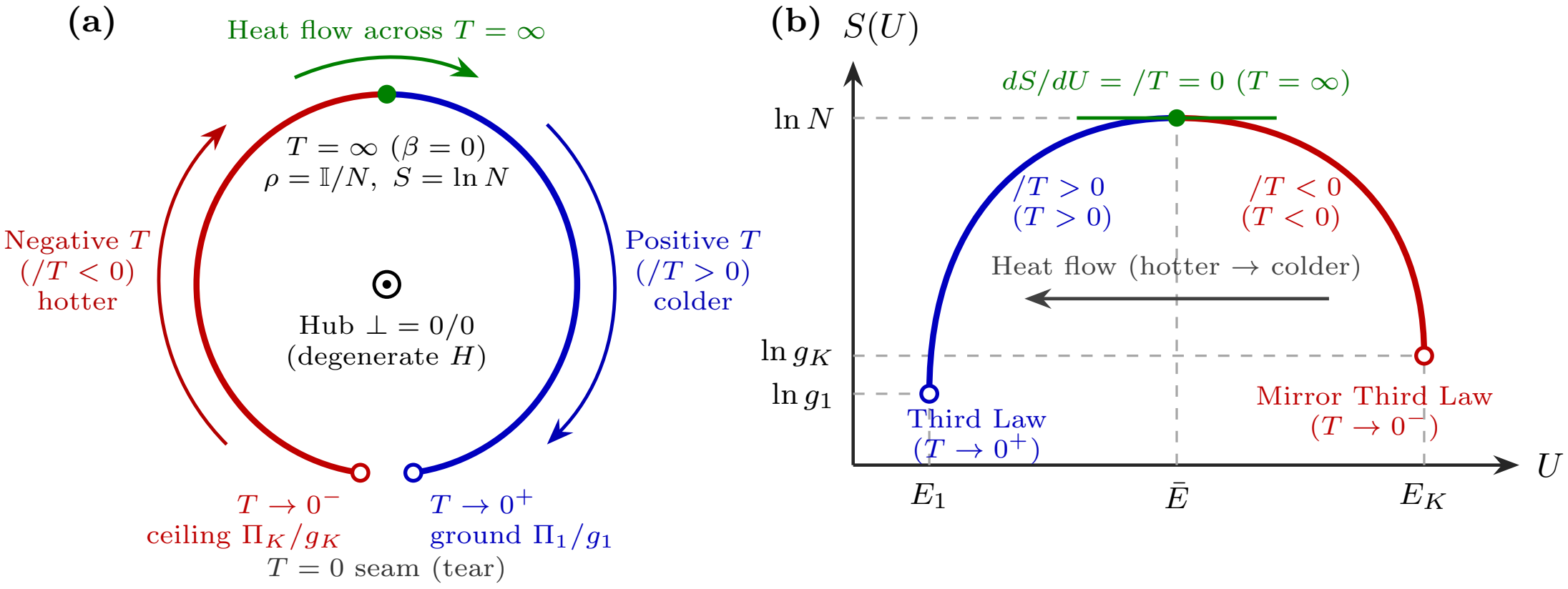


Figure~\ref{fig:laws} contrasts the resulting circular hotness flow 
on $S^{1} \setminus \{0\}$ with the concave equilibrium entropy 
arch $S(U)$.

Equation~\eqref{eq:second_law} induces a strict total 
\emph{hotness ordering} $\succ$ on the punctured rim 
$S^{1} \setminus \{0\}$:
\begin{equation}
T_{A} \succ T_{B} \quad \Longleftrightarrow \quad /T_{A} < /T_{B}.
\end{equation}
Geometrically, the Second Law is a \emph{directed flow around 
the cut circle $S^{1} \setminus \{0\}$}: heat flows spontaneously 
from hotter to colder states starting near the ceiling side $0^{-}$, 
moving smoothly across the $T = \infty$ bridge, and flowing 
down toward the ground side $0^{+}$, without ever crossing 
the puncture at $T = 0$. In particular, every negative temperature 
($/T < 0$) is hotter than $T = \infty$ ($/T = 0$), which in turn 
is hotter than every positive temperature ($/T > 0$). If either system 
sits at the hub ($T = \bot$, completely degenerate spectrum), 
$\delta Q = 0$ and no heat can be transferred.

\subsection{Unified Carnot theorem across the entire rim}
\label{subsec:carnot}

Consider an arbitrary cyclic thermodynamic engine interacting
with two heat reservoirs at rim temperatures
$T_{h}, T_{c} \in S^{1} \setminus \{0\}$, labeled so that the
hotter bath $h$ precedes the colder bath $c$ in the Second-Law
ordering ($T_{h} \succ T_{c}$, i.e., $/T_{h} < /T_{c}$). Let
$Q_{h}$ and $Q_{c}$ denote the heat absorbed \emph{by the engine}
from baths $h$ and $c$ during one cycle, and let $W$ be the net
mechanical work output. Because the engine returns to its initial
state after each cycle ($\Delta U_{\mathrm{eng}} = 0$,
$\Delta S_{\mathrm{eng}} = 0$), the First Law and the wheel-form
Clausius inequality (total reservoir entropy change
$\Delta S_{\mathrm{res}} = -(/T_{h})Q_{h} - (/T_{c})Q_{c} \ge 0$)
take the compact form
\begin{equation}
W = Q_{h} + Q_{c}, \qquad (/T_{h})\, Q_{h} + (/T_{c})\, Q_{c} \le 0.
\label{eq:carnot_laws}
\end{equation}

For any non-trivial \emph{reversible} cycle (equality in
the Clausius relation, with not all of $W_{\rev}, Q_{h}, Q_{c}$
zero), solving Eq.~\eqref{eq:carnot_laws} we get the single
wheel-algebraic Carnot efficiency formula
\begin{equation}
\eta_{\rev} \equiv W_{\rev}(/Q_{h}) = 1 - T_{c}(/T_{h}),
\label{eq:carnot_rev}
\end{equation}
valid across the entire punctured rim. (In the boundary case
$T_{h} < 0$, $T_{c} = \infty$, the Clausius equality forces
$Q_{h} = 0$ and $W_{\rev} = Q_{c} \ne 0$, so both sides of
Eq.~\eqref{eq:carnot_rev} agree at $\infty$.) Note also that if
two identical infinite-temperature baths are coupled
($T_{h} = T_{c} = \infty$), Eq.~\eqref{eq:carnot_rev} evaluates
directly in $\WR$ to
$\eta_{\rev} = 1 - \infty \cdot 0 = 1 - \bot = \bot$, accurately
signaling that the Clausius equality
$0 \cdot Q_{h} + 0 \cdot Q_{c} = 0$ leaves the split between
$Q_{h}$ and $Q_{c}$---and hence the ratio
$\eta_{\rev} = 1 + Q_{c}(/Q_{h})$---completely undetermined.

For general (possibly irreversible) cycles, the sign of the
inverse temperature $/T_{c}$ splits the punctured rim into two
physically distinct regimes \cite{Ramsey1956,Landsberg1977},
because dividing an inequality by $/T_{c}$ preserves its
direction when $/T_{c} > 0$ and reverses its direction when
$/T_{c} < 0$:

\subsubsection{Regime A: Colder reservoir is positive
($/T_{c} > 0$, i.e., $T_{c} > 0$)}

Here the hotter bath $T_{h}$ may be positive ($T_{h} > T_{c}$),
infinite ($T_{h} = \infty$), or negative ($T_{h} < 0$).
Eliminating $Q_{c} = W - Q_{h}$ in Eq.~\eqref{eq:carnot_laws}
gives
\begin{equation}
(/T_{c})\, W \le \big(/T_{c} - /T_{h}\big)\, Q_{h}.
\end{equation}
Since $/T_{c} > 0$ and $/T_{c} - /T_{h} > 0$, producing positive
work ($W > 0$) requires absorbing heat from bath $h$
($Q_{h} > 0$). Dividing by $(/T_{c}) Q_{h} > 0$ (and noting
$/(/T_{c}) = T_{c}$ on $\W^{\times}$) produces the universal upper
bound
\begin{equation}
\eta \equiv \frac{W}{Q_{h}} \le 1 - T_{c}(/T_{h}).
\label{eq:carnot_A}
\end{equation}
Equation~\eqref{eq:carnot_A} unifies three physical sub-regimes:
\begin{itemize}
\item \emph{Standard positive-temperature engine
($0 < T_{c} < T_{h} < \infty$):}
$0 < \eta_{\max} = 1 - T_{c}/T_{h} < 1$, recovering Carnot's
classical bound.

\item \emph{Infinite-temperature source
($T_{h} = \infty, T_{c} > 0$):} Wheel arithmetic gives directly
$\eta_{\max} = 1 - T_{c} \cdot 0 = 1$ ($100\%$ efficiency).
Because $/T_{h} = 0$, extracting heat $Q_{h} > 0$ from bath $h$
produces zero first-order entropy reduction in bath $h$, so no
waste heat ($Q_{c} = 0$) need be rejected into bath $c$ to
satisfy the Second Law.

\item \emph{Cross-pole engine ($T_{h} < 0 < T_{c}$):}
Here $/T_{h} < 0$, so $\eta_{\max} = 1 + T_{c}/|T_{h}| > 1$
(efficiency strictly greater than $100\%$). Extracting heat
$Q_{h} > 0$ from the negative-temperature bath \emph{increases}
its entropy by $|/T_{h}| Q_{h} > 0$, which allows the engine to
absorb heat $Q_{c} > 0$ simultaneously from the
positive-temperature bath $T_{c}$ (reducing its entropy by
$(/T_{c}) Q_{c} \le |/T_{h}| Q_{h}$) and convert $Q_{h} + Q_{c}$
completely into work.
\end{itemize}

\subsubsection{Regime B: Both reservoirs are non-positive
($/T_{h} < /T_{c} \le 0$)}

Here $T_{h} < 0$, while $T_{c}$ is either negative
($T_{c} < T_{h} < 0$, so $|T_{c}| > |T_{h}|$) or infinite
($T_{c} = \infty$). Eliminating $Q_{h} = W - Q_{c}$ in
Eq.~\eqref{eq:carnot_laws} we find
\begin{equation}
\big(/T_{c} - /T_{h}\big)\, Q_{c}
\le -(/T_{h})\, W = |/T_{h}|\, W.
\label{eq:carnot_B_raw}
\end{equation}
A subtle and physically nontrivial reversal occurs here, first
noted by Ramsey \cite{Ramsey1956} and analyzed in detail by
Landsberg \cite{Landsberg1977}. Consider a cycle that draws heat
$Q_{c} > 0$ from the colder bath $c$ and exchanges heat $Q_{h}$
with the hotter negative-temperature bath $h$ (with $-Q_{h}$
rejected into bath $h$), producing net work
$W = Q_{c} - (-Q_{h})$. Because rejecting heat into a
negative-temperature bath \emph{decreases} its entropy by
$|/T_{h}|(-Q_{h})$, the Clausius inequality places an
\emph{upper bound} on the fraction of heat that can be dumped
into bath $h$:
\begin{equation}
\frac{-Q_{h}}{Q_{c}} \le T_{h}(/T_{c}) \in [0, 1).
\label{eq:carnot_B_dump}
\end{equation}
Since $W/Q_{c} = 1 - (-Q_{h})/Q_{c}$,
Eq.~\eqref{eq:carnot_B_dump} translates into a \emph{lower bound}
on the work-to-heat ratio $\eta' \equiv W/Q_{c}$:
\begin{equation}
\eta' \equiv \frac{W}{Q_{c}} \ge 1 - T_{h}(/T_{c}) \in (0, 1].
\label{eq:carnot_B}
\end{equation}
Equality holds for a reversible cycle, while irreversibility
\emph{increases} $\eta'$ by reducing the heat rejected into bath
$h$ (up to $\eta' = 1$ at $Q_{h} = 0$, or even $\eta' > 1$ if
$Q_{h} > 0$ is also extracted from bath $h$). At $T_{c} = \infty$,
wheel arithmetic gives $T_{h}(/\infty) = T_{h} \cdot 0 = 0$, so
Eq.~\eqref{eq:carnot_B_dump} requires $-Q_{h} \le 0$ and
Eq.~\eqref{eq:carnot_B} gives $\eta' \ge 1$ (no heat can be
rejected into bath $h$ using only a $\beta_{c} = 0$ source).
Conversely, in Regime B the Second Law acts as an upper bound on
\emph{work-to-heat conversion} (heat pumping into a
negative-temperature reservoir), mirroring the Kelvin--Planck
asymmetry: whereas heat cannot be converted completely into work
from a single positive-temperature bath, work cannot be converted
completely into heat absorbed by a single negative-temperature
bath.

\subsection{The Third Law and the mirror Third Law as 
pole symmetry breaking}
\label{subsec:third_law}

In standard formulations, the Third Law of thermodynamics 
(Nernst's heat theorem \cite{Nernst1906} and the unattainability 
of absolute zero \cite{Masanes2017}) often appears disconnected 
from the First and Second Laws. On the thermodynamic wheel, 
the Third Law emerges directly from the interplay between 
the algebraic symmetry of $\WR$ and the analytic structure 
of the Gibbs state $\rho(T) = e^{-(/T)H}/Z(T)$:

\begin{enumerate}
\item \emph{Algebraic symmetry versus analytic pole breaking:}
In the wheel algebra $\WR$, the involution $T \leftrightarrow /T$
exchanges $T = \infty$ and $T = 0$ symmetrically. In the Boltzmann
weight $e^{-(/T)H}$, however, the two poles behave completely
differently. At $T = \infty$, the exponent $-(/\infty)H = 0$ sits
at a regular (analytic) point of the matrix exponential, making
$T = \infty$ a smooth bridge traversable in finite time with
finite resources \cite{Purcell1951,Braun2013}. At $T = 0$, by
contrast, $/T = \infty$ is an \emph{essential singularity} of the
exponential map: approaching from $T \to 0^{+}$ projects onto the
ground subspace $\Pi_{1}/g_{1}$, while approaching from
$T \to 0^{-}$ projects onto the orthogonal ceiling subspace
$\Pi_{K}/g_{K}$. The circle $S^{1}$ is physically torn open at
$T = 0$.

\item \emph{Nernst's theorem and the mirror Third Law:}
Let $\Delta_{1} \equiv E_{2} - E_{1} > 0$ be the ground-state
energy gap to the first excited distinct level $E_{2}$ (degeneracy
$g_{2}$), and let $\Delta_{K} \equiv E_{K} - E_{K-1} > 0$ be the
ceiling gap to the nearest distinct level $E_{K-1}$ below $E_{K}$
(degeneracy $g_{K-1}$). Expanding $Z(T)$ and $S(T)$ from
Eqs.~\eqref{eq:gibbs}--\eqref{eq:S_deg} asymptotically near the
two sides of the $T = 0$ seam we get,
\begin{align}
S(T) &= \ln g_{1}
+ \frac{g_{2}}{g_{1}}\left(\frac{\Delta_{1}}{T} + 1\right)
e^{-\Delta_{1}/T}
+ o\!\left(e^{-\Delta_{1}/T}\right)
\qquad (T \to 0^{+}),
\label{eq:third_plus} \\
S(T) &= \ln g_{K}
+ \frac{g_{K-1}}{g_{K}}\left(\frac{\Delta_{K}}{|T|} + 1\right)
e^{-\Delta_{K}/|T|}
+ o\!\left(e^{-\Delta_{K}/|T|}\right)
\qquad (T \to 0^{-}),
\label{eq:third_minus}
\end{align}
where the subleading remainder at $T \to 0^{+}$ is
$O\!\left(T^{-1} e^{-\tilde{\Delta}_{1}/T}\right)$ with
$\tilde{\Delta}_{1} = 2\Delta_{1}$ when $K = 2$ and
$\tilde{\Delta}_{1} = \min(2\Delta_{1}, E_{3} - E_{1})$ when
$K \ge 3$ (and analogously $\tilde{\Delta}_{K} = 2\Delta_{K}$ or
$\min(2\Delta_{K}, E_{K} - E_{K-2})$ at $T \to 0^{-}$). Thus, as
$T \to 0^{+}$, the entropy converges exponentially to $\ln g_{1}$
(zero for a non-degenerate ground state), independent of any
continuous change in control parameters $\lambda$ that preserves
$g_{1}$---which is Nernst's heat theorem. By reflection of the
$S(U)$ arch, the thermodynamic wheel predicts a \emph{mirror
Third Law} as $T \to 0^{-}$: the entropy converges exponentially
to $\ln g_{K}$ (zero for a non-degenerate ceiling state),
independent of any parameter variation that preserves $g_{K}$.

\item \emph{Symmetrical unattainability of the $T = 0$ seam:}
At both feet of the concave $S(U)$ arch, the slope $dS/dU = /T$
becomes vertical ($\pm\infty$) while the isothermal entropy width
$\Delta S(T, \lambda_{1} \to \lambda_{2})$ vanishes exponentially
by Eqs.~\eqref{eq:third_plus}--\eqref{eq:third_minus}. Driving an
equilibrium state from any interior point of the punctured rim
${\cal U}_{\infty} = S^{1} \setminus \{0\}$ to either side of the
$T = 0$ tear requires moving the natural canonical coordinate
$\beta = /T$ across an infinite distance $|\Delta\beta| = \infty$.
This divergence has clear mathematical, topological, geometric,
and physical meanings:
\begin{itemize}
\item \emph{Topologically (on the wheel),} removing the tear
$T = 0$ turns the compact circle $S^{1}$ into the non-compact
Massieu chart ${\cal U}_{\infty} \cong \R$; although Alexandroff
neighborhoods of $0$ on $S^{1}$ correspond to exterior sets
$\{|\beta| > X\}$, any compact set of states reachable in finitely
many bounded operations stays inside a finite interval
$|\beta| \le \beta_{\max} < \infty$, separated from both
open ends $\beta \to \pm\infty$.

\item \emph{Geometrically (in the homogeneous cone of
Fig.~\ref{fig:cone}),} a ray of temperature $T$ intersects the
vertical Massieu slice $T_{1} = 1$ at height $T_{0} = \beta$:
crossing $T = \infty$ moves smoothly through $(1,0)$ at finite
distance, whereas rotating toward the vertical $T = 0$ seam
($T_{1} = 0$) makes the ray parallel to the slice $T_{1} = 1$,
sending the intersection point $(1, \beta)$ to infinity along
$T_{0} \to \pm\infty$.

\item \emph{Physically,} because $\beta$ is the intensive control
variable conjugate to $U$, suppressing all excited (or
non-ceiling) populations $e^{-|\beta|\Delta}$ to zero
while the available entropy width vanishes exponentially prevents
reaching $T = 0^{+}$ or $T = 0^{-}$ in any finite-step protocol
with finite resources \cite{Masanes2017}.
\end{itemize}
Interestingly, this contrasts with the statistical geometry of the
\emph{Gibbs manifold}---the smooth family of equilibrium states
$\rho(\beta, \alpha)$ viewed as a curved statistical space: its
\emph{Fisher--Rao (Ruppeiner) geodesic
distance} \cite{Ruppeiner1995}, defined by integrating 
the fluctuation line element
$ds = \sqrt{\Var_{T}(H)}\,|d\beta|$ (which counts statistically
distinguishable thermal steps), remains \emph{finite} from
$T = \infty$ to $T = 0^{\pm}$ (for example, $\pi/2$ for 
a non-degenerate two-level system, or
more generally $2\arccos\sqrt{g_{1}/(g_{1}+g_{2})}$ when
degeneracies $g_{1}, g_{2}$ differ) because $\Var_{T}(H)$ 
exponentially vanishes as
$|\beta| \to \infty$, even while the canonical control distance
$|\Delta\beta|$ and operational resource cost diverge 
on both sides of the seam.
\end{enumerate}

In geometric terms, the Third Law states that on 
the thermodynamic wheel, \emph{$T = \infty$ is a bridge one 
can walk across, whereas $T = 0$ is a cliff edge with two 
disconnected sides.}

\section{Example: The Interacting Two-Spin Ising Dimer}
\label{sec:dimer}

To demonstrate the projective master potential, wheel defect 
diagnostics, and nonsingular $T = \infty$ Maxwell relations on 
an interacting discrete system ($H_{0} \ne 0$), we solve 
the two-spin Ising dimer in a uniform longitudinal magnetic 
field $B$,
\begin{equation}
H(B) 
= 
H_{0} - B \hat{M} 
= 
-J \sigma_{1}^{z} \sigma_{2}^{z} 
- B (\sigma_{1}^{z} + \sigma_{2}^{z}),
\label{eq:dimer_H}
\end{equation}
where $\sigma_{k}^{z}$ ($k = 1, 2$) are Pauli-$z$ matrices 
with eigenvalues $\pm 1$, $J \in \R$ is the exchange 
coupling (ferromagnetic for $J > 0$), and 
$N = \dim \mathcal{H} = 4$. The four computational-basis 
eigenstates have pairs of $(H_{0}, \hat{M})$ eigenvalues 
$(-J, +2)$ for $|\uparrow\uparrow\rangle$, $(-J, -2)$ for 
$|\downarrow\downarrow\rangle$, and $(+J, 0)$ for 
the doubly degenerate antiferromagnetic states 
$|\uparrow\downarrow\rangle, |\downarrow\uparrow\rangle$.

\subsection{Projective master potential and equilibrium 
observables}
\label{subsec:dimer_pot}

Introducing the homogeneous coordinates $(T_{1}, T_{0}, \Lambda)$ 
with $\beta = T_{0}/T_{1}$ and $\alpha = \Lambda/T_{1} = (/T)B$, 
the projective partition function~\eqref{eq:Zproj} and projective
master potential~\eqref{eq:Phi_GC} are closed-form and
real-analytic on the entire domain $\mathcal{D} = \{T_{1} \ne 0\}$ 
(see Appendix~\ref{app:dimer} for
step-by-step derivations of Eqs.~\eqref{eq:dimer_Z}--\eqref{eq:dimer_beta0}),
\begin{align}
Z_{\proj}(T_{1}, T_{0}, \Lambda) 
&= 
2 e^{(T_{0}/T_{1})J} \cosh\!\left(\frac{2\Lambda}{T_{1}}\right) 
+ 2 e^{-(T_{0}/T_{1})J}, 
\label{eq:dimer_Z} 
\\
\Phi_{\GC}(T_{1}, T_{0}, \Lambda) 
&= 
-T_{1} \ln\!\left[2 e^{(T_{0}/T_{1})J} \cosh\!\left(\frac{2\Lambda}{T_{1}}\right) 
+ 2 e^{-(T_{0}/T_{1})J}\right]. 
\label{eq:dimer_Phi}
\end{align}
Differentiating Eq.~\eqref{eq:dimer_Phi} via 
Eqs.~\eqref{eq:dPhi_T0}--\eqref{eq:dPhi_T1} gives 
the zero-field interaction energy ${U}_{0} = \langle H_{0} \rangle$ 
and magnetization $M = \langle \hat{M} \rangle$ as 
degree-$0$ functions of $(\beta, \alpha)$,
\begin{align}
{U}_{0}(\beta, \alpha) &= \frac{\partial \Phi_{\GC}}{\partial T_{0}} 
= 
-J\,\frac{e^{\beta J}\cosh(2\alpha) 
- e^{-\beta J}}{e^{\beta J}\cosh(2\alpha) + e^{-\beta J}}, 
\label{eq:dimer_U0} \\
M(\beta, \alpha) 
&= 
-\frac{\partial \Phi_{\GC}}{\partial \Lambda} 
= \frac{2 e^{\beta J}\sinh(2\alpha)}{e^{\beta J}\cosh(2\alpha) 
+ e^{-\beta J}}. 
\label{eq:dimer_M}
\end{align}
The von Neumann entropy follows directly from 
Eq.~\eqref{eq:Euler_Phi} as $S(\beta, \alpha) 
= \ln Z_{\proj}(1, \beta, \alpha) + \beta {U}_{0}(\beta, \alpha) 
- \alpha M(\beta, \alpha)$.

\subsection{Non-trivial Maxwell relation directly on the 
$T = \infty$ bridge}
\label{subsec:dimer_inf}

Now restrict to the projective infinite-temperature ray 
$(T_{1}, T_{0}, \Lambda) = (1, 0, \alpha)$, which corresponds to 
taking $T \to \infty$ and $B \to \infty$ simultaneously while holding 
the scaled field $\alpha = B/T \in \R$ fixed. In standard 
$(T, B)$ coordinates, this entire regime is hidden inside the 
indeterminate ratio $\infty/\infty$. On the Massieu slice of the 
wheel cone, setting $\beta = 0$ in 
Eqs.~\eqref{eq:dimer_U0}--\eqref{eq:dimer_M} and applying 
the double-angle identities 
$\cosh(2\alpha) - 1 = 2\sinh^{2}\alpha$, 
$\cosh(2\alpha) + 1 = 2\cosh^{2}\alpha$, 
and $\sinh(2\alpha) = 2\sinh\alpha\cosh\alpha$ yields
\begin{equation}
{U}_{0}(0, \alpha) 
= -J\tanh^{2}\alpha, \qquad M(0, \alpha) 
= 2\tanh\alpha, \qquad S(0, \alpha) 
= 2\ln(2\cosh\alpha) - 2\alpha\tanh\alpha.
\label{eq:dimer_beta0}
\end{equation}
Physically, at $\beta = 0$ the exchange factor 
$e^{\pm \beta J} = 1$ drops out of the density matrix 
$\rho(0, \alpha) \propto e^{\alpha(\sigma_{1}^{z} + \sigma_{2}^{z})}$, 
so the two spins become statistically independent (explaining why 
$M$ and $S$ equal twice those of a single spin in field $\alpha$). 
Yet the interaction energy ${U}_{0}(0, \alpha) = 
-J\langle \sigma_{1}^{z} \rangle \langle \sigma_{2}^{z} \rangle 
= -J\tanh^{2}\alpha$ is strictly non-zero whenever 
$\alpha \ne 0$, because the scaled field polarizes both spins along 
the same axis.

Let us verify Projective Maxwell Relation \eqref{eq:M3_M} directly 
on the $T = \infty$ hyperplane $\beta = 0$. 
Differentiating ${U}_{0}(0, \alpha)$ with respect to $\alpha$ gives
\begin{equation}
\left.\left(\frac{\partial {U}_{0}}{\partial \alpha}\right)_{\beta}\right|_{\beta=0} 
= -2J \tanh\alpha \sech^{2}\alpha.
\label{eq:dimer_LHS}
\end{equation}
Independently, differentiating $M(\beta, \alpha)$ 
in Eq.~\eqref{eq:dimer_M} with respect to $\beta$ at fixed 
$\alpha$ and then setting $\beta = 0$ gives
\begin{align}
-\left.\left(\frac{\partial M}{\partial \beta}\right)_{\alpha}\right|_{\beta=0} &= 
-\frac{2J\sinh(2\alpha)\big[\cosh(2\alpha) + 1\big] - 2\sinh(2\alpha)\big[J\cosh(2\alpha) - J\big]}{\big[\cosh(2\alpha) + 1\big]^{2}} \nonumber 
\\
&= 
-\frac{4J\sinh(2\alpha)}{\big[\cosh(2\alpha) + 1\big]^{2}} 
= -\frac{8J\sinh\alpha\cosh\alpha}{4\cosh^{4}\alpha} 
= -2J \tanh\alpha \sech^{2}\alpha.
\label{eq:dimer_RHS}
\end{align}


\begin{figure*}[t]
\centering
\begin{tikzpicture}[xscale=1.85, yscale=2.25, >=Stealth, font=\small]
  \draw[dashed, black!25, line width=0.5pt] (-3.05, 1.0) -- (3.05, 1.0);
  \draw[dashed, black!25, line width=0.5pt] (-3.05, -1.0) -- (3.05, -1.0);

  \draw[->, black!80, line width=0.8pt] (-3.15, 0) -- (3.22, 0);
  \draw[->, black!80, line width=0.8pt] (0, -1.18) -- (0, 1.24);
  \node[anchor=west, font=\small] at (3.25, 0) {$\alpha = \Lambda/T_{1}$};
  \node[anchor=south, font=\small] at (0, 1.25) {Dimensionless response ($\beta = 0$)};

  \foreach \x in {-3, -2, -1, 1, 2, 3} {
    \draw[black!75, line width=0.55pt] (\x, -0.03) -- (\x, 0.03);
    \node[anchor=north, font=\scriptsize] at (\x, -0.04) {$\x$};
  }
  \foreach \y in {-1, -0.5, 0.5, 1} {
    \draw[black!75, line width=0.55pt] (-0.04, \y) -- (0.04, \y);
  }
  \node[anchor=east, font=\scriptsize] at (-0.06, 1.0) {$+1$};
  \node[anchor=east, font=\scriptsize] at (-0.06, 0.5) {$+0.5$};
  \node[anchor=east, font=\scriptsize] at (-0.06, -0.5) {$-0.5$};
  \node[anchor=east, font=\scriptsize] at (-0.06, -1.0) {$-1$};

  \draw[blue!75!black, line width=1.3pt, domain=-3.0:3.0, samples=121, smooth]
    plot (\x, {((exp(\x)-exp(-\x))/(exp(\x)+exp(-\x)))});

  \draw[red!75!black, densely dashed, line width=1.3pt, domain=-3.0:3.0, samples=121, smooth]
    plot (\x, {-((exp(\x)-exp(-\x))/(exp(\x)+exp(-\x)))^2});

  \draw[green!50!black, line width=1.5pt, domain=-3.0:3.0, samples=121, smooth]
    plot (\x, {-2*((exp(\x)-exp(-\x))/(exp(\x)+exp(-\x)))*(2/(exp(\x)+exp(-\x)))^2});

  \fill[green!50!black] (-0.6585, 0.7698) circle (1.4pt);
  \fill[green!50!black] (0.6585, -0.7698) circle (1.4pt);
  \fill[black] (0, 0) circle (1.4pt);

  \node[blue!75!black, font=\footnotesize] at (2.05, 0.72) {$M(0,\alpha)/2 = \tanh\alpha$};
  \node[red!75!black, font=\footnotesize] at (2.4, -0.76) {${U}_{0}(0,\alpha)/J = -\tanh^{2}\alpha$};
  \node[green!45!black, font=\footnotesize, align=center] at (-2.4, 0.78)
    {$\frac{1}{J}\!\left.\frac{\partial {U}_{0}}{\partial \alpha}\right|_{\beta=0} = -\frac{1}{J}\!\left.\frac{\partial M}{\partial \beta}\right|_{\beta=0}$\\$= -2\tanh\alpha\sech^{2}\alpha$};
  \draw[->, green!45!black, line width=0.6pt] (-1.38, 0.79) -- (-0.76, 0.79);
\end{tikzpicture}
\caption{\label{fig:dimer} Equilibrium observables and projective
Maxwell verification for the interacting two-spin Ising dimer
directly on the infinite-temperature bridge $\beta = 0$
($T = \infty$), plotted as functions of the scaled projective
field $\alpha = \Lambda/T_{1}$ (corresponding to the fixed limit
of $B/T$ as $T, B \to \infty$ along the projective ray). Solid
blue curve: scaled magnetization $M(0,\alpha)/2 = \tanh\alpha$.
Densely dashed red curve: zero-field exchange energy
${U}_{0}(0,\alpha)/J = -\tanh^{2}\alpha$, which remains non-zero
for $\alpha \ne 0$ despite the vanishing of $\beta J$. Solid green
curve: the infinite-temperature Maxwell cross-derivative of
Eqs.~\eqref{eq:dimer_LHS}--\eqref{eq:dimer_RHS},
$\frac{1}{J}(\partial {U}_{0}/\partial \alpha)|_{\beta=0}
= -\frac{1}{J}(\partial M/\partial \beta)|_{\beta=0}
= -2\tanh\alpha\sech^{2}\alpha$, reaching extrema
$\pm 4/(3\sqrt{3}) \approx \pm 0.770$ at
$\alpha = \mp \operatorname{artanh}(1/\sqrt{3}) \approx \mp 0.659$.
The origin $\alpha = 0$ corresponds to the maximally mixed state
$\rho = \Id/4$.}
\end{figure*}
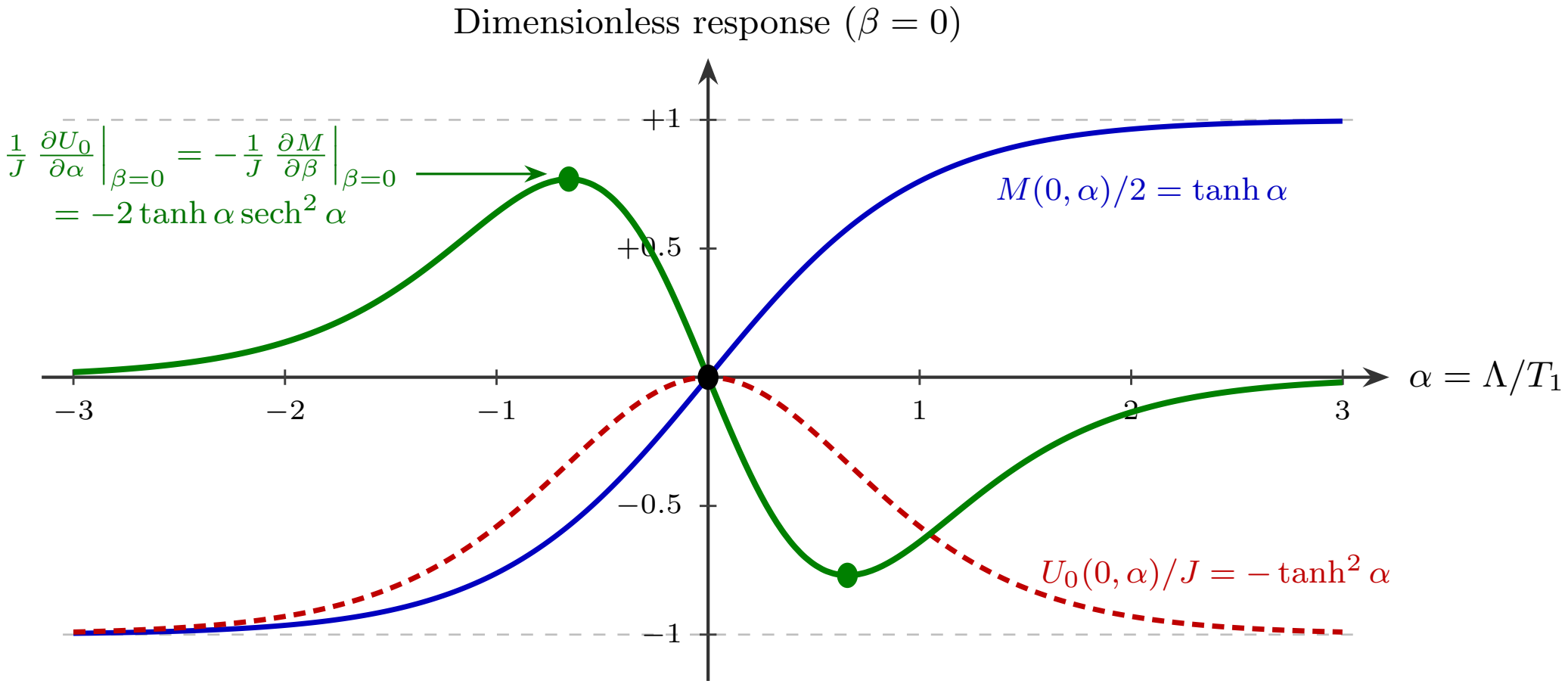


Equations~\eqref{eq:dimer_LHS} and \eqref{eq:dimer_RHS} 
agree and are non-zero for all $J \ne 0$ and 
$\alpha \ne 0$. Physically, this infinite-temperature Maxwell identity 
links the field-induced interaction energy at $\beta = 0$ to the 
leading-order onset of ferromagnetic ($J > 0$) or antiferromagnetic 
($J < 0$) correlations as the system departs infinitesimally from 
$T = \infty$ into either positive ($\beta > 0$) or negative 
($\beta < 0$) temperatures. Similarly, Eq.~\eqref{eq:M1_M} at 
$\beta = 0$ yields $(\partial S/\partial \beta)_{\alpha}|_{\beta=0} 
= \alpha (\partial {U}_{0}/\partial \alpha)_{\beta}|_{\beta=0} 
= -2J\alpha\tanh\alpha\sech^{2}\alpha$, vanishing at $\alpha = 0$ 
in agreement with the smooth global maximum $S(0,0) = \ln 4$.

The $\beta = 0$ observables and their non-zero Maxwell 
cross-derivative are plotted in Fig.~\ref{fig:dimer}.

\subsection{Zero-temperature seam and nullity diagnostics}
\label{subsec:dimer_diag}

The Ising dimer also exhibits every boundary phenomenon 
of the thermodynamic wheel in closed form (taking $J > 0$):
\begin{itemize}
\item \emph{Zero-temperature seam at $B = 0$ 
($T_{0} = 1, \Lambda = 0, T_{1} \to 0^{\pm}$):} 
From Eq.~\eqref{eq:dimer_Phi},
\begin{equation}
\lim_{T_{1} \to 0^{+}} \Phi_{\GC}(T_{1}, 1, 0) 
= -J 
\quad 
({U}_{0} = -J,\; S = \ln 2), 
\qquad 
\lim_{T_{1} \to 0^{-}} \Phi_{\GC}(T_{1}, 1, 0) 
= +J \quad ({U}_{0} = +J,\; S = \ln 2).
\end{equation}
The positive limit selects the ferromagnetic ground doublet 
$\{|\uparrow\uparrow\rangle, |\downarrow\downarrow\rangle\}$ 
($g_{1} = 2$), while the negative limit selects 
antiferromagnetic ceiling doublet
$\{|\uparrow\downarrow\rangle, |\downarrow\uparrow\rangle\}$
($g_{K} = 2$), directly illustrating both the Third Law and its mirror
Third Law.

\item \emph{Spontaneous symmetry-breaking singularity at 
$(B, T) = (0, 0)$:} Here $\alpha = 0 \cdot (/0) = \bot$, 
so Eq.~\eqref{eq:dimer_M} gives $M = \bot$, reflecting the fact 
that the zero-temperature magnetization of the ferromagnetic 
doublet depends on the sign of $B \to 0^{\pm}$ and the path 
of approach to $(0, 0)$.

\item \emph{Completely degenerate limit $(J, B) = (0, 0)$:} 
Here $H \equiv 0$, ${U}_{0} \equiv 0$, and $S \equiv \ln 4$, so 
$T = \Delta {U}_{0}/\Delta S = 0/0 = \bot$, placing 
the interaction-free, field-free dimer cleanly at the wheel hub.
\end{itemize}

\section{Discussion}
\label{sec:discussion}

Let us point out several limitations of the thermodynamic 
wheel idea.

First, \emph{naive field cancellation is permanently lost 
on $\WR$.} Indeed, because $x - x = 0x$ and 
$x/x = 1 + 0x + 0(/x)$, standard manipulations in thermodynamics, 
such as canceling $T \cdot (1/T) = 1$ inside Maxwell relations 
or subtracting $F - F = 0$, are valid only on the regular overlap 
$\W^{\times}$ or ${\cal U}_{0}$, respectively. As shown 
in Theorem~\ref{thm:bridge} and Sec.~\ref{subsec:guarded}, 
this loss is a feature rather than a bug: the defect terms $0T$ and $0(/T)$ 
act as algebraic guardrails that prevent hidden division by zero 
at chart boundaries. Nevertheless, any automated or 
symbolic manipulation on $\WR$ must preserve these defect 
terms until a locus is specified.

Second, \emph{the wheel's single unsigned infinity cannot separate 
$T = 0^{+}$ from $T = 0^{-}$ algebraically.} Because $\WR$ has only 
one element $0 = /\infty$ (just as it has only one $\infty = /0$), 
$\WR$ itself cannot distinguish the ground-state limit $T \to 0^{+}$ 
from the ceiling-state limit $T \to 0^{-}$ as distinct points of the 
algebra; unsigned evaluation at $T = 0$ collapses both to 
$\bot$. Whenever one needs to retain the two 
zero-temperature equilibrium boundary states explicitly, one must 
pair the wheel rim $S^{1}$ with the two-point affine compactification 
$\overline{\R} = [-\infty, +\infty]$ of 
$\beta$-space \cite{mathworld_affine} (or blow up the puncture 
$T = 0$ into a two-point boundary $\{0^{+}, 0^{-}\}$).

It is instructive to ask whether an \emph{affine} totalized 
arithmetic---based on the two-point compactification 
$\overline{\R} = \R \cup \{-\infty, +\infty\}$ plus a nullity 
element---could resolve this $T = 0^{\pm}$ collapse more cleanly 
than Carlstr\"{o}m's projective wheel $\WR$. First, a wheel 
satisfying Axioms~\eqref{eq:W1}--\eqref{eq:W8} with $-1$ 
obeying $(-1)(-1) = 1$, $(-1)\cdot 0 = 0$, and $/(-1) = -1$ 
cannot possess distinct signed infinities: uniqueness of $0$ 
forces
\begin{equation}
-\infty = (-1)(/0) = (/(-1))(/0) = /\big((-1)\cdot 0\big) = /0 = \infty.
\end{equation}
To retain distinct $+\infty$ and $-\infty$ alongside division by zero, 
one must leave wheel theory. Two well-known alternatives exist 
in the computer-science literature: (i) \emph{transreal arithmetic} 
$\R^{\mathrm{T}} = \R \cup \{-\infty, +\infty, \Phi\}$ 
(where $\Phi = 0/0$) \cite{Anderson2007,dosReis2016}, which keeps 
a unique $0$ and sets $x/0 = \pm\infty$ according to the sign of 
$x$, and has recently been used to formalize 
information-theoretic Shannon entropy and cross-entropy 
without piecewise $0\ln 0$ conventions 
\cite{Bergstra2025,Bergstra2026}; and (ii) signed-zero 
floating-point models (IEEE~754), which split zero into 
$\{0^{+}, 0^{-}\}$ so that $1/0^{\pm} = \pm\infty$. As summarized 
in Table~\ref{tab:comparison}, neither alternative matches 
the projective wheel for unifying equilibrium thermodynamics. 
Applied in $T$-space, $\R^{\mathrm{T}}$ tears apart $T = +\infty$ 
and $T = -\infty$ (contradicting the analyticity of $\rho = \Id/N$) 
while still leaving a single $T = 0$, and sacrifices the involution 
$//T = T$ (since $1/(1/(-\infty)) = 1/0 = +\infty \ne -\infty$) at the 
cost of $32$ axioms \cite{Anderson2007}. Applied directly in 
$\beta$-space, $\R^{\mathrm{T}}$ does reproduce the 
closed-interval topology $\beta \in [-\infty, +\infty]$ of 
bounded-spectrum Gibbs states, separating ground 
($\beta = +\infty$) and ceiling ($\beta = -\infty$) boundaries; 
however, doing so abandons $T$ as a symmetric partner and 
forfeits the homogeneous cone $\R^{2}_{(T_{1}, T_{0})}$ that unifies 
the Energy and Massieu potentials. Signed-zero systems likewise 
tear $\pm\infty$ apart while breaking uniqueness of the additive 
identity $0$. 
Similarly, \emph{involutive meadows} \cite{Bergstra2007}, which
totalize division by setting $0^{-1} = 0$ without adding $\infty$,
are unsuited to bounded-spectrum thermodynamics because
$/0 = 0$ conflates the singular zero-temperature seam ($T = 0$)
with the smooth infinite-temperature bridge ($\beta = /T = 0$).
Carlstr\"{o}m's projective wheel $\WR$ therefore 
remains the cleanest algebraic setting for a unified 
$T \leftrightarrow \beta$ formulation, with the collapse of unsigned 
$T = 0$ to $\bot$ serving directly as the algebraic signature of 
the Third Law.

Third, \emph{unbounded energy spectra and unbounded Fock spaces
restrict equilibrium to the positive arc.} For systems with
unbounded kinetic energy (ideal gases, harmonic oscillators, or
continuum quantum fields) or unbounded bosonic occupation numbers
in the grand-canonical ensemble, $Z(\beta) = \Tr(e^{-\beta H})$
diverges for all $\beta \le 0$. In such systems, the equilibrium
Gibbs manifold occupies only the open positive half of the rim,
$T \in (0, +\infty)$, and neither the $T = \infty$ bridge nor the
negative arc is physically accessible in full equilibrium. The
full thermodynamic wheel therefore applies to bounded-spectrum
systems---such as localized spin lattices, finite-level quantum
registers, nuclear spin ensembles, optical-lattice bands, and
finite-mode fermionic or hard-core lattice-gas Fock spaces---or to
bounded internal degrees of freedom weakly coupled to kinetic
reservoirs on timescales shorter than spin-lattice relaxation
\cite{Purcell1951,Ramsey1956,Baldovin2021}. Note that
coarse-grained discrete-chain models of polymers and protein
folding (such as finite hydrophobic--polar lattice chains or
binary conformational models) likewise possess a finite, bounded
effective conformational spectrum that formally fits the wheel
framework (with $T = \infty$ corresponding to the unbiased
random-coil ensemble), although strong physical coupling to the
unbounded kinetic degrees of freedom of the aqueous solvent
confines real biomolecular equilibrium to the positive arc
$T > 0$.

\begin{table*}[t]
\caption{\label{tab:comparison} Comparison of totalized real 
number systems for discrete-spectrum equilibrium 
statistical thermodynamics. Here $\R^{\mathrm{T}} 
= \R \cup \{-\infty, +\infty, \Phi\}$ denotes transreal 
arithmetic \cite{Anderson2007,dosReis2016}.}
\footnotesize
\setlength{\tabcolsep}{3pt}
\begin{ruledtabular}
\begin{tabular}{llllll}
Framework & Topology & Smooth at $T = \infty$? 
& Separates $T = 0^{\pm}$? 
& Involutive $T \leftrightarrow \beta$ dual? 
& Unifies $F$ and $\Psi$? 
\\
\hline
Projective wheel $\WR$ (this work) & $S^{1} \cup \{\bot\}$ 
& Yes (single $\infty$) & No ($0 \to \bot$; 3rd Law) 
& Yes ($//T = T$; 8 axioms) & Yes (cone $\R^{2}$) 
\\
Affine transreal $\R^{\mathrm{T}}$ in $T$ 
& $[-\infty, +\infty] \cup \{\Phi\}$ 
& No (tears $\pm\infty$) 
& No (single $0$) 
& No ($1/(1/(-\infty)) = +\infty$) 
& No 
\\
Affine transreal $\R^{\mathrm{T}}$ in $\beta$ 
& $[-\infty, +\infty] \cup \{\Phi\}$ & Yes (single $\beta = 0$) 
& Yes ($\beta = \pm\infty$) & No (loses $T$ symmetry) 
& No (Massieu only) \\
Signed-zero (IEEE~754) & Split $S^{1} \cup \{\mathrm{NaN}\}$ 
& No (tears $\pm\infty$) & Yes ($0^{+}$ vs.\ $0^{-}$) 
& Breaks unique $0$ & No
\\
Involutive meadow \cite{Bergstra2007} & $\R$ ($0^{-1} = 0$)
& No (no $\infty$) & No ($/0 = 0$)
& No ($0 \leftrightarrow \infty$ collapsed) & No
\end{tabular}
\end{ruledtabular}
\end{table*}

Fourth, \emph{the thermodynamic limit introduces phase transitions
without breaking the projective architecture.} Throughout this
paper we worked at finite Hilbert-space dimension $N < \infty$,
where $Z_{\proj}$ has no real zeros, $\Phi_{\GC}$ is globally
$C^{\infty}$ on $\mathcal{D}$, and $S(U)$ is strictly concave. In
the many-body thermodynamic limit ($M \to \infty$ sites or spins
with $N \sim d^{M}$), one passes to intensive densities
$u = U/M$, $s = S/M$, and
$\phi_{\GC} = -T_{1}\lim_{M\to\infty} M^{-1}\ln Z_{\proj}$.
Provided the energy per particle remains bounded
($e_{\min} \le H/M \le e_{\max}$, as in lattice spin models), the
entire projective wheel survives intact: $\phi_{\GC}$ remains
degree-one homogeneous on $\mathcal{D}$, the infinite-temperature
bridge $\beta = 0$ stays analytic (within the convergence radius
of the high-temperature expansion), and the microcanonical
Boltzmann entropy density $s_{\mathrm{B}}(u)$ coincides with the
canonical concave arch whenever no long-range-interaction convex
intruders occur. What changes at $M \to \infty$ is that
non-analytic phase transitions can emerge along the positive or
negative arcs of $S^{1} \setminus \{0\}$ (creating critical
singularities in $\phi_{\GC}$ and flat linear segments in $s(u)$
at first-order transitions), and a finite zero-temperature
residual entropy density $s(0^{+}) = \lim_{M\to\infty} M^{-1}\ln g_{1}$
can persist when the ground-state degeneracy grows exponentially
with $M$.

With respect to possible extensions of our wheel-based proposal,
let us point out that the projective cone construction of
Sec.~\ref{sec:potentials} admits a natural generalization to
\emph{complex temperatures}. Replacing $\R$ by $\C$ in
Carlstr\"{o}m's wheel of fractions produces the complex wheel
$\W_{\C} \equiv \odot_{\C^{\times}} \C = \hat{\C} \cup \{\bot\}$,
where the rim $\hat{\C} = \C P^{1} = \C \cup \{\infty\}$ is the
Riemann sphere and $\bot = [0, 0]$ is the complex nullity hub. On
$\W_{\C}$, the projective partition function
$Z_{\proj}(T_{1}, T_{0}, \Lambda)$ is analytic everywhere away
from $T_{1} = 0$, and its complex roots---known as
\emph{Yang--Lee zeros} when located in the complex field variable
$\alpha = \Lambda/T_{1}$ \cite{YangLee1952} and \emph{Fisher
zeros} when located in the complex inverse temperature
$\beta = T_{0}/T_{1}$ \cite{Fisher1965}---appear as the projective
locus where $\Phi_{\GC} = -T_{1}\ln Z_{\proj}$ develops
logarithmic branch points (whose accumulation onto the real rim
in the thermodynamic limit drives phase transitions). Developing
complex-temperature theory of phase transitions and 
thermodynamic geometry directly on the complex wheel 
$\W_{\C}$ is a promising direction for future research.

\begin{acknowledgments}
Technical and editorial assistance provided by 
Google's Gemini 4 Neon is gratefully acknowledged. 
\end{acknowledgments}

\appendix
\section{Formal Proofs of the Wheel Defect 
and Bridge Theorems}
\label{app:proofs}

For completeness, we provide derivations 
of Proposition~\ref{prop:defects} and Theorem~\ref{thm:bridge} 
directly from Carlstr\"{o}m's axioms 
\eqref{eq:W1}--\eqref{eq:W8} \cite{Carlstrom2004}.

\begin{proof}[Proof of Proposition~\ref{prop:defects}]
We prove Eqs.~\eqref{eq:defect_prod}--\eqref{eq:mul_cancel} 
in sequence.

\emph{1. Product--sum defect law \eqref{eq:defect_prod}:} 
By  Axiom~\eqref{eq:W6},
\begin{equation}
(0 + 0x)y = 0y + 0x.
\end{equation}
Since $0$ is the additive identity and $+$ and $\cdot$ are 
commutative and associative, the left-hand side is $(0x)y = 0(xy)$ 
and the right-hand side is $0x + 0y$. Hence $0(xy) = 0x + 0y$.

\emph{2. Nullity absorption \eqref{eq:nullity_abs}:} By definition 
$\bot = 0/0$. Axiom~\eqref{eq:W8} gives $\bot + x = \bot$. 
To prove $\bot \cdot x = \bot$, use Axiom~\eqref{eq:W6}, 
\begin{equation}
\big(0 + 0(/0)\big)x = 0x + 0(/0).
\end{equation}
Simplifying $0 + 0(/0) = \bot$ on the left and 
applying Axiom~\eqref{eq:W8} on the right gives 
$\bot \cdot x = 0x + \bot = \bot$. To prove $/\bot = \bot$, 
use Axiom~\eqref{eq:W7},
\begin{equation}
/\big(0 + 0(/0)\big) = /0 + 0(/0),
\end{equation}
which simplifies by Axiom~\eqref{eq:W8} to 
$/\bot = /0 + \bot = \bot$.

\emph{3. Additive cancellation \eqref{eq:add_cancel}:} 
Suppose $-1 \in \W$ satisfies $1 + (-1) = 0$, and define 
$-x \equiv (-1)x$. Using  Axiom~\eqref{eq:W3} gives
\begin{equation}
(1 + (-1))x + 0x = 1 \cdot x + (-1)x.
\end{equation}
The left-hand side is $0x + 0x$ and the right-hand side is 
$x - x$. Applying Eq.~\eqref{eq:defect_prod} with $y = x$ gives 
$0x + 0x = 0x^{2}$, hence $x - x = 0x + 0x = 0x^{2}$. 
On $\WR = \odot_{\R^{\times}}\R$, write $x = [p, q]$. 
Then $0x = [0, 1][p, q] = [0, q]$ and $0x^{2} = [0, q^{2}]$. 
Since $\R$ has no non-zero nilpotent elements 
($q = 0 \iff q^{2} = 0$), both $[0, q]$ and $[0, q^{2}]$ equal 
$[0, 1] = 0$ when $q \ne 0$ and $[0, 0] = \bot$ when $q = 0$. 
Therefore $0x^{2} = 0x$ and $x - x = 0x$ for all $x \in \WR$.

\emph{4. Multiplicative cancellation \eqref{eq:mul_cancel}:} 
Using  Axiom~\eqref{eq:W4} gives
\begin{equation}
(0 + x \cdot 1)/x = 0/x + 1 + 0x.
\end{equation}
Since $0 + x \cdot 1 = x$ and $0/x = 0(/x)$, this gives 
$x/x = 1 + 0x + 0(/x)$. By Eq.~\eqref{eq:defect_prod}, 
$0x + 0(/x) = 0(x \cdot (/x)) = 0(x/x)$, completing the 
proof.
\end{proof}

\vskip20pt

\begin{proof}[Proof of Theorem~\ref{thm:bridge}]
Notice first that $(-1)(-1) = 1$ in $\WR$ and 
$0(-1) = [0,1][-1,1] = [0,1] = 0$, so by Eq.~\eqref{eq:defect_prod}, 
$0(-T) = 0(-1) + 0T = 0T$ and similarly $0(-(/T)) = 0(/T)$.

To prove Eq.~\eqref{eq:bridge_F}, we write $\Psi = S + (-1)(/T)U$ 
and get $(-T)\Psi + 0T = \big(S + (-1)(/T)U\big)(-T) + 0(-T)$. 
Applying Axiom~\eqref{eq:W3} with $x = S$, $y = (-1)(/T)U$, 
and $z = -T$ results in
\begin{equation}
(-T)\Psi + 0T = S(-T) + (-1)(/T)U(-T) = -TS + U\big(T \cdot (/T)\big),
\end{equation}
where we used commutativity, associativity, and 
$(-1)(-1) = 1$. Substituting Eq.~\eqref{eq:mul_cancel}, 
$T(/T) = 1 + 0T + 0(/T)$, gives
\begin{equation}
(-T)\Psi + 0T = -TS + \big(1 + 0T + 0(/T)\big)U.
\end{equation}
We now apply Axiom~\eqref{eq:W6} twice to the second term: 
first with $x = 1 + 0T$, $y = /T$, and 
$z = U$,
\begin{equation}
\big((1 + 0T) + 0(/T)\big)U = (1 + 0T)U + 0(/T),
\end{equation}
and second with $x = 1$, $y = T$, and 
$z = U$,
\begin{equation}
(1 + 0T)U = 1 \cdot U + 0T = U + 0T.
\end{equation}
Combining these results we get
\begin{equation}
(-T)\Psi + 0T = U - TS + 0T + 0(/T) = F + 0T + 0(/T),
\end{equation}
which is Eq.~\eqref{eq:bridge_F}.

The proof of Eq.~\eqref{eq:bridge_Psi} is similar. 
We write $F = U + (-1)TS$ and apply Axiom~\eqref{eq:W3} 
to $(-(/T))F + 0(-(/T))$,
\begin{equation}
-(/T)F + 0(/T) 
= -(/T)U + S\big(T \cdot (/T)\big) 
= -(/T)U + \big(1 + 0T + 0(/T)\big)S.
\end{equation}
Also, applying Axiom~\eqref{eq:W6} to $(1 + 0T + 0(/T))S$ 
twice produces $S + 0T + 0(/T)$, resulting in
\begin{equation}
-(/T)F + 0(/T) 
= S - (/T)U + 0T + 0(/T) 
= \Psi + 0T + 0(/T).
\end{equation}
Finally, by Eq.~\eqref{eq:defect_prod}, $0T + 0(/T) = 0(T/T)$.
\end{proof}

\section{Proof of the Maximum-Entropy Principle and
Concavity of $S(U)$}
\label{app:concavity}

Here we prove that the canonical Gibbs state $\rho(T)$ uniquely
maximizes the von Neumann entropy at fixed mean energy
$U \in (E_{1}, E_{K})$ and derive the concavity identities of
Eq.~\eqref{eq:S_concavity} for a general discrete spectrum with
distinct eigenvalues $E_{1} < E_{2} < \dots < E_{K}$ ($K \ge 2$)
and degeneracies $g_{1}, \dots, g_{K} \ge 1$
($\sum_{k=1}^{K} g_{k} = N$).

\begin{proof}[Proof of Eq.~\eqref{eq:S_concavity} and uniqueness]
Fix $\beta \equiv /T \in \R$ on the punctured rim
$S^{1} \setminus \{0\}$. From Eq.~\eqref{eq:gibbs},
$Z(\beta) = \sum_{k=1}^{K} g_{k} e^{-\beta E_{k}} > 0$ and the
level probabilities $P_{k}(\beta) = g_{k} e^{-\beta E_{k}}/Z(\beta)$
satisfy $P_{k}(\beta) > 0$ and $\sum_{k=1}^{K} P_{k}(\beta) = 1$.

\emph{1. Derivatives of $\ln Z$ and monotonicity of $U(\beta)$:}
Differentiating $\ln Z(\beta)$ with respect to $\beta$ gives
\begin{equation}
\frac{d\ln Z}{d\beta}
= \frac{1}{Z(\beta)} \sum_{k=1}^{K} g_{k}(-E_{k}) e^{-\beta E_{k}}
= -\sum_{k=1}^{K} P_{k}(\beta) E_{k} = -U(\beta).
\label{eq:appB_dlnZ}
\end{equation}
Differentiating Eq.~\eqref{eq:appB_dlnZ} a second time yields
\begin{align}
\frac{dU}{d\beta}
&= -\frac{d^{2}\ln Z}{d\beta^{2}}
= -\frac{1}{Z}\sum_{k=1}^{K} g_{k} E_{k}^{2} e^{-\beta E_{k}}
+ \left(\frac{1}{Z}\sum_{k=1}^{K} g_{k} E_{k} e^{-\beta E_{k}}\right)^{2}
\nonumber \\
&= -\big(\langle H^{2}\rangle_{T} - \langle H\rangle_{T}^{2}\big)
= -\sum_{k=1}^{K} P_{k}(\beta)\big(E_{k} - U(\beta)\big)^{2}
= -\Var_{T}(H).
\label{eq:appB_dU}
\end{align}
Because $K \ge 2$ ($E_{1} < E_{K}$) and $P_{k}(\beta) > 0$ for all
$k$, the terms $(E_{k} - U)^{2}$ cannot all vanish simultaneously;
hence $\Var_{T}(H) > 0$ and $dU/d\beta < 0$ everywhere on $\R$.
Since $\lim_{\beta\to +\infty} U(\beta) = E_{1}$ and
$\lim_{\beta\to -\infty} U(\beta) = E_{K}$, $U(\beta)$ is a smooth
strictly decreasing bijection from $\R$ onto $(E_{1}, E_{K})$,
with smooth inverse $\beta(U)$ satisfying
$d\beta/dU = (dU/d\beta)^{-1} = -1/\Var_{T}(H)$.

\emph{2. Uniqueness of the maximum-entropy Gibbs state:}
Given any target energy $U \in (E_{1}, E_{K})$, let $\beta = \beta(U)$
be the unique inverse temperature with $\Tr[\rho(\beta) H] = U$,
and let $\sigma$ be any density matrix on $\mathcal{H}$ with
$\Tr(\sigma H) = U$. Using
$\ln\rho(\beta) = -\beta H - \ln Z(\beta)\,\Id$, the entropy of
$\rho(\beta)$ is
\begin{equation}
S(\rho(\beta)) = -\Tr[\rho(\beta)\ln\rho(\beta)]
= \beta U(\beta) + \ln Z(\beta).
\label{eq:appB_S}
\end{equation}
By Klein's inequality,\footnote{Klein's inequality is the
operator (quantum) generalization of the classical Gibbs
inequality: for any convex differentiable function $f$ on an
interval containing the spectra of Hermitian operators $A$ and
$B$, $\Tr[f(A) - f(B) - (A - B)f'(B)] \ge 0$, with equality if
and only if $A = B$ when $f$ is strictly convex. Setting
$f(x) = x\ln x$ (strictly convex on $x > 0$, extended by
$0\ln 0 \equiv 0$, with $f'(x) = \ln x + 1$) and taking normalized
density matrices $A = \sigma$ and $B = \rho$ ($\rho$ full-rank)
yields non-negativity of the quantum relative entropy,
$D(\sigma \| \rho) = \Tr[\sigma(\ln\sigma - \ln\rho)] \ge 0$.
Directly in the eigenbases $\sigma = \sum_{i} p_{i}|i\rangle\langle i|$
and $\rho = \sum_{j} q_{j}|j\rangle\langle j|$ (with $p_{i} \ge 0$,
$q_{j} > 0$, and overlaps $P_{ij} \equiv |\langle i|j\rangle|^{2}$
satisfying $\sum_{i} P_{ij} = \sum_{j} P_{ij} = 1$), the scalar
bound $p\ln(p/q) \ge p - q$ (equality iff $p = q$) immediately
gives $D(\sigma \| \rho) = \sum_{i,j} P_{ij}\, p_{i}\ln(p_{i}/q_{j})
\ge \sum_{i,j} T_{ij}(p_{i} - q_{j}) = \Tr\sigma - \Tr\rho = 0$,
with equality iff $p_{i} = q_{j}$ whenever
$\langle i|j\rangle \ne 0$, which forces $\sigma = \rho$.}
the quantum relative entropy satisfies
$D(\sigma \| \rho(\beta)) \equiv
\Tr[\sigma(\ln\sigma - \ln\rho(\beta))] \ge 0$, with equality if
and only if $\sigma = \rho(\beta)$. Expanding the trace gives
\begin{align}
0 \le D(\sigma \| \rho(\beta))
&= -S(\sigma) + \beta\Tr(\sigma H) + \ln Z(\beta)
\nonumber \\
&= -S(\sigma) + \beta U + \ln Z(\beta)
= S(\rho(\beta)) - S(\sigma),
\end{align}
proving $S(\sigma) \le S(\rho(\beta))$ with strict inequality
whenever $\sigma \ne \rho(\beta)$.

\emph{3. Slope and strict concavity of $S(U)$:}
Differentiating Eq.~\eqref{eq:appB_S} with respect to $\beta$ and
substituting Eq.~\eqref{eq:appB_dlnZ} we get
\begin{equation}
\frac{dS}{d\beta}
= U(\beta) + \beta\frac{dU}{d\beta} + \frac{d\ln Z}{d\beta}
= \beta\frac{dU}{d\beta}.
\end{equation}
Since $dU/d\beta = -\Var_{T}(H) \ne 0$, the chain rule gives
\begin{equation}
\frac{dS}{dU} = \frac{dS/d\beta}{dU/d\beta} = \beta = /T,
\end{equation}
and differentiating once more with respect to $U$ we find
\begin{equation}
\frac{d^{2}S}{dU^{2}} = \frac{d\beta}{dU}
= \left(\frac{dU}{d\beta}\right)^{-1}
= -\frac{1}{\Var_{T}(H)} < 0,
\end{equation}
which completes the proof of Eq.~\eqref{eq:S_concavity}.
\end{proof}

\section{Explicit Derivations for the Two-Spin Ising Dimer}
\label{app:dimer}

Here we derive the closed-form projective quantities in
Eqs.~\eqref{eq:dimer_Z}--\eqref{eq:dimer_beta0} for the
interacting two-spin Ising dimer of Eq.~\eqref{eq:dimer_H},
$H(B) = H_{0} - B\hat{M} = -J\sigma_{1}^{z}\sigma_{2}^{z}
- B(\sigma_{1}^{z} + \sigma_{2}^{z})$.

\emph{1. Projective partition function and master potential:}
In the four-dimensional computational eigenbasis
$\{|\uparrow\uparrow\rangle, |\downarrow\downarrow\rangle,
|\uparrow\downarrow\rangle, |\downarrow\uparrow\rangle\}$, both
$H_{0}$ and $\hat{M}$ are diagonal, with eigenvalue pairs
$(-J, +2)$ for $|\uparrow\uparrow\rangle$, $(-J, -2)$ for
$|\downarrow\downarrow\rangle$, and $(+J, 0)$ (multiplicity $2$)
for $|\uparrow\downarrow\rangle$ and $|\downarrow\uparrow\rangle$.
With $\beta = T_{0}/T_{1}$ and $\alpha = \Lambda/T_{1}$
($T_{1} \ne 0$), the exponent operator
$A = -\beta H_{0} + \alpha\hat{M}$ has eigenvalues
$\beta J + 2\alpha$, $\beta J - 2\alpha$, $-\beta J$, and
$-\beta J$. Taking the trace in Eq.~\eqref{eq:Zproj} yields
\begin{align}
Z_{\proj}(T_{1}, T_{0}, \Lambda)
&= e^{\beta J + 2\alpha} + e^{\beta J - 2\alpha}
+ 2 e^{-\beta J} \nonumber \\
&= e^{\beta J}\big(e^{2\alpha} + e^{-2\alpha}\big)
+ 2 e^{-\beta J} \nonumber \\
&= 2 e^{(T_{0}/T_{1})J}\cosh\!\left(\frac{2\Lambda}{T_{1}}\right)
+ 2 e^{-(T_{0}/T_{1})J},
\end{align}
which is Eq.~\eqref{eq:dimer_Z}. Substituting directly into
Eq.~\eqref{eq:Phi_GC}, $\Phi_{\GC} = -T_{1}\ln Z_{\proj}$, gives
Eq.~\eqref{eq:dimer_Phi}.

\emph{2. Zero-field interaction energy $U_{0}(\beta, \alpha)$:}
Holding $T_{1}$ and $\Lambda$ fixed, we have
$\partial_{T_{0}}(T_{0}/T_{1}) = T_{1}^{-1}$ and
$\partial_{T_{0}}(\Lambda/T_{1}) = 0$, so
\begin{equation}
\frac{\partial Z_{\proj}}{\partial T_{0}}
= \frac{2J}{T_{1}} e^{\beta J}\cosh(2\alpha)
- \frac{2J}{T_{1}} e^{-\beta J}
= \frac{2J}{T_{1}}\big[e^{\beta J}\cosh(2\alpha)
- e^{-\beta J}\big].
\end{equation}
Applying Eq.~\eqref{eq:dPhi_T0},
$U_{0} = \partial\Phi_{\GC}/\partial T_{0}
= -(T_{1}/Z_{\proj})(\partial Z_{\proj}/\partial T_{0})$, the
factors of $T_{1}$ and $2$ cancel to give Eq.~\eqref{eq:dimer_U0}:
\begin{equation}
U_{0}(\beta, \alpha)
= -J\,\frac{e^{\beta J}\cosh(2\alpha) - e^{-\beta J}}
{e^{\beta J}\cosh(2\alpha) + e^{-\beta J}}.
\end{equation}

\emph{3. Magnetization $M(\beta, \alpha)$:}
Holding $T_{1}$ and $T_{0}$ fixed, we have
$\partial_{\Lambda}(2\Lambda/T_{1}) = 2/T_{1}$ and
$\partial_{\Lambda}(T_{0}/T_{1}) = 0$, so
\begin{equation}
\frac{\partial Z_{\proj}}{\partial \Lambda}
= 2 e^{\beta J}\sinh(2\alpha)\cdot\frac{2}{T_{1}}
= \frac{4}{T_{1}} e^{\beta J}\sinh(2\alpha).
\end{equation}
Applying Eq.~\eqref{eq:dPhi_La},
$M = -\partial\Phi_{\GC}/\partial\Lambda
= +(T_{1}/Z_{\proj})(\partial Z_{\proj}/\partial\Lambda)$, gives
Eq.~\eqref{eq:dimer_M}:
\begin{equation}
M(\beta, \alpha)
= \frac{4 e^{\beta J}\sinh(2\alpha)}
{2 e^{\beta J}\cosh(2\alpha) + 2 e^{-\beta J}}
= \frac{2 e^{\beta J}\sinh(2\alpha)}
{e^{\beta J}\cosh(2\alpha) + e^{-\beta J}}.
\end{equation}

\emph{4. Reduction on the $\beta = 0$ bridge:}
Setting $\beta = 0$ ($T_{0} = 0, T_{1} = 1$) and using
$\cosh(2\alpha) - 1 = 2\sinh^{2}\alpha$,
$\cosh(2\alpha) + 1 = 2\cosh^{2}\alpha$, and
$\sinh(2\alpha) = 2\sinh\alpha\cosh\alpha$ we get
\begin{align}
Z_{\proj}(1, 0, \alpha)
&= 2[\cosh(2\alpha) + 1] = 4\cosh^{2}\alpha = (2\cosh\alpha)^{2},
\\
U_{0}(0, \alpha)
&= -J\,\frac{2\sinh^{2}\alpha}{2\cosh^{2}\alpha}
= -J\tanh^{2}\alpha, \\
M(0, \alpha)
&= \frac{4\sinh\alpha\cosh\alpha}{2\cosh^{2}\alpha}
= 2\tanh\alpha.
\end{align}
Finally, from Eq.~\eqref{eq:Euler_Phi} at $(T_{1}, T_{0}, \Lambda)
= (1, 0, \alpha)$,
\begin{equation}
S(0, \alpha) = \ln Z_{\proj}(1, 0, \alpha) - \alpha M(0, \alpha)
= 2\ln(2\cosh\alpha) - 2\alpha\tanh\alpha,
\end{equation}
confirming all three formulas in Eq.~\eqref{eq:dimer_beta0}.

\end{document}